\documentclass[11pt]{article}

\usepackage[margin=1in]{geometry}
\usepackage{amsmath,amssymb,amsthm}
\usepackage{graphicx}
\usepackage{booktabs}
\usepackage{array}
\usepackage{float}
\usepackage{placeins}


\usepackage{caption}
\usepackage{subcaption}
\usepackage{natbib}
\usepackage{setspace}
\usepackage[colorlinks=true,linkcolor=blue,citecolor=blue,urlcolor=blue,
            filecolor=blue]{hyperref}

\makeatletter
\providecommand*{\input@path}{}
\edef\input@path{{Paper2/}{./}}
\makeatother
\graphicspath{{Paper2/}{./}}

\newcommand{\RefXi}{1.0}
\newcommand{\RefPsi}{0.5}
\newcommand{\RefMu}{0.3}
\newcommand{\RefSigma}{1.0}
\newcommand{\RefR}{-0.02}
\newcommand{\RefQ}{0.5}
\newcommand{\RefTheta}{0.3}
\newcommand{\RefLamOut}{0.3}
\newcommand{\RefLamBar}{0.15}

\newcommand{\ZfeasLo}{0.0000}
\newcommand{\ZfeasHi}{0.3333}
\newcommand{\RefHbar}{0.3333}

\newcommand{\IdSetLo}{0.02623}
\newcommand{\IdSetHi}{0.03404}
\newcommand{\IdSetWidth}{0.00781}
\newcommand{\IdSetWidthMidPc}{25.93}

\newcommand{\IllusXi}{1.4}
\newcommand{\IllusZhi}{0.3302}
\newcommand{\IllusFrozenZhi}{0.3296}

\newcommand{\WidthAtMuZero}{0.00914}
\newcommand{\WidthAtPsiUpper}{0.04274}

\newcommand{\LSevenTotal}{32{,}782}
\newcommand{\LSevenTTn}{10{,}785}
\newcommand{\LSevenTFn}{33}
\newcommand{\LSevenTFfail}{32}
\newcommand{\LSevenTFfailPc}{97.0}
\newcommand{\LSevenFTn}{17{,}645}
\newcommand{\LSevenFFn}{4{,}319}
\newcommand{\LSevenFFfail}{4{,}098}
\newcommand{\CexNlo}{-0.905}
\newcommand{\CexNhi}{+0.802}
\newcommand{\CexMiss}{0.122}
\newcommand{\CexRange}{0.154}

\newcommand{\LSixdEquil}{203{,}591}
\newcommand{\LSixdPaths}{106{,}855}
\newcommand{\IdentityN}{155{,}783}
\newcommand{\IdentityTol}{3.88\times10^{-7}}
\newcommand{\OdeN}{30{,}758}
\newcommand{\OdeTol}{4.51\times10^{-4}}
\newcommand{\MonoPaths}{53{,}767}

\newcommand{\LSixfEcon}{1{,}548}
\newcommand{\LSixfBelowPc}{21.3}
\newcommand{\LSixfAbovePc}{7.5}
\newcommand{\LSixfMovedPc}{28.7}
\newcommand{\LSixfWorstPc}{6{,}106}

\newcommand{\TolPartials}{3.17\times10^{-10}}
\newcommand{\TolFactor}{2.22\times10^{-16}}
\newcommand{\TolCramer}{1.66\times10^{-7}}

\newcommand{\LSevenTTfail}{0}
\newcommand{\LSevenFTfail}{0}
\newcommand{\LSevenFFfailPc}{94.9}
\newcommand{\LSixdWneg}{0}
\newcommand{\LSixdFlips}{0}
\newcommand{\MonoSignFlips}{0}
\newcommand{\MonoFail}{0}
\newcommand{\MaxStepRatio}{0.383}
\newcommand{\LSixfSharpN}{1{,}685}
\newcommand{\LSixfSharpFail}{0}

\newcommand{\ConnPoints}{161{,}570}
\newcommand{\ConnViol}{53}
\newcommand{\ConnViolPc}{0.033}
\newcommand{\ConnMaxDh}{3.81}
\newcommand{\ConnEcon}{2{,}469}
\newcommand{\ConnMono}{2{,}459}
\newcommand{\ConnMonoPc}{99.6}
\newcommand{\ConnIntervalN}{2{,}255}
\newcommand{\ConnPhiLo}{0.244}
\newcommand{\ConnPhiHi}{0.753}
\newcommand{\ConnOneMinusQ}{0.339}

\newcommand{\IllusHlo}{0.3289}
\newcommand{\IllusHhi}{0.3302}
\newcommand{\XiLowExample}{0.4}
\newcommand{\XiLowZhi}{0.3359}
\newcommand{\XiLowFrozenZhi}{0.3361}

\newcommand{\XiaVal}{0.4}

\newcommand{\XiaZhi}{0.3359}

\newcommand{\XiaFrozen}{0.3361}

\newcommand{\XiaYlo}{0.01875}

\newcommand{\XiaYhi}{0.02246}

\newcommand{\XiaPct}{18.04}

\newcommand{\XibVal}{0.6}

\newcommand{\XibZhi}{0.3352}

\newcommand{\XibFrozen}{0.3354}

\newcommand{\XibYlo}{0.02073}

\newcommand{\XibYhi}{0.02536}

\newcommand{\XibPct}{20.10}

\newcommand{\XicVal}{1.0}

\newcommand{\XicZhi}{0.3333}

\newcommand{\XicFrozen}{0.3333}

\newcommand{\XicYlo}{0.02623}

\newcommand{\XicYhi}{0.03404}

\newcommand{\XicPct}{25.93}

\newcommand{\XidVal}{1.4}

\newcommand{\XidZhi}{0.3302}

\newcommand{\XidFrozen}{0.3296}

\newcommand{\XidYlo}{0.03546}

\newcommand{\XidYhi}{0.05086}

\newcommand{\XidPct}{35.69}

\newcommand{\XieVal}{1.8}

\newcommand{\XieZhi}{0.3241}

\newcommand{\XieFrozen}{0.3215}

\newcommand{\XieYlo}{0.05329}

\newcommand{\XieYhi}{0.09071}

\newcommand{\XiePct}{51.97}

\newcommand{\CfmNprimary}{8{,}579}
\newcommand{\CfmNfull}{12{,}295}
\newcommand{\CfmPiP}{0.102}
\newcommand{\CfmPiW}{0.221}
\newcommand{\CfmPiN}{0.677}
\newcommand{\CfmDelta}{-0.0123}

\newcommand{\CfmRS}{0.248}
\newcommand{\CfmLambdaS}{0.168}
\newcommand{\CfmRejectCount}{four of the five}
\newcommand{\CfmIpwP}{0.066}
\newcommand{\CfmIpwBootP}{0.093}
\newcommand{\CfmMiP}{0.002}
\newcommand{\CfmEss}{7{,}736}
\newcommand{\CfmStart}{2005:2}
\newcommand{\CfmEnd}{2013:6}
\newcommand{\CfmObs}{25{,}000}
\newcommand{\CfmHtmShare}{35}
\newcommand{\CfmEventsAll}{305}
\newcommand{\CfmEventsSP}{58}
\newcommand{\CfmEventsVIX}{42}
\newcommand{\CfmMaxSmd}{0.08}

\newcommand{\ExistN}{5{,}840}
\newcommand{\ExistOne}{5{,}840}
\newcommand{\ExistTwo}{0}
\newcommand{\ExistTol}{6.8\times10^{-14}}

\newcommand{\XiEndGap}{0.0026}

\newcommand{\XiWidthGap}{0.32}

\newcommand{\CfmMImp}{fifty}

\newcommand{\YBinLo}{0.02623}
\newcommand{\YBinHi}{0.03404}

\newcommand{\YBinPc}{25.93}
\newcommand{\YUnifLo}{0.02727}
\newcommand{\YUnifHi}{0.03243}

\newcommand{\YUnifPc}{17.28}
\newcommand{\YCommLo}{0.02963}
\newcommand{\YCommHi}{0.02963}

\newcommand{\YCommPc}{0.00}
\newcommand{\RefMeanRho}{0.65}

\newcommand{\PolMultLo}{1.31}
\newcommand{\PolMultHi}{1.70}
\newcommand{\PolMultInd}{1.48}
\newcommand{\PolMultRat}{2.00}
\newcommand{\PolImputeLo}{-11.5}
\newcommand{\PolImputeHi}{14.9}
\newcommand{\PolRatGap}{17.5}
\newcommand{\PolShareLo}{0.062}
\newcommand{\PolShareHi}{0.800}
\newcommand{\PolShareSpread}{6.9\times 10^{-18}}
\newcommand{\PolRate}{2}

\newcommand{\FigPolyLo}{0.215}
\newcommand{\FigPolyHi}{0.425}
\newcommand{\FigPolyCutLo}{0.215}
\newcommand{\FigPolyCutHi}{0.329}
\newcommand{\FigPolyCutPc}{45.8}
\newcommand{\FigStatHstar}{0.3333}
\newcommand{\FigStatLo}{0.2583}
\newcommand{\FigStatHi}{0.4450}
\newcommand{\FigStatInd}{0.3633}
\newcommand{\FigStatPc}{51.4}
\newcommand{\FigRankMOneLo}{0.2275}
\newcommand{\FigRankMOneHi}{0.5950}

\newcommand{\FigRankSliceLo}{0.3246}
\newcommand{\FigRankSliceHi}{0.4655}
\newcommand{\FigRankSlicePc}{28}
\newcommand{\FigRankCutHi}{0.4900}
\newcommand{\FigRankCutArea}{59.2}
\newcommand{\FigRankTypes}{5}

\newcommand{\FigRankSupport}{0, 0.35, 0.7, 1.05, 1.4}
\newcommand{\FigRankMass}{0.15, 0.25, 0.25, 0.2, 0.15}
\newcommand{\FigSatSupport}{0.3, 0.65, 1}
\newcommand{\FigSatMass}{0.5, 0.3, 0.2}

\newcommand{\ChainWunrestricted}{25.93}

\newcommand{\WgtBlockUnwDDG}{0.050}
\newcommand{\WgtBlockUnwUsual}{0.354}
\newcommand{\WgtBlockWgtDDG}{0.100}
\newcommand{\WgtBlockWgtUsual}{0.544}
\newcommand{\WgtFixedDDG}{0.050}
\newcommand{\WgtFixedUsual}{0.529}

\newcommand{\WgtSweepHi}{0.055}
\newcommand{\WgtSweepLo}{0.033}

\newcommand{\SizeAB}{399}
\newcommand{\SizeADDG}{0.035}
\newcommand{\SizeAMcse}{0.015}
\newcommand{\SizeANsim}{200}
\newcommand{\SizeAPairDiff}{0.360}
\newcommand{\SizeAPairSE}{0.034}
\newcommand{\SizeAPig}{0.000}
\newcommand{\SizeAProd}{0.100}
\newcommand{\SizeAQDDGQa}{0.024}
\newcommand{\SizeAQDDGQb}{0.077}
\newcommand{\SizeAQDDGQc}{0.137}
\newcommand{\SizeAQDDGQd}{0.256}
\newcommand{\SizeAQDDGQe}{0.471}
\newcommand{\SizeAQPigQa}{0.846}

\newcommand{\SizeAQUsualQa}{0.000}
\newcommand{\SizeAQUsualQb}{0.001}
\newcommand{\SizeAQUsualQc}{0.002}
\newcommand{\SizeAQUsualQd}{0.013}
\newcommand{\SizeAQUsualQe}{0.073}
\newcommand{\SizeAUsual}{0.395}
\newcommand{\SizeBB}{199}
\newcommand{\SizeBDDG}{0.025}
\newcommand{\SizeBMcse}{0.020}
\newcommand{\SizeBNsim}{120}
\newcommand{\SizeBPig}{0.000}
\newcommand{\SizeBProd}{0.192}
\newcommand{\SizeBUsual}{0.375}

\newcommand{\ArmBoundAll}{0.2859}
\newcommand{\ArmBoundTwo}{0.2859}
\newcommand{\ArmVone}{1.505}
\newcommand{\ArmVtwo}{1.665}
\newcommand{\ArmVu}{1.364}
\newcommand{\GenIncFixed}{0.035}
\newcommand{\GenIncLout}{0.130}
\newcommand{\GenIncPooled}{0.100}
\newcommand{\GenInflFixed}{0.060}
\newcommand{\GenInflLout}{0.050}
\newcommand{\GenInflPooled}{0.055}
\newcommand{\GenN}{200}
\newcommand{\GenSE}{0.0154}

\newcommand{\ProjDim}{two}
\newcommand{\ProjEigMin}{4.53}
\newcommand{\ProjEigPi}{0.515}
\newcommand{\ProjFull}{eighteen}
\newcommand{\ProjSizeBonf}{0.060}
\newcommand{\ProjSizeMM}{0.045}
\newcommand{\ProjSizeN}{200}
\newcommand{\ProjSizePi}{0.45}
\newcommand{\ProjSizeSE}{0.0154}

\newcommand{\PropN}{four}

\newcommand{\SizeIntIndPc}{0.5}
\newcommand{\SizeIntN}{200}

\newcommand{\SizeIntPis}{three}
\newcommand{\SizeIntPub}{0.060}
\newcommand{\SplitIncGam}{0.6183}
\newcommand{\SplitIncMed}{0.1977}
\newcommand{\SplitIncP}{0.3955}
\newcommand{\SplitIncShare}{0.17}
\newcommand{\SplitInflGam}{0.1113}
\newcommand{\SplitInflMed}{0.0559}
\newcommand{\SplitInflP}{0.1118}
\newcommand{\SplitInflShare}{0.46}
\newcommand{\SplitN}{100}
\newcommand{\TThreeArmF}{2.41}
\newcommand{\TThreeArmFh}{21.01}
\newcommand{\TThreeArmFr}{46.00}
\newcommand{\TThreeInc}{0.9117}

\newcommand{\TThreeInfl}{0.5716}

\newcommand{\TThreeInflRaw}{1.0000}
\newcommand{\TThreeInflRawPi}{0.150}
\newcommand{\TThreeNexp}{999{,}144}
\newcommand{\TThreeNexpInc}{999{,}161}
\newcommand{\TThreeNspend}{813{,}014}
\newcommand{\TThreeNspendPast}{809{,}828}
\newcommand{\TThreePubSpend}{0.9512}

\newcommand{\TThreeSpend}{0.8412}

\newcommand{\TimDobsEndpoints}{0.1345}
\newcommand{\TimDobsMatrixMax}{0.1672}
\newcommand{\TimDobsOld}{0.2859}
\newcommand{\TimDobsOldEnd}{0.2209}
\newcommand{\TimDobsSegment}{0.1778}
\newcommand{\TimGamma}{0.2533}
\newcommand{\TimPiStar}{0.45}

\newcommand{\CompHmFiveHi}{0.069}
\newcommand{\CompHmFiveLo}{0.035}

\newcommand{\CompHmTFHi}{0.087}
\newcommand{\CompHmTFLo}{0.069}

\newcommand{\CompNholes}{0}
\newcommand{\CompNswept}{86}

\newcommand{\RankArtXid}{0.0261}
\newcommand{\RankArtXidPct}{3}

\newcommand{\RankTau}{0.1}

\newcommand{\RankXiaZeroRatio}{1.20}

\newcommand{\RankXibZeroRatio}{1.22}

\newcommand{\RankXidDlo}{0.7016}

\newcommand{\RankXidFourRatio}{1.41}

\newcommand{\RankXidTwoRatio}{1.41}

\newcommand{\RankXidZeroRatio}{1.42}

\newcommand{\RankXieZeroRatio}{1.54}

\newcommand{\CfmBaseMn}{0.0041}
\newcommand{\CfmBaseMp}{-0.0023}
\newcommand{\CfmBaseMw}{0.0628}
\newcommand{\CfmBaseSE}{0.0112}
\newcommand{\CfmBaseTn}{0.36}
\newcommand{\CfmNeg}{2}

\newcommand{\ExpoSpDf}{7}
\newcommand{\ExpoSpF}{1.18}
\newcommand{\ExpoSpMaxT}{2.17}
\newcommand{\ExpoSpP}{0.314}
\newcommand{\ExpoSpRate}{0.071}
\newcommand{\ExpoVixDf}{7}
\newcommand{\ExpoVixF}{2.25}
\newcommand{\ExpoVixMaxT}{2.50}
\newcommand{\ExpoVixP}{0.028}
\newcommand{\ExpoVixRate}{0.060}

\newcommand{\DdgCondOne}{2}
\newcommand{\DdgCondTwo}{2}
\newcommand{\DdgEffH}{42,312}
\newcommand{\DdgEffR}{65.4}
\newcommand{\DdgEigOne}{4.98e-04}
\newcommand{\DdgEigTwo}{4.77e-04}
\newcommand{\DdgFullDim}{eighteen}
\newcommand{\DdgFullMaj}{43}
\newcommand{\DdgFullOne}{46}
\newcommand{\DdgFullTwo}{182}
\newcommand{\DdgMaxH}{0.00006}
\newcommand{\DdgMaxR}{0.019}
\newcommand{\DdgN}{809,828}
\newcommand{\DdgNh}{74,374}
\newcommand{\DdgNr}{69}
\newcommand{\DdgSumCond}{54}
\newcommand{\DdgSumEig}{6.7e-04}

\newcommand{\CluBaseSE}{0.0091}
\newcommand{\CluBaseSEhc}{0.0097}
\newcommand{\CluDates}{1,790}
\newcommand{\CluN}{6}
\newcommand{\CluRatio}{0.88}
\newcommand{\CluRejCl}{4}

\newcommand{\ShareRatio}{1.00}

\newcommand{\AssignMlo}{0.317}
\newcommand{\AssignMhi}{0.550}
\newcommand{\AssignYlo}{0.02623}
\newcommand{\AssignYhi}{0.03404}

\newcommand{\ReaEtaPoint}{0.59}
\newcommand{\ReaRelPct}{2}

\newcommand{\ReaYhi}{0.0340}
\newcommand{\ReaYlo}{0.0262}
\newcommand{\ReaZwidth}{0.333}

\newcommand{\ConDhiT}{-0.0002}
\newcommand{\ConDhiU}{0.0055}

\newcommand{\ConDloT}{-0.0377}
\newcommand{\ConDloU}{-0.0300}

\newcommand{\ConLhiT}{0.672}

\newcommand{\ConLloT}{0.000}

\newcommand{\ConMpSE}{0.075}
\newcommand{\ConMpZero}{-0.091}

\newcommand{\ConPiN}{0.677}
\newcommand{\ConPzero}{0.009}
\newcommand{\ConQzero}{11.52}
\newcommand{\ConRejOne}{6}
\newcommand{\ConRejOneU}{4}
\newcommand{\ConRejThree}{5}

\newcommand{\ConRhiT}{0.992}
\newcommand{\ConRlo}{0.000}
\newcommand{\ConTzero}{7.98}

\newcommand{\ConTzeroPthree}{0.046}

\newcommand{\TimBlkExpCty}{0.1551}

\newcommand{\TimBlkExpYr}{0.1469}

\newcommand{\TimBlkPastCty}{0.1960}
\newcommand{\TimBlkPastCtyRatio}{1.102}
\newcommand{\TimBlkPastYr}{0.1914}
\newcommand{\TimBlkPastYrRatio}{1.076}
\newcommand{\TimChkExpCtyAsc}{0.1526}

\newcommand{\TimComExp}{0.1260}
\newcommand{\TimComPast}{0.1778}
\newcommand{\TimDobsBlock}{0.1960}

\newcommand{\TimDobsRatioPct}{10}

\newcommand{\TimFineGap}{0.00003}
\newcommand{\TimFinePast}{0.17776}

\newcommand{\TimFinePiPast}{0.447}
\newcommand{\TimKappaFactor}{0.907}
\newcommand{\TimNcty}{eleven}
\newcommand{\TimNrand}{500}
\newcommand{\TimNstart}{six}
\newcommand{\TimNyr}{seven}

\newcommand{\TimXiaKmaxCom}{3.79}
\newcommand{\TimXiaKmaxRev}{3.44}
\newcommand{\TimXiaKminCom}{3.16}
\newcommand{\TimXiaKminRev}{2.87}

\newcommand{\TimXieKmaxCom}{17.44}
\newcommand{\TimXieKmaxRev}{15.82}
\newcommand{\TimXieKminCom}{11.31}
\newcommand{\TimXieKminRev}{10.26}

\newcommand{\BtwoAnchorH}{0.261}
\newcommand{\BtwoAnchorPc}{27.33}
\newcommand{\BtwoAnchorUnderPc}{5}
\newcommand{\BtwoFrozenMhi}{0.5500}
\newcommand{\BtwoFrozenMlo}{0.3167}
\newcommand{\BtwoFrozenOverPc}{17}
\newcommand{\BtwoFrozenPc}{33.66}
\newcommand{\BtwoHhi}{0.269}
\newcommand{\BtwoHlo}{0.253}
\newcommand{\BtwoHm}{-0.085}
\newcommand{\BtwoMhi}{0.5742}
\newcommand{\BtwoMlo}{0.3810}
\newcommand{\BtwoPc}{28.79}
\newcommand{\BtwoTheta}{2}
\newcommand{\BtwoXi}{2}
\newcommand{\BtwoYhi}{0.07195}
\newcommand{\BtwoYlo}{0.05384}
\newcommand{\HzAvg}{0.15}

\newcommand{\HzBtwoUpThree}{28.02}
\newcommand{\HzBtwoUpTwo}{16.99}
\newcommand{\HzNeed}{4}

\newcommand{\HzRefTwTen}{22.22}
\newcommand{\HzRefTwThree}{14.81}
\newcommand{\HzRefTwTwo}{10.37}

\newcommand{\HzRefUpNone}{25.93}

\newcommand{\HzRefUpThree}{20.74}
\newcommand{\HzRefUpTwo}{12.96}

\theoremstyle{plain}
\newtheorem{proposition}{Proposition}
\newtheorem{theorem}{Theorem}
\newtheorem{corollary}{Corollary}
\newtheorem{lemma}{Lemma}
\theoremstyle{definition}
\newtheorem{definition}{Definition}
\newcommand{\Var}{\operatorname{Var}}
\newtheorem{assumption}{Assumption}
\newtheorem{example}{Example}
\theoremstyle{remark}
\newtheorem{remark}{Remark}

\newcommand{\Prob}{\mathbb{P}}
\newcommand{\E}{\mathbb{E}}
\newcommand{\Cov}{\operatorname{Cov}}
\newcommand{\Zfeas}{\mathcal{Z}}          

\newcommand{\Ylo}{\underline{Y}}
\newcommand{\Yhi}{\overline{Y}}
\newcommand{\lamout}{\lambda_{\mathrm{out}}}
\newcommand{\lambar}{\bar{\lambda}}

\newcommand{\Mstat}{M_{S}}                
\newcommand{\Frho}{F_{\rho}}
\newcommand{\Qrho}{Q_{\rho}}
\newcommand{\Mlo}{\underline{M}}
\newcommand{\Mhi}{\overline{M}}
\newcommand{\Mfeas}{\mathcal{M}}
\newcommand{\Mfrozen}{\mathcal{M}^{F}}   
\newcommand{\Bset}{\mathcal{B}}           

\title{Macroeconomics under Partially Identified Expectations}
\author{Carlos  Chavez  \thanks{Center for the Economics of Human Development,
Department of Economics, University of Chicago. Email:
\href{mailto:cchavezpadilla@uchicago.edu}{cchavezpadilla@uchicago.edu}.
Codex and Fable~5 were used for proofreading, for writing and checking the code behind
the numerical exhibits and the estimation, and for other tasks of execution. The research
question, the model, the theorems and their proofs, the empirical design, the reading of
the results and all remaining errors are the author's own.}}
\date{August 2026}

\begin{document}

\maketitle

\begin{abstract}
This paper shows how to construct the identified set for a macroeconomic counterfactual when the distribution of expectations mechanisms is known but their assignment across households is not. Under a scalar responsiveness channel, the assignment reaches the equilibrium through the responsiveness among unconstrained households. Rearrangement bounds this statistic sharply. Because household composition responds to the assignment, the equilibrium restricts the admissible assignments through a fixed point. The image gives sharp bounds on the aggregate. I test it in a reference economy, where the identified set spans \YBinPc{} percent of its midpoint, and \HzRefUpTwo{} percent when no household type becomes constrained at more than twice the average rate. Average responsiveness by income or liquidity group does not narrow the set at any sample size, while a classification refining the economic state identifies the statistic. In euro area survey data, whether a precise spending contrast restricts the counterfactual depends on an unidentified measurement scale.

\end{abstract}

\vspace{1em}

\vspace{0.5em}

\clearpage

\section{Introduction}
\label{sec:intro}

Consider two economies that report the same share of hand-to-mouth households and the same distribution of expectations, so that in both half the population updates like a rational forecaster and half discounts news about the aggregate by the same amount. A survey sees the same marginals in the two economies, but it does not see how these characteristics are distributed jointly. The attentive forecasters may be savers in one economy and households living off current income in the other, and that difference alone can change the response to a monetary shock. Balance sheets determine who can respond to a change in income \citep{kaplan2014, auclert2019}, while expectations determine how households respond when their information is incomplete \citep{coibion2015, gabaix2020}, so the aggregate also depends on how the two characteristics line up across households.\footnote{\citet{broer2026} document this relationship jointly for expectations and wealth.} The two marginals leave that joint allocation open, and I call it the assignment.

This paper studies how to construct a macroeconomic counterfactual when the assignment of expectations mechanisms across households is only partially identified. Knowing how common each mechanism is, and even knowing exactly how each mechanism behaves, does not pin down which households hold it, and therefore it does not pin down the response of the economy to a policy. Instead of imputing the unobserved joint distribution, I characterize the set of assignments consistent with the available information and keep only those that an equilibrium supports. The image of that set under the equilibrium gives sharp bounds on the aggregate policy response, so the counterfactual is a set, and most of the paper is about computing it and about the data that make it smaller. I summarize expectations heterogeneity with responsiveness, the loading that determines how strongly expectations affect spending, and in most of the analysis responsiveness can follow an arbitrary distribution, with finite support and the binary rational-or-alternative case as special cases.

The construction starts by reducing the joint distribution to one statistic. Constrained households consume current resources, so responsiveness does not affect their choices, while among unconstrained households expectations heterogeneity enters the forward-looking decision through a scalar loading. When that loading is the same across the environments the counterfactual compares, and resources and transition saving do not depend on responsiveness through another channel, an assignment reaches the equilibrium only through the constrained share and the responsiveness located among unconstrained households. Two assignments that agree on these objects produce the same equilibrium. Conditional on the two marginals, that statistic has sharp rearrangement bounds, an interval whose endpoints are quantile integrals generated by the two extreme couplings.\footnote{Atoms are allowed and continuity is unnecessary. The bounding arguments follow the classical results in \citet{frechet1951}, \citet{hoeffding1940}, \citet{cambanis1976} and \citet{manski2003}.} The bounds keep a closed form when only the mean and the support of responsiveness are known, and a two-point distribution at the ends of the support attains them, so that distribution generates the most assignment ambiguity among all distributions with the same mean and support.

General equilibrium adds a second requirement. When household composition responds to the assignment, the constrained share at which the rearrangement bounds are evaluated is itself an equilibrium outcome, and an assignment is admissible only if the composition it induces allows it. The feasible set is therefore a fixed point, and computing the bounds once at a frozen composition is not a conservative shortcut, because it can admit assignments that no equilibrium supports and exclude assignments that are feasible. I give conditions under which the feasible set is an interval and the aggregate is bounded by its two extremal assignments. In a heterogeneous-agent economy these conditions follow from an accounting identity. Saving among unconstrained households is income minus consumption, and together with goods-market clearing and stationarity this makes the effect of responsiveness on consumption offset its effect on saving inside the equilibrium comparative static. Responsiveness located among unconstrained households then raises the absolute aggregate response, while responsiveness located among constrained households lowers it, and policy transmits least effectively when the households most responsive to aggregate news are also the ones least able to act on it.

The set left undetermined is not small. In a reference economy with proportional income incidence, where composition does not respond, the identified set for the aggregate spans \YBinPc{} percent of its midpoint. Holding mean responsiveness and every other primitive fixed, spreading the two-point distribution into a uniform distribution over the same support narrows the span to \YUnifPc{} percent, while giving every household the same responsiveness removes assignment uncertainty altogether. The natural default of imputing independence between economic state and responsiveness places the aggregate near the middle of the set, although the true response can lie almost fifteen percent away. At proportional incidence that imputation also makes the constrained share cancel from the aggregate response, so it removes a transmission channel that is present under every other admissible assignment. A second benchmark raises income incidence and the sensitivity of transitions to saving, so that composition responds, and there the identified set spans \BtwoPc{} percent of its midpoint, while freezing composition understates or overstates it depending on where the composition is frozen.

The assignments in the identified set differ in how exposed each type of household is to becoming constrained, and these hazard profiles are primitives the aggregate system does not distinguish. Bounding them shows how much of the set rests on extreme profiles. In the reference economy the extremal assignments require one type to become constrained at \HzNeed{} times the average rate and the other never to become constrained, and if no type's hazard exceeds twice the average the identified set still spans \HzRefUpTwo{} percent of its midpoint. The width of the counterfactual set is therefore a statement about how segregated expectations mechanisms can be across economic states, and the paper gives the mapping from one to the other.

The same construction says which data are informative. Average responsiveness by income or liquidity group does not narrow the set, even with an arbitrarily large sample, because such averages restrict the joint distribution of responsiveness and the observed group, while the statistic depends on the joint distribution of responsiveness and the economic state. Without a restriction linking the two, the relationship between group and state can change while the group averages stay where they are. When the classification refines the state partition, on the other hand, group shares and group averages point identify the statistic, and a repeated cross-section is enough.

I then ask how much an actual household survey recovers. I use the European Central Bank's Consumer Expectations Survey, which records expectations and spending for the same household in the same month and allows me to build a predetermined liquidity proxy for the economic state and cross it with income quintiles. Under external macroeconomic signals I find no detectable heterogeneity across cells in either expectations or spending, and inverting the test on the projected spending contrast gives a precise upper bound on that contrast. Carrying it into the model requires maintained mappings between the survey and the model and a composite scale the survey does not identify, so the exercise shows what an observable spending contrast can and cannot do for the identified set. At proportional income incidence the contrast is zero under every admissible assignment, although the aggregate keeps moving with the assignment, so the observable has the wrong rank to recover the relevant variation whatever its precision. Away from proportional incidence the contrast becomes sensitive to the assignment again, but it restricts the set only for values of the scale inside a narrow window. A classification of the kind the theory needs exists in the Consumer Finance Monthly survey, and re-estimating the design of \citet{ekici2026} delivers an assignment statistic from group shares and group averages, conditional on reading a balance-sheet classification as the economic state and a forecast response as the consumption loading.

The closest macroeconomic literature shows that the pairing between behavioural sensitivity and economic exposure can affect aggregate outcomes. \citet{guerreiro2023} summarizes the interaction between cyclical exposure and beliefs with a correlated-disagreement object. \citet{patterson2023} writes the aggregate marginal propensity to consume as an average plus a covariance with individual income sensitivity, imputes the pairing from demographics, and finds that it raises the aggregate propensity out of labour income by six percentage points. \citet{lrww2026} pair elicited expectations with model-implied responses and find that the covariance amplifies the aggregate consumption decline by about fifty-six percent, while \citet{hanksson2025} observe consumption and balance sheets for an entire population and find a covariance close to zero. \citet{macaulay2026} characterizes the general-equilibrium effect of heterogeneous expectations through a small set of cross-sectional statistics under a specified process for expectation formation, and \citet{macaulaymoberly2026} measure heterogeneous laws of motion for household inflation expectations in a survey and find that calibrating a model to that heterogeneity, instead of to average parameters, raises the response of aggregate consumption to an inflation shock substantially. Other work determines the pairing inside a fully specified environment \citep{broer2026, pfaeuti2026}, and the interaction between belief heterogeneity and the wealth distribution appears more broadly in \citet{bigio2025} and \citet{dattasethi2023}. These papers estimate or model the pairing, while this paper asks what can be said about the counterfactual when the pairing is not known.

A related identification literature studies joint distributions known only through their marginals. \citet{franguridiliu2026} characterizes sharp identified sets for parameters defined by moments of such a distribution and develops inference for them. \citet{lpt2026} estimates a heterogeneous-agent block using the fact that individual decisions reach the aggregate through a finite vector of statistics, and \citet{luo2026} bounds an unknown bilateral coupling in a production network without closing the assignment through equilibrium. Relative to this work, the identified set here is an equilibrium object, because the distribution of economic states responds to the candidate assignment, and low dimension of the statistic does not imply point identification.

Section~\ref{sec:assignment} reduces the assignment to one statistic and bounds it. Section~\ref{sec:ge} constructs the equilibrium-consistent counterfactual set, and Section~\ref{sec:tractable} derives its properties in a heterogeneous-agent economy and computes its size. Section~\ref{sec:empirical} studies which data restrict it, and Section~\ref{sec:conclusion} concludes. The proofs, the numerical validation and the higher-rank case are in the appendices, together with the inference for the survey exercise and the dated-news application.

\section{The assignment problem}
\label{sec:assignment}

A unit mass of households is indexed by two characteristics. The first is an economic state
$s \in \{C, S\}$, where $C$ denotes a household whose consumption tracks current resources and
$S$ a household on an intertemporal margin. The second is an expectations responsiveness
$\rho \in [0,\bar\rho]$ with $\bar\rho < \infty$, which scales how strongly the household
incorporates news about the aggregate into its decision. I measure it in loading units and
normalize it so that rational expectations correspond to $\rho = 1$, with values below one
representing underreaction and values above one overreaction.\footnote{The normalization is a
choice of units. Since $\rho$ is the object through which expectations reach behaviour, two
households whose beliefs differ in a way that leaves this loading unchanged are the same household
for the aggregate.} The identification problem is posed for an arbitrary distribution of
responsiveness, and the two-type economy that motivates it appears later as a special case.

The population is described by a joint law $\Prob(s,\rho)$ with marginals
\begin{equation}
  h \;=\; \Prob(s = C),
  \qquad
  \Frho \;=\; \text{the law of } \rho ,
  \label{eq:marginals}
\end{equation}
and I write $\Qrho$ for the quantile function of $\Frho$. I refer to $\Prob(s,\rho)$ as the
\emph{assignment}. The two marginals do not determine it, since any law with those marginals is
admissible, and the set of such laws is the transportation polytope of couplings of $\Frho$ with a
Bernoulli marginal. The sharp bounds of Theorem~\ref{thm:sharp-M} need only $\E[\rho] < \infty$.
Boundedness is used in \eqref{eq:lipschitz} and in Theorem~\ref{thm:moments}, and it cannot be
dropped there, because under $\Frho$ exponential with unit mean $\Qrho(u) = -\log(1-u)$ is
unbounded and \eqref{eq:leibniz} gives $\Mhi'(h) = \log(1-h)$ and $\Mlo'(h) = \log h$, which
diverge as the constrained share approaches one and zero.

\begin{definition}[Assignment]
\label{def:assignment}
An assignment is a joint law $\Prob$ on $\{C,S\} \times [0,\bar\rho]$ whose marginals are
$h$ and $\Frho$. The identified set for any aggregate is its range over admissible assignments,
holding the marginals fixed.
\end{definition}

In this section $h$ and $\Frho$ are known exactly, so the results are statements about
identification conditional on a known pair of marginals, and the aggregate can fail to be
identified even then. From Section~\ref{sec:ge} onward $h$ is an equilibrium outcome and is no
longer something to condition on.

Let $y(s,\rho)$ denote the household-level object that aggregates, and suppose for the moment
that it does not depend on the aggregate itself. Writing $d(\rho) = y(C,\rho) - y(S,\rho)$ for
its cross-difference, $\E_{\Prob}[y] = \E[y(S,\rho)] + \E_{\Prob}[d(\rho)\mathbf{1}\{s = C\}]$, so
the coupling reaches the aggregate only through the second term. If $y$ is additively separable,
$y(s,\rho) = a(s) + b(\rho)$, then $d$ is constant, $\E_{\Prob}[y] = \E[a] + \E[b]$ depends on the
two marginals alone and the assignment is irrelevant. If $d$ is non-constant on a set of positive
$\Frho$ measure, the extreme couplings give different values and the aggregate moves.

\begin{remark}[When statistical matching is harmless]
\label{rem:matching}
With $h \in (0,1)$, imputing a joint distribution by matching on the two marginals leaves an
aggregate unaffected if and only if $d(\rho)$ is constant $\Frho$-almost surely. Additive
separability is the leading case, and it is a property of the response function that can be
checked without observing the joint. Imputing one joint distribution is common practice, and the
condition says when that practice is safe for the aggregate at hand.
\end{remark}

The heterogeneous-agent economy below has two features that are standard in that literature.
Constrained households consume current income and carry no forward-looking term, so
responsiveness does nothing for them. Unconstrained households are forward looking, and
expectations heterogeneity reaches their decision through a single scalar loading that is the same
across the environments the counterfactual compares. Neither feature requires the response to be
linear in any particular index of expectations. Since the assignment can only act through that
loading, I take the responsiveness variable to be the loading itself, and under these two features
the aggregate depends on the assignment only through one number.

\begin{definition}[Assignment statistic]
\label{def:Mstat}
\begin{equation}
  \Mstat \;=\; \E_{\Prob}\!\left[\rho \, \mathbf{1}\{s = S\}\right],
  \label{eq:Mstat}
\end{equation}
the expectations responsiveness located among unconstrained households.
\end{definition}

\begin{figure}[H]
  \centering
  \begin{subfigure}[t]{0.48\textwidth}
    \centering
    \includegraphics[width=\linewidth]{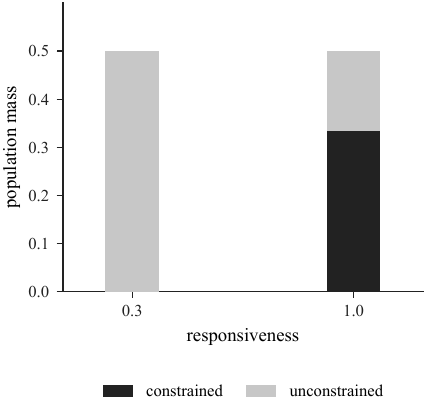}
    \caption{Responsiveness among the constrained}
  \end{subfigure}
  \hfill
  \begin{subfigure}[t]{0.48\textwidth}
    \centering
    \includegraphics[width=\linewidth]{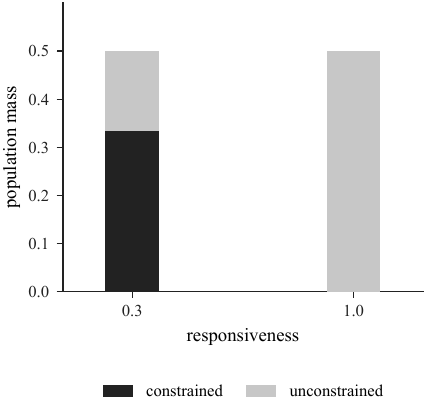}
    \caption{Responsiveness among the unconstrained}
  \end{subfigure}
  \caption{Same marginals, different assignments}
  \label{fig:assignments}
  \begin{minipage}{0.95\textwidth}
  \vspace{0.5em}
  \footnotesize
  \emph{Notes.} Two responsiveness types with mass one half each and a constrained share of
  \RefHbar. The bars have the same heights in both panels because the responsiveness distribution
  is the same, and the dark area has the same size because the constrained share is the same. In
  panel (a) every constrained household is of the responsive type and in panel (b) none is. The
  assignment statistic is \AssignMlo{} in (a) and \AssignMhi{} in (b). These are the extremal
  assignments of the economy of Section~\ref{sec:tractable}, and the aggregate responses they
  deliver, \AssignYlo{} and \AssignYhi, are the endpoints of an identified set spanning \YBinPc{}
  percent of its midpoint.
  \end{minipage}
\end{figure}

The statistic is not a normalized average. It carries the mass of the unconstrained as well as
their responsiveness, being the product $\Prob(s=S)\,\E[\rho \mid s=S]$, and under independence
of the two characteristics it equals $(1-h)\,\E[\rho]$, which is the benchmark against which
sorting is measured. Figure~\ref{fig:assignments} shows two populations that agree on the
distribution of responsiveness and on the share of constrained households and differ only in which
households are which. No survey reporting either distribution can tell them apart, and yet the
aggregate is not the same in the two.

\begin{theorem}[Sufficient assignment statistic]
\label{thm:sufficient}
Suppose constrained households consume $\xi Y$, with no dependence on $\rho$, and unconstrained
households consume
\begin{equation}
  c_{S}(\rho) \;=\; A(Y, r) \;+\; B(Y, r)\,\rho ,
  \label{eq:cS-general}
\end{equation}
that unconstrained households have current resources $Y$, with no dependence on $\rho$, so that
saving per unconstrained household is $Y - c_{S}(\rho)$, and that the distributional state evolves
through a hazard depending on the average of that saving. Then the joint law $\Prob(s,\rho)$
enters the equilibrium system only through the pair $(h, \Mstat)$, for any functions $A$ and $B$.
Two assignments with the same $h$ and the same $\Mstat$ induce the same equilibrium, whatever else
distinguishes them.
\end{theorem}

\begin{proof}
Aggregate consumption is
\begin{equation*}
  C \;=\; h\,\xi Y
  \;+\; \int_{s=S} \left(A + B\,\rho\right) d\Prob
  \;=\; h\,\xi Y \;+\; (1-h)\,A \;+\; B \,\Mstat ,
\end{equation*}
where the second equality uses only that the loading enters once and holds for every $h$,
including $h = 1$, where $\Mstat = 0$ and the last term drops. For $h < 1$ average saving per
unconstrained household is $Y - A - B\,\Mstat/(1-h)$ by the resource condition, again a function of
$(Y, h, \Mstat)$ alone, so both blocks of the equilibrium system depend on $\Prob$ only through
$(h, \Mstat)$. At $h = 1$ that average is not defined, but the state marginal is then degenerate
and the only admissible assignment places every household in $C$, so the conclusion holds
trivially. Any further feature of the assignment, including higher moments of $\rho$ among the
unconstrained and the shape of $\Frho$ within each state, is invisible to the equilibrium.
\end{proof}

The resource condition is necessary. Restricting consumption alone leaves the saving side free,
and a hazard reading a saving object that carries its own dependence on responsiveness can
separate assignments that agree on $(h, \Mstat)$. Let $\Frho$ put mass $1/3$ on each of
$\{0,1,2\}$ and take $h = 1/2$. The constrained masses $(1/6,1/6,1/6)$ and $(1/4,0,1/4)$ are both
admissible and both give $\Mstat = 1/2$, while $\E\!\left[\rho^{2}\mathbf{1}\{s=S\}\right]$ is
$5/6$ under the first and $2/3$ under the second, so if unconstrained resources were $Y + \rho^{2}$
instead of $Y$ a saving-dependent hazard would tell the two apart. The economy of
Section~\ref{sec:tractable} satisfies the condition, since \eqref{eq:hazard} defines the saving
object as a function of $Y$, $h$ and $\Mstat$.

Theorem~\ref{thm:sufficient} restricts nothing about how behaviour depends on an index of
expectations a survey might report, because responsiveness names the loading itself. For a single
policy experiment, calling the coefficient on $\rho$ the household's responsiveness is a
normalization. The restriction is that the same household-specific $\rho$ factors out of the
unconstrained response in every environment the counterfactual visits, while the coefficient
$B(Y, r)$ that carries the aggregate is common to all households. This is a rank-one restriction on
the response operator across economic environments, and it is stronger than defining an individual
response, since a household that reacts strongly to news about income and weakly to news about the
real rate, next to another household that does the opposite, violates it. When the restriction
holds, the whole dependence of the equilibrium on the matching between economic states and
expectations collapses to one moment of the assignment. The same restriction matters for
measurement, because a responsiveness estimated on one outcome, such as an inflation forecast, is
the consumption loading only if one scalar governs both decisions, and Section~\ref{sec:empirical}
states this as a mapping.

The failure of the restriction is graded. If unconstrained consumption loads on $J$ functions of
responsiveness, $c_{S}(\rho) = A(Y,r) + \sum_{j=1}^{J} B_{j}(Y,r)\,T_{j}(\rho)$, the same
aggregation step shows that the joint law enters only through the constrained share and the vector
$M_{j} = \E[T_{j}(\rho)\mathbf{1}\{s = S\}]$, whose identified set has dimension at most $J$.
Appendix~\ref{app:rank} gives that dimension exactly when responsiveness has finite support, shows
when an additional loading is behaviourally redundant, and characterizes the identified set for the
aggregate at higher rank through a linear program. The rest of the paper works with $J = 1$.

Theorem~\ref{thm:sufficient} is of a familiar kind. Aggregate responses in heterogeneous-agent
economies are governed by a small number of covariances between household sensitivities and
balance-sheet exposures, and those covariances are robust to the model generating them
\citep{auclert2019}. That program estimates the object, while the question here is what is
identified when it cannot be estimated, which calls for its range.

\begin{theorem}[Sharp conditional identification]
\label{thm:sharp-M}
Fix $\Frho$ and $\Prob(s=S) = 1-h$ with $h \in (0,1)$. The set of values of $\Mstat$ attainable
by an admissible assignment is exactly the closed interval
\begin{equation}
  \left[\,\Mlo(h),\ \Mhi(h)\,\right],
  \qquad
  \Mlo(h) = \int_{0}^{1-h} \Qrho(u)\,du ,
  \qquad
  \Mhi(h) = \int_{h}^{1} \Qrho(u)\,du ,
  \label{eq:sharp-M}
\end{equation}
every intermediate value is attained, and no assumption on $\Frho$ beyond a finite mean is
required. Atoms are permitted.
\end{theorem}

\begin{proof}
Write $\Mstat = \E[\rho X]$ with $X = \mathbf{1}\{s = S\}$ a Bernoulli variable with
$\E[X] = 1-h$, the joint being free subject to that marginal. Maximizing and minimizing
$\E[\rho X]$ over couplings of $\Frho$ with a fixed Bernoulli marginal is the classical
rearrangement problem, and for the supermodular function $(x,y) \mapsto xy$ the supremum is
attained by the comonotone coupling and the infimum by the antitone one
\citep{hoeffding1940,frechet1951,cambanis1976}. Since $X$ takes two values, comonotone means
placing $X = 1$ on the largest $1-h$ of the responsiveness distribution, which contributes
$\int_{h}^{1}\Qrho$, and antitone means placing it on the smallest, which contributes
$\int_{0}^{1-h}\Qrho$.

If $\Frho$ has an atom straddling the quantile level $h$, no deterministic cutoff rule has the
required marginal. The coupling formulation does not need one, because a joint law on
$\{C,S\}\times\mathbb{R}_{+}$ may split an atom, assigning part of the mass at that value to
$S$ and the rest to $C$. That is the vertex of the transportation polytope which the quantile
integral computes, and it is why \eqref{eq:sharp-M} is written through $\Qrho$ instead of through
a cutoff of $\Frho$.

For attainment of intermediate values, let $\Prob_{0}$ attain $\Mlo(h)$ and $\Prob_{1}$ attain
$\Mhi(h)$. For $t \in [0,1]$ the mixture $\Prob_{t} = (1-t)\Prob_{0} + t\,\Prob_{1}$ has the
same two marginals, because marginals are linear in the joint, and
$\Mstat(\Prob_{t}) = (1-t)\Mlo(h) + t\,\Mhi(h)$ is continuous and onto.
\end{proof}

Since $\Qrho$ is bounded above by $\bar\rho$, both endpoints are Lipschitz in the constrained
share,
\begin{equation}
  \left|\Mlo(h_{1}) - \Mlo(h_{2})\right| \;\le\; \bar\rho\,\left|h_{1} - h_{2}\right|,
  \qquad
  \left|\Mhi(h_{1}) - \Mhi(h_{2})\right| \;\le\; \bar\rho\,\left|h_{1} - h_{2}\right| ,
  \label{eq:lipschitz}
\end{equation}
hence absolutely continuous and differentiable almost everywhere, with
\begin{equation}
  \Mlo'(h) \;=\; -\,\Qrho(1-h),
  \qquad
  \Mhi'(h) \;=\; -\,\Qrho(h)
  \label{eq:leibniz}
\end{equation}
at every $h$ at which $\Qrho$ is continuous at the relevant argument, which is all but countably
many. The exceptions are the levels at which $\Qrho$ jumps, which occur exactly where the support
of $\Frho$ has a gap, and the two-type benchmark used throughout has a gap between its two atoms,
so its lower bound has a kink at one value of the constrained share.\footnote{Atoms of $\Frho$
produce flat stretches of $\Qrho$ and cause no difficulty by themselves, while gaps in the support
make $\Qrho$ jump and break pointwise differentiability. For this reason the results below are
stated with Lipschitz bound functions in place of differentiable ones.} Both derivatives are
non-positive where they exist, and $\Mlo(h) \le \Mhi(h)$.

\begin{proposition}[When the assignment matters]
\label{prop:nondegenerate}
The interval of Theorem~\ref{thm:sharp-M} has positive width if and only if $h \in (0,1)$ and
$\Frho$ is non-degenerate. Holding composition fixed, set identification of the aggregate therefore
requires both a non-separable response and two non-degenerate marginals, and neither condition
implies the other. Remark~\ref{rem:nondegenerate-ge} shows that once composition responds to the
assignment, a degenerate responsiveness marginal can still leave the identified set for the
aggregate with positive width.
\end{proposition}

\begin{proof}
The width is $\Mhi(h) - \Mlo(h) = \int_{h}^{1}\Qrho - \int_{0}^{1-h}\Qrho$. At $h = 0$ both
integrals equal $\int_{0}^{1}\Qrho$ and at $h = 1$ both are zero, so the width vanishes. For
$h \in (0,1)$ the difference is zero exactly when $\Qrho$ is constant almost everywhere on
$[0,1]$, which is degeneracy of $\Frho$. Conversely a non-degenerate $\Frho$ with $h \in (0,1)$
gives a strictly positive difference because the comonotone and antitone couplings place
distinct quantile ranges on the unconstrained.
\end{proof}

A non-separable response is therefore not enough on its own, because with a degenerate marginal
the coupling is pinned and the aggregate is point identified however non-separable the response
is. Outside those cases the statistic is set identified, and whether the aggregate is set
identified as well depends on the response, since a separable one is invariant to the coupling
however wide the interval for the statistic is.

\begin{example}[The two-type case]
\label{ex:binary}
Let $\Frho$ place mass $q$ at $\rho = 1$ and mass $1-q$ at $\rho = \mu$ with $\mu \in [0,1)$,
which is the rational-or-alternative benchmark. Writing $z = \Prob(s = C, \rho = 1)$ for the
mass of constrained households using the responsive mechanism,
\begin{equation}
  \Mstat \;=\; (q - z) \;+\; \mu\,(1 - h - q + z),
  \qquad
  \frac{d\Mstat}{dz} \;=\; -(1-\mu) \;<\; 0 .
  \label{eq:binary-M}
\end{equation}
The coupling has a single degree of freedom, $z$, and the interval in
Theorem~\ref{thm:sharp-M} reduces to the Fr\'echet--Hoeffding interval for a two-by-two table.
Sorting responsiveness toward the constrained raises $z$ and lowers $\Mstat$.
\end{example}

Example~\ref{ex:binary} is the rational-expectations question in its simplest form, and I use it as
the running illustration. Theorem~\ref{thm:sharp-M} uses the whole responsiveness distribution,
while evidence often delivers less, a mean and a range, and the bounds survive that loss in closed
form.

\begin{corollary}[Mean and support only]
\label{cor:mean-support}
Suppose all that is known about responsiveness is that $\rho \in [a, b]$ with $0 \le a < b$ and
$\E[\rho] = m \in [a, b]$, and let $\Prob(s = C) = h \in (0,1)$. The values of $\Mstat$ attainable
by some responsiveness distribution with that support and mean, coupled in some way with the
state marginal, form the closed interval
\begin{equation}
  \left[\, \max\{(1-h)\,a,\ m - h\,b\},\ \ \min\{(1-h)\,b,\ m - h\,a\} \,\right].
  \label{eq:mean-support}
\end{equation}
For every distribution $\Frho$ with that support and mean, the interval of
Theorem~\ref{thm:sharp-M} lies inside \eqref{eq:mean-support}. Both endpoints are attained by the
two-point distribution that places mass $p = (m-a)/(b-a)$ at $b$ and the rest at $a$.
\end{corollary}

\begin{proof}
For any such $\Frho$ the quantile function takes values in $[a, b]$ and integrates to $m$. Hence
$\Mlo(h) = \int_{0}^{1-h}\Qrho \ge (1-h)\,a$, and also
$\Mlo(h) = m - \int_{1-h}^{1}\Qrho \ge m - h\,b$. In the same way
$\Mhi(h) = \int_{h}^{1}\Qrho \le (1-h)\,b$ and $\Mhi(h) = m - \int_{0}^{h}\Qrho \le m - h\,a$.
For the two-point distribution $\Qrho = a$ on $[0, 1-p)$ and $\Qrho = b$ on $[1-p, 1]$. If
$h \ge p$ the lower quantile integral is $(1-h)\,a$, and $(m - hb) - (1-h)a = (p-h)(b-a) \le 0$, so
it equals the maximum in \eqref{eq:mean-support}. If $h < p$ it is $(1-p)\,a + (p-h)\,b = m - hb$,
and $(1-h)a - (m - hb) = (h-p)(b-a) < 0$, so again it equals the maximum. The upper endpoint
follows by the symmetric argument. Every intermediate value is attained by
Theorem~\ref{thm:sharp-M} applied to the two-point distribution.
\end{proof}

The corollary is an elementary consequence of the rearrangement bounds, and what it adds is a
statement about the marginal. Among all responsiveness distributions with a given mean and support,
the two-point law at the ends of the support generates the most assignment ambiguity, and
Example~\ref{ex:binary} is that law whenever $\mu = a$, $b = 1$ and $q = (m - \mu)/(1 - \mu)$. The
framework therefore runs on a mean and a range alone, at the cost of reporting the envelope.

\section{Constructing equilibrium counterfactuals}
\label{sec:ge}

Once the aggregate is an equilibrium object, the household response depends on the aggregate that
households jointly produce, and the distribution of economic states may move with the assignment.
The constrained share is then an equilibrium outcome, and the rearrangement bounds of
Section~\ref{sec:assignment} have to be evaluated at the composition each candidate assignment
induces. This section turns that requirement into a construction. The counterfactual is the set of
aggregate responses supported by assignments that are compatible with the marginals at their own
equilibrium composition, and the results below say when that set is an interval with its endpoints
at two extremal assignments.

Let the aggregate and the distributional state solve
\begin{equation}
  Y \;=\; \mathcal{G}(Y, h, \Mstat),
  \qquad
  h \;=\; \mathcal{H}(Y, h, \Mstat),
  \label{eq:system}
\end{equation}
where $\mathcal{G}$ is goods-market clearing and $\mathcal{H}$ is the law of motion of the
constrained share evaluated at a stationary distribution. Both depend on the assignment only
through $\Mstat$, by Theorem~\ref{thm:sufficient}. Differentiating and applying Cramer's rule,
\begin{equation}
  \frac{dY}{d\Mstat} \;=\; \frac{N}{D},
  \qquad
  N \;=\; \mathcal{G}_{M}\,(1 - \mathcal{H}_{h}) + \mathcal{G}_{h}\,\mathcal{H}_{M},
  \qquad
  D \;=\; (1 - \mathcal{G}_{Y})(1 - \mathcal{H}_{h}) - \mathcal{G}_{h}\,\mathcal{H}_{Y}.
  \label{eq:cramer}
\end{equation}

\begin{assumption}[Regular branch]
\label{ass:regular}
On a non-empty compact interval $I$ of candidate values of $\Mstat$ there is a unique,
continuously differentiable equilibrium branch $\Mstat \mapsto (Y(\Mstat), h(\Mstat))$ with
$D(\Mstat) > 0$ and $h(\Mstat) \in (0,1)$, and $\mathcal{G}$ and $\mathcal{H}$ are
continuously differentiable in a neighbourhood of that branch. Economies with two admissible
branches are excluded.
\end{assumption}

The differentiability of the two maps is needed separately from that of the branch, since a map
can have partial derivatives at a point without being totally differentiable there, and
\eqref{eq:cramer} is then wrong at that point. The assumption remains an assumption in the
heterogeneous-agent economy below, where Proposition~\ref{prop:existence} reduces the system to a
quadratic and narrows the candidates without delivering existence, uniqueness or a positive
determinant. Compactness of $I$ is part of it too, because without it the extrema below need not be
attained.

\begin{proposition}[Monotonicity and extremal assignments]
\label{prop:endogenous}
Under Assumption~\ref{ass:regular}, if $N$ does not change sign on the feasible set, then $Y$
is monotone in $\Mstat$ on each connected component of that set. If in
addition the feasible set is a non-empty compact interval, the sharp bounds on $Y$ are attained
at its two endpoints.
\end{proposition}

The determinant is positive by Assumption~\ref{ass:regular}, so the sign of the derivative is the
sign of $N$. The decomposition of $N$ into a direct channel $\mathcal{G}_{M}(1-\mathcal{H}_{h})$
and a composition channel $\mathcal{G}_{h}\mathcal{H}_{M}$ is useful for reading which channel
carries the effect, but the condition is on $N$ itself and the two summands need not agree in sign.
Requiring them to agree pointwise is neither necessary nor sufficient, which
Appendix~\ref{app:feasibility} shows in a class of economies where it fails in both directions. A
constant sign of $N$ orders the values of the aggregate within a component and says nothing across
a gap, because the aggregate can move the other way while the statistic passes through an
infeasible interval, so the feasible set has to be an interval for two assignments to describe the
whole range.

\begin{definition}[Feasible set and counterfactual set]
\label{def:Mfeas}
The feasible set for the assignment statistic is
\begin{equation}
  \Mfeas \;=\; \left\{ \Mstat \in I \;:\;
  \Mlo\!\left(h(\Mstat)\right) \;\le\; \Mstat \;\le\; \Mhi\!\left(h(\Mstat)\right) \right\},
  \label{eq:Mfeas}
\end{equation}
and the counterfactual set for the aggregate is its image $Y(\Mfeas)$ along the equilibrium
branch.
\end{definition}

A value of the assignment statistic is admissible when the equilibrium composition it induces is
one at which some coupling achieves that value. The feasible set is therefore a fixed-point object,
and there is no interval of admissible couplings that can be computed before the equilibrium is
solved. Computing the rearrangement bounds once at an initial composition and treating the result
as the admissible range is not a conservative approximation, because it can admit assignments no
equilibrium supports and exclude assignments that are feasible. Figure~\ref{fig:construction} in
Section~\ref{sec:tractable} draws the construction in an economy where composition responds.

Write $h_{M} = dh/d\Mstat$ for the response of composition to the assignment along the regular
branch. Where $h_{M}$ vanishes, the composition is the same at every admissible assignment, the
bounds of Theorem~\ref{thm:sharp-M} are evaluated at one value throughout, and \eqref{eq:Mfeas}
returns exactly the interval a frozen calculation returns. Away from that case the comparison
depends on the anchor. Proposition~\ref{prop:frozen} in Appendix~\ref{app:feasibility} shows, for
the two-type economy, that freezing at a composition the feasible set itself generates gives an
outer set when $h_{M} > 0$, an inner set when $h_{M} < 0$ and the feasible set when $h_{M} = 0$,
so without knowing the sign of the response being ignored one does not know which of the two
errors a frozen calculation makes. An anchor chosen outside the compositions the feasible set generates is covered by
neither case. Composition also carries information. Where $h_{M} \neq 0$, $h$ is strictly monotone
in the statistic, so an observed constrained share would identify the statistic exactly, while
where $h_{M} = 0$ it carries none. The empirical section has no observed $h$, and nothing below uses
that route.

Two extremal assignments describe the whole range only when $\Mfeas$ is an interval, and a
sufficient condition for that uses $h_{M}$ and a bound on the support of responsiveness.

\begin{theorem}[Connectedness of the feasible set]
\label{thm:connected}
Let Assumption~\ref{ass:regular} hold and let $\rho$ be supported on $[0, \bar{\rho}]$. Write
$f_{L}(\Mstat) = \Mstat - \Mlo(h(\Mstat))$ and $f_{U}(\Mstat) = \Mhi(h(\Mstat)) - \Mstat$, so
that $\Mfeas = \{f_{L} \ge 0\} \cap \{f_{U} \ge 0\}$. Both are Lipschitz, and almost everywhere
\begin{equation}
  f_{L}'(\Mstat) \;=\; 1 + \Qrho(1-h)\,h_{M},
  \qquad
  f_{U}'(\Mstat) \;=\; -\,1 - \Qrho(h)\,h_{M}.
  \label{eq:fLfU}
\end{equation}
Then $\Mfeas$ is a compact interval in either of the following cases:
\begin{enumerate}
  \item $h_{M} \ge 0$ throughout $I$, with no further condition;
  \item $h_{M} < 0$ somewhere and $\bar{\rho}\,\sup|h_{M}| \le 1$.
\end{enumerate}
\end{theorem}

\begin{proof}
Both $f_{L}$ and $f_{U}$ are Lipschitz on $I$, since $\Mlo$ and $\Mhi$ are Lipschitz in the
constrained share by \eqref{eq:lipschitz} and $h(\cdot)$ is continuously differentiable by
Assumption~\ref{ass:regular}. A Lipschitz function is differentiable almost everywhere, and at
every such point the chain rule with \eqref{eq:leibniz} gives \eqref{eq:fLfU}. If
$h_{M} \ge 0$ then, since $\Qrho \ge 0$, $f_{L}' \ge 1 > 0$ and $f_{U}' \le -1 < 0$
wherever the derivatives exist. If $h_{M} < 0$ then $\Qrho \le \bar{\rho}$ gives
$f_{L}' \ge 1 - \bar{\rho}|h_{M}| \ge 0$ and $f_{U}' \le -1 + \bar{\rho}|h_{M}| \le 0$ under the
stated condition. A Lipschitz function whose derivative is almost everywhere non-negative is
non-decreasing, so in either case $f_{L}$ is non-decreasing and $f_{U}$ is non-increasing on $I$.
So $\{f_{L} \ge 0\}$ is an up-set of $I$ and $\{f_{U} \ge 0\}$ is a down-set. Each is an
interval and so is their intersection, and $I$ is a compact interval by
Assumption~\ref{ass:regular}, so $\Mfeas$ is a compact interval.
\end{proof}

The condition is sufficient and not necessary, and in the numerical validation of
Appendix~\ref{app:feasibility} economies that fail it still produce interval feasible sets. It can
be checked from the support of responsiveness and the response of composition, both of which the
model delivers. In the economy below the composition response satisfies
$\operatorname{sign}(h_{M}) = \operatorname{sign}\!\left[(1-\xi)Y\right]$, so the first case
applies wherever income incidence is at most one and the aggregate is positive on the branch.

\begin{theorem}[Sharp bounds at extremal feasible assignments]
\label{thm:ge-sharp}
Let Assumption~\ref{ass:regular} and the conditions of Theorem~\ref{thm:connected} hold, and let
$\Mfeas = [\Mlo^{\ast}, \Mhi^{\ast}]$ be non-degenerate. Suppose the aggregate satisfies
$dY/d\Mstat = c(\Mstat)\,Y$ on $\Mfeas$ for a continuous $c > 0$. Then either $Y$ vanishes
identically on $\Mfeas$, or it vanishes nowhere, never changes sign, $|Y|$ is strictly
increasing, and the identified set for the aggregate is
\begin{equation}
  \left[\,\Ylo,\ \Yhi\,\right]
  \;=\;
  \Big[\, \min\big\{Y(\Mlo^{\ast}), Y(\Mhi^{\ast})\big\},\ \
  \max\big\{Y(\Mlo^{\ast}), Y(\Mhi^{\ast})\big\} \,\Big],
  \label{eq:ge-sharp}
\end{equation}
and both endpoints are attained by admissible assignments, meaning joint laws with the
responsiveness marginal and the equilibrium state marginal.
\end{theorem}

\begin{proof}
The hypothesis is a linear homogeneous differential equation in $\Mstat$, so on the interval
$\Mfeas$ the solution is $Y(\Mstat) = Y(\Mlo^{\ast}) \exp\!\big(\int_{\Mlo^{\ast}}^{\Mstat}
c(m) \, dm\big)$. The exponential is strictly positive, so the aggregate vanishes identically
when $Y(\Mlo^{\ast}) = 0$ and otherwise cannot vanish or change
sign and $|Y|$ is strictly increasing. A continuous strictly monotone function on an interval
attains its extrema at the endpoints, and by Theorem~\ref{thm:sharp-M} every value of $\Mstat$
in $\Mfeas$ is attained by an admissible assignment, so both endpoints are attained and the
interval is sharp.
\end{proof}

Admissibility here is the coupling constraint of Theorem~\ref{thm:sharp-M} and nothing more. An
economy can impose further restrictions on which joint laws it can hold, and the heterogeneous-agent
economy of Section~\ref{sec:tractable} does, because stationarity of the distributional state
removes couplings that leave a responsiveness type entirely constrained
(Lemma~\ref{lem:stationary}). The interval \eqref{eq:ge-sharp} is then the closure of the
stationary identified set, and Corollary~\ref{cor:stationary-set} settles whether each endpoint
belongs to it. The hypothesis $dY/d\Mstat = c\,Y$ is an assumption in the abstract system, of the
same kind as the sign condition in Proposition~\ref{prop:endogenous}, and the next section derives
it from the household blocks of a specified economy.

\begin{remark}[When the identified set is non-degenerate]
\label{rem:nondegenerate-ge}
Theorem~\ref{thm:ge-sharp} bounds the aggregate but does not by itself say the bounds differ. A
non-degenerate identified set requires $\Mfeas$ to have positive length, which depends on the
equilibrium and on more than the marginals, and the aggregate not to be identically zero.
Non-degeneracy of $\Frho$ is not on that list, because Proposition~\ref{prop:nondegenerate} holds
the composition fixed. Once composition responds, a degenerate marginal $\delta_{\rho_{0}}$ leaves
the fixed-point condition $\Mstat = \rho_{0}\left(1 - h(\Mstat)\right)$, which can hold on a whole
interval. With $\Frho = \delta_{1}$ and $h(\Mstat) = 1 - \Mstat$ every candidate value is
feasible, and the identified set for the aggregate has positive width with no responsiveness
heterogeneity at all. A sufficient condition for at most one solution is $1 + \rho_{0}h_{M} > 0$
on the branch. An open forward-looking channel, on the other hand, remains necessary, since at
$\psi = 0$ the aggregate does not move with the statistic at any composition.
\end{remark}

\begin{remark}[Without connectedness]
\label{rem:disconnected}
If $\Mfeas$ is not an interval, the differential equation still holds on each connected component
and $|Y|$ is still monotone there, so the sharp extrema over a component sit at its endpoints and
the global bounds are the minimum and maximum over the endpoint values of all components. What does
not follow is that $\inf \Mfeas$ and $\sup \Mfeas$ bracket $Y$, because the differential equation
is local to a component and carries neither the level nor the sign of $Y$ across a gap.
\end{remark}

The results so far take the assignment as unobserved and bound the aggregate over everything the
marginals and the equilibrium allow. In an application one may know more. Write $T^{C}$ for the
loading through which expectations reach the consumption decision, which under the scalar-loading
condition of Theorem~\ref{thm:sufficient} is the responsiveness itself, so that
Definition~\ref{def:Mstat} reads $\Mstat = \E[T^{C}\mathbf{1}\{s=S\}]$. I keep the notation because
what an application measures is a loading. The statistic decomposes as
\begin{equation}
  \Mstat \;=\; \E\!\left[T^{C}\,\mathbf{1}\{s = S\}\right]
  \;=\; \underbrace{\E\!\left[T^{C}\right]\Prob(S)}_{\displaystyle M_{0}}
      \;+\; \Cov\!\left(T^{C}, \mathbf{1}\{s = S\}\right),
  \label{eq:decomp}
\end{equation}
where the first term is built from the two marginals and the second is the whole content of the
matching. The first is identified whenever the marginals are, which with composition fixed makes it
a number and with composition endogenous a function of the candidate, while the second is not
identified at all without the coupling. A bound on the second is the form in which evidence about
behavioural heterogeneity enters the macroeconomic conclusion. With the state marginal fixed, $M_{0}$
is a constant and a bound on the covariance places $\Mstat$ in an interval centred on it. Once
composition responds, $\Prob(S) = 1 - h(\Mstat)$ along the branch, so the centre moves with the
candidate and the restriction is no longer a fixed band. Write
\begin{equation}
  \varphi(m) \;=\; m \;-\; \E\!\left[T^{C}\right]\left(1 - h(m)\right),
  \qquad
  \Bset(\delta) \;=\; \left\{\, m \in I \;:\; \left|\varphi(m)\right| \le \delta \,\right\},
  \label{eq:bset}
\end{equation}
so that $\varphi(m)$ is the covariance evaluated at the candidate $m$ and $\Bset(\delta)$ is the
set the evidence admits, and write $D_{\delta}$ for the diameter of $\Mfeas \cap \Bset(\delta)$.
When $h$ does not move, $\varphi(m) = m - M_{0}$ and $\Bset(\delta)$ is the interval
$[M_{0}-\delta, M_{0}+\delta]$.

\begin{proposition}[A bound on the matching bounds the aggregate]
\label{prop:delta-band}
Suppose $\left|\Cov\!\left(T^{C}, \mathbf{1}\{s=S\}\right)\right| \le \delta$ for a
known $\delta \ge 0$. Then the identified set for the statistic is
$\Mfeas \cap \Bset(\delta)$, with
$\Bset$ from \eqref{eq:bset}, and:
\begin{enumerate}
  \item[(i)] if $Y$ is $L$-Lipschitz on $\Mfeas$, the identified set for the aggregate has diameter
  at most $L\,D_{\delta}$ and at most $\operatorname{diam} Y(\Mfeas)$, where
  $D_{\delta} \le 2\delta$ whenever composition does not respond, with equality when the band
  $[M_{0}-\delta, M_{0}+\delta]$ lies inside $\Mfeas$;
  \item[(ii)] under the hypotheses of Theorem~\ref{thm:ge-sharp}, if $\Mfeas \cap \Bset(\delta)
  = [a_{\delta}, b_{\delta}]$ is a non-degenerate interval then the identified set is
  $\left[\min\{Y(a_{\delta}), Y(b_{\delta})\},\ \max\{Y(a_{\delta}), Y(b_{\delta})\}\right]$ and both
  endpoints are attained;
  \item[(iii)] if in addition $\varphi$ has an interior zero $m_{0}$ of $\Mfeas$ with
  $\varphi'(m_{0}) = 1 + \E[T^{C}]\,h_{M}(m_{0}) \neq 0$, and $\delta$ is small enough that the
  component of $\Bset(\delta)$ containing $m_{0}$ lies inside $\Mfeas$, the width of that set is
  \begin{equation}
        W_{Y}(\delta)
    \;=\; \frac{2\,c(m_{0})\left|Y(m_{0})\right|}{\left|1 + \E[T^{C}]\,h_{M}(m_{0})\right|}\,
    \delta \;+\; o(\delta),
    \label{eq:width}
  \end{equation}
  and where composition does not respond $h_{M} \equiv 0$ and $m_{0} = M_{0}$, so this is
  $2c(M_{0})|Y(M_{0})|\delta + o(\delta)$, exact at $2|Y(M_{0})|\sinh(c\delta)$ when $c$ is
  constant.
\end{enumerate}
\end{proposition}

\begin{proof}
The decomposition \eqref{eq:decomp} evaluated at a candidate $m$ is $\varphi(m)$, so the bound
places $\Mstat$ in $\Bset(\delta)$, and feasibility places it in $\Mfeas$. The identified set for
the statistic is the intersection. Part (i) is the definition of a Lipschitz bound applied to that
intersection, together with the bound the feasible set already delivers. For part (ii),
Theorem~\ref{thm:ge-sharp} gives strict monotonicity of $|Y|$ and constancy of its sign on
$\Mfeas$, and a continuous strictly monotone function on a sub-interval attains its extrema at that
sub-interval's endpoints. Attainment follows because every value of the statistic in $\Mfeas$ is
attained by an admissible assignment. For part (iii), $\varphi$ is continuously differentiable near
$m_{0}$ with $\varphi'(m_{0}) \neq 0$, so the component of $\{|\varphi| \le \delta\}$ containing
$m_{0}$ has diameter $2\delta/|\varphi'(m_{0})| + o(\delta)$ by the inverse function theorem. The
hypothesis of Theorem~\ref{thm:ge-sharp} is $dY/d\Mstat = c(\Mstat)Y$, so a first-order expansion of
$Y$ across that component gives \eqref{eq:width}. With $h_{M} \equiv 0$ the map $\varphi$ is the
identity shifted, $\varphi'(m_{0}) = 1$, the component is $[M_{0}-\delta, M_{0}+\delta]$, and when
$c$ is constant the equation integrates to $Y(M_{0} \pm \delta) = Y(M_{0})e^{\pm c\delta}$ with
difference $2Y(M_{0})\sinh(c\delta)$.
\end{proof}

Locally the width grows linearly in $\delta$, provided the local derivative is non-zero, so to
first order halving what is not known about the matching halves the macroeconomic uncertainty it
generates. Globally the curve $\delta \mapsto W_{Y}(\delta)$ saturates, because once
$\Bset(\delta)$ contains the whole feasible set the intersection is all of $\Mfeas$ and the bound
reverts to the one the marginals give. Information about the matching can therefore only narrow the
set. The constant of proportionality is the local semi-elasticity $c$ of the aggregate with respect
to the statistic, which is a property of the economy and not of the data. Where composition does not
respond the elasticity form is $W_{Y}(\delta)/|Y| = 2c\delta + o(\delta)$, and where it does the
same expression carries the factor $1/|1 + \E[T^{C}]h_{M}|$, so in both cases it is scale-free and
$\delta$ can be compared across applications and economies. The next section gives $c$ in
primitives.

\begin{remark}[Truncation at the boundary]
\label{rem:truncated}
The closed form of part (iii) is exact only while the component of $\Bset(\delta)$ around $m_{0}$
lies inside the feasible set. Near a boundary the relevant endpoints are those of
$\Mfeas \cap \Bset(\delta)$, the set around $m_{0}$ is no longer symmetric, and the closed form is
replaced by $|Y(b_{\delta}) - Y(a_{\delta})|$, while part (ii) continues to apply unchanged because
it is stated on the intersection.
\end{remark}

\begin{corollary}[A bound on dispersion]
\label{cor:dispersion}
Suppose instead that $\E\left\|T^{C} - \E[T^{C}]\right\|^{2} \le \delta_{T}^{2}$ for some
$\delta_{T} \ge 0$. Then
\begin{equation}
  \left|\Cov\!\left(T^{C}, \mathbf{1}\{s=S\}\right)\right|
  \;\le\; \delta_{T}\sqrt{\Prob(S)\left(1 - \Prob(S)\right)},
  \label{eq:cs}
\end{equation}
The right-hand side depends on the state marginal, so with composition fixed it is a constant and
Proposition~\ref{prop:delta-band} applies with $\delta$ replaced by it. With composition
endogenous $\Prob(S) = 1 - h(m)$ varies over the candidates and the restriction is
\begin{equation}
  \left|\varphi(m)\right| \;\le\; \delta_{T}\sqrt{h(m)\left(1 - h(m)\right)} ,
  \label{eq:cs-state}
\end{equation}
which is not $\Bset(\delta)$ for any scalar $\delta$. The proposition then applies either on the
set \eqref{eq:cs-state} in place of $\Bset(\delta)$, or with the scalar
$\delta = \delta_{T}\sup_{m}\sqrt{h(m)(1-h(m))}$, which is valid because it is a uniform upper
bound and conservative because it is attained only where $h$ is nearest one half.
\end{corollary}

\begin{proof}
Write $\Cov(T^{C}, \mathbf{1}\{s=S\}) = \E\!\left[(T^{C} - \E T^{C})(\mathbf{1}\{s=S\} -
\Prob(S))\right]$ and apply Cauchy-Schwarz. The second factor has variance
$\Prob(S)(1-\Prob(S))$.
\end{proof}

A bound on the covariance is a statement about the matching, which is unobserved, while a bound on
the dispersion of the behavioural loadings is a statement about heterogeneity, which a household
survey can measure, and \eqref{eq:cs} converts the second into the first. The conversion loses most
when the population is evenly split between the two states and nothing as either state becomes
rare. It is attained only when the loading is perfectly aligned with the indicator, which is the
least favourable matching, so an application that can bound dispersion and not the covariance
obtains a conservative version of \eqref{eq:width}, and the gap between the two measures the value
of measuring the matching directly.

\section{A heterogeneous-agent economy}
\label{sec:tractable}

The economy below is a reduced-form equilibrium representation built to isolate the identification
mechanism. Its consumption rules are imposed and not derived from a household optimization problem,
so it has no Euler equations, no asset accumulation and no endogenous formation of expectations. It
keeps the pieces the identification problem needs, a constrained state, a forward-looking loading,
a saving-dependent transition hazard and goods-market clearing, and it is small enough that every
derivative in \eqref{eq:cramer} traces to a primitive and one accounting identity signs the
comparative static.

A unit mass of households occupies one of two economic states. Constrained households consume
current income,
\begin{equation}
  c_{C} \;=\; \xi\,Y ,
  \label{eq:cC}
\end{equation}
where $\xi > 0$ is the incidence of aggregate income on their resources, and they have no
forward-looking term, so responsiveness does nothing for them. Constrained households receive
$\xi Y$ and unconstrained households receive $Y$, so the household block absorbs
$h\xi Y + (1-h)Y = \left[1 - h(1-\xi)\right]Y$ and the residual $h(1-\xi)Y$ is absorbed outside it,
by a government, an intermediary, a foreign sector or a transfer. This reduced-form closure lets the
incidence of aggregate income across the two states differ from their population shares. At
$\xi = 1$ the residual is zero, the block is closed on its own, and average saving among the
unconstrained is zero with it, which is the same condition that switches the composition channel
off. Closing the block instead by giving the unconstrained $\left(1 - h\xi\right)Y/(1-h)$ makes
household resources exhaust the aggregate exactly, but goods-market clearing then leaves average
saving among the unconstrained equal to zero and the inflow hazard constant, so under a hazard that
reads mean saving the composition channel disappears. This is a property of this hazard and this
closure and not a general statement about heterogeneous-agent models.

Unconstrained households are on an intertemporal margin,
\begin{equation}
  c_{S}(\rho) \;=\; -\,\sigma r \;+\; \psi\,\rho\,Y ,
  \label{eq:cS}
\end{equation}
with $\sigma > 0$ the intertemporal substitution term, $r$ the policy experiment, and $\psi > 0$
the strength of the forward-looking channel. This is \eqref{eq:cS-general} with $A = -\sigma r$ and
$B = \psi Y$. Responsiveness scales the forward-looking channel and nothing else, and this gives the
assignment its economic content, because the mechanism operates only on households who are not
constrained, so where it sits in the distribution of economic states decides whether it operates at
all.

Households move between states in continuous time. An unconstrained household with
responsiveness $\rho$ becomes constrained at an intensity $\lambda_{\mathrm{in}}(\rho)$, and
a constrained household leaves at a constant intensity $\lamout > 0$. These are rates, not one-period
probabilities, and the construction in Lemma~\ref{lem:stationary} can return inflow intensities
above one. The model restricts the inflow hazards only through their average among the
unconstrained, which falls with average saving there,
\begin{equation}
  \lambda_{\mathrm{in}} \;\equiv\; \E\!\left[\lambda_{\mathrm{in}}(\rho) \mid s = S\right]
  \;=\; \lambar \;-\; \theta\,a ,
  \qquad
  a \;=\; Y + \sigma r - \frac{\psi\,Y\,\Mstat}{1-h} ,
  \label{eq:hazard}
\end{equation}
where $a$ is saving per unconstrained household, $\theta > 0$ governs how strongly saving
protects against becoming constrained, and $\lambar > 0$ is the baseline inflow rate. The
distributional state is stationary. The two consumption blocks are the ones used in tractable
heterogeneous-agent models with type switching, in which unconstrained households face a risk of
becoming hand to mouth and carry a precautionary motive. The transition block departs from those
models in one respect, since they normally give every unconstrained household the same inflow
hazard, while \eqref{eq:hazard} restricts only the average and leaves the dependence on
responsiveness open. The usual specification closes the identification problem instead of posing
it.

\begin{lemma}[Which assignments are stationary]
\label{lem:stationary}
Fix the marginals $\Frho$ and $h \in (0,1)$, and let the outflow hazard $\lamout > 0$ be common.
\begin{enumerate}
\item[(i)] If the inflow hazard is also common to the unconstrained, the only stationary joint
law is the independent one. The assignment statistic is then point identified at
$\Mstat = (1-h)\,\E[\rho]$.
\item[(ii)] If the inflow hazard may vary with responsiveness, every joint law with those
marginals that leaves no responsiveness type entirely constrained, meaning
$\Prob(s = S \mid \rho) > 0$ for $\Frho$-almost every $\rho$, is stationary under some profile
$\lambda_{\mathrm{in}}(\cdot)$, and the average inflow hazard takes the same value
$\lamout\,h/(1-h)$ at all of them. At an equilibrium value of $h$ that value is the one
\eqref{eq:hazard} assigns, the two conditions being the law of motion written twice, so
\eqref{eq:hazard} then holds at every such law.
\item[(iii)] A law that places an entire responsiveness type in the constrained state is
stationary under no profile.
\end{enumerate}
\end{lemma}

\begin{proof}
For measurable $A$, stationarity of the mass with $\rho \in A$ requires
$\E\!\left[\lambda_{\mathrm{in}}(\rho)\,\mathbf{1}\{s = S,\ \rho \in A\}\right] =
\lamout\,\Prob(s = C,\ \rho \in A)$. Under (i) the left side is
$\lambda_{\mathrm{in}}\,\Prob(s = S,\ \rho \in A)$. Taking $A$ to be the whole support gives
$\lambda_{\mathrm{in}}(1-h) = \lamout\,h$, and substituting
$\Prob(s = S,\ \rho \in A) = \Frho(A) - \Prob(s = C,\ \rho \in A)$ gives
$\Prob(s = C,\ \rho \in A) = \lambda_{\mathrm{in}}\,\Frho(A) /
(\lambda_{\mathrm{in}} + \lamout) = h\,\Frho(A)$, which is the independent law. Under (ii),
let $\Prob$ be any target with the stated marginals and write
$s(\rho) = \Prob(s = S \mid \rho) \in (0,1]$, which is where the hypothesis places it. Setting
$\lambda_{\mathrm{in}}(\rho) = \lamout\,(1 - s(\rho)) / s(\rho)$ balances the flows at each
$\rho$, and integrating against $\Frho$ gives
$\E[\lambda_{\mathrm{in}}(\rho) \mid s = S] = \lamout \int (1 - s)\,d\Frho / (1-h) =
\lamout\,h/(1-h)$, which does not depend on the target. That this common value also solves
\eqref{eq:hazard} is a separate condition, $\lambar - \theta a = \lamout\,h/(1-h)$, which is
\eqref{eq:H} set to $h$. It holds at an equilibrium constrained share and fails at an arbitrary one,
so the last clause of (ii) is a statement about equilibria. For (iii), if
$\Prob(s = S,\ \rho \in A) = 0$ while $\Prob(s = C,\ \rho \in A) > 0$, the balance condition on
$A$ reads $0 = \lamout\,\Prob(s = C,\ \rho \in A) > 0$, which no finite profile satisfies. That
cell drains at rate $\lamout$ with nothing replenishing it.
\end{proof}

A hazard common to all unconstrained households destroys the assignment instead of leaving it
neutral, because non-selective flows remove whatever sorting the initial condition carried and at
a stationary distribution the coupling is independent. The coupling is free exactly when flows are
allowed to sort, and the aggregate conditions used below do not restrict that sorting, because the
average inflow hazard takes the same value whatever the coupling, so \eqref{eq:hazard}, goods-market
clearing and the law of motion are unchanged. The assignments compared below are therefore
economies that share every aggregate primitive and differ in the profile of type-specific inflow
hazards, which the aggregate system does not distinguish. Those profiles are economic primitives,
since they describe why some households are more exposed to becoming constrained than others at the
same level of aggregate saving, and leaving them unrestricted is the assignment problem in this
economy. Section~\ref{sub:hazard} restricts them and shows how much of the identified set survives.

\begin{figure}[H]
  \centering
  \includegraphics[width=0.62\textwidth]{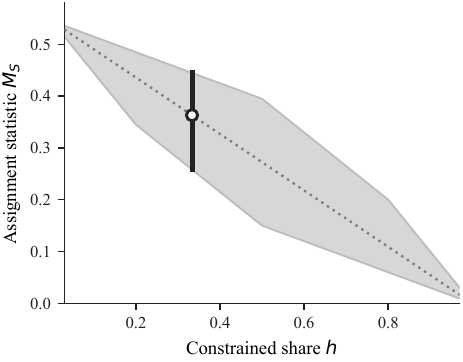}
  \caption{Stationary assignments}
  \label{fig:stationary}
  \begin{minipage}{0.62\textwidth}
  \vspace{0.5em}
  \footnotesize
  \emph{Notes.} Three responsiveness types, taking the values $\FigSatSupport$ with masses
  $\FigSatMass$, which are not those of the reference economy. The shaded band is the sharp
  interval for the statistic at each constrained share, from Theorem~\ref{thm:sharp-M}, and the
  dotted line inside it is the independent assignment. At the constrained share $\FigStatHstar$ the
  heavy segment is the set of assignments that hazards varying with responsiveness can sustain, by
  Lemma~\ref{lem:stationary}(ii). It runs from $\FigStatLo$ to $\FigStatHi$ and excludes its lower
  end, where the whole of the most responsive type would be constrained and
  Lemma~\ref{lem:stationary}(iii) admits no hazard profile, while its upper end is attained because
  the least responsive type carries more mass than the constrained share. The open marker is the
  single assignment a common hazard can sustain, $\FigStatInd$. The segment spans \FigStatPc{}
  percent of that value. Both objects are sets of rest points and not paths.
  \end{minipage}
\end{figure}

Whether part (iii) of the lemma binds at the extremes depends on the marginal
(Figure~\ref{fig:stationary}). When $\Frho$ is continuous the comonotone and antitone couplings
put a whole interval of responsiveness into the constrained state, so the endpoints of
Theorem~\ref{thm:sharp-M} are approached but not attained, and the stationary identified set is
the sharp interval without its endpoints. When $\Frho$ has finite support the extremes may or may
not be attained. In the two-type case with mass $q$ at $\rho = 1$, a type is entirely constrained
only at $z = q$ or $z = h + q - 1$, and both fall outside the Fr\'echet range for $z$ when $h < q$
and $h + q < 1$, which holds in the economies used for the magnitudes below, so their endpoints are
attained.

Goods-market clearing and the law of motion of the constrained share are
\begin{align}
  \mathcal{G}(Y,h,\Mstat) &\;=\; h\,\xi Y \;+\; (1-h)(-\sigma r) \;+\; \psi\,Y\,\Mstat ,
  \label{eq:G}\\[2pt]
  \mathcal{H}(Y,h,\Mstat) &\;=\; h \;+\; (1-h)\,\lambda_{\mathrm{in}} \;-\; h\,\lamout ,
  \label{eq:H}
\end{align}
where $\lambda_{\mathrm{in}}$ is the average from \eqref{eq:hazard}, and the equilibrium is the
fixed point \eqref{eq:system}, which has two equations because by Theorem~\ref{thm:sufficient} the
assignment enters only through $\Mstat$. Solving \eqref{eq:G} for the aggregate, wherever
$1 - h\xi - \psi\Mstat \neq 0$,
\begin{equation}
  Y \;=\; \frac{-(1-h)\,\sigma r}{1 - h\xi - \psi\,\Mstat} ,
  \label{eq:Ysolved}
\end{equation}
which at fixed composition rises with the assignment statistic for an expansion and falls for a
contraction, since $\operatorname{sign}(\partial Y / \partial \Mstat) = -\operatorname{sign}(r)$.
That observation is not yet the result, because $h$ is not fixed. The excluded case, where the
denominator vanishes, is the degeneracy recorded after Proposition~\ref{prop:existence}, in which
goods-market clearing reads $0 = -(1-h)\sigma r$, and Assumption~\ref{ass:regular} excludes it. The
derivatives that \eqref{eq:cramer} needs follow from \eqref{eq:G} and \eqref{eq:H},
\begin{equation}
  \mathcal{G}_{M} \;=\; \psi Y ,
  \qquad
  \mathcal{G}_{h} \;=\; \xi Y + \sigma r ,
  \qquad
  \mathcal{H}_{M} \;=\; \theta\,\psi\,Y .
  \label{eq:partials}
\end{equation}
Responsiveness located among the unconstrained raises their consumption and lowers their saving,
and therefore raises the inflow hazard, so $\mathcal{H}_{M} > 0$ requires $\theta > 0$, $\psi > 0$
and $Y > 0$ together.

\begin{theorem}[Feasibility identity]
\label{thm:feasibility}
At any equilibrium of \eqref{eq:system} with $h \in (0,1)$,
\begin{equation}
  h\,W \;=\; \lambar ,
  \qquad
  W \;=\; \lamout + \lambar - \theta\,Y\,(1-\xi) ,
  \label{eq:hW}
\end{equation}
and the distribution of responsiveness does not appear. Consequently $W = \lambar / h > 0$. The
identity does not use the loading structure of \eqref{eq:cS-general} at any rank. It holds for
an arbitrary unconstrained consumption function.
\end{theorem}

\begin{proof}
Let $\bar{c}_{S}$ denote consumption per unconstrained household, whatever function of
responsiveness and the aggregate generates it. Saving per unconstrained household is
$a = Y - \bar{c}_{S}$, so stationarity of the two-state distribution,
$(1-h)\lambda_{\mathrm{in}} = h\,\lamout$, reads
\begin{equation*}
  (1-h)\lambar \;-\; (1-h)\,\theta\,Y \;+\; (1-h)\,\theta\,\bar{c}_{S}
  \;=\; h\,\lamout .
\end{equation*}
Goods-market clearing at a fixed point gives $(1-h)\bar{c}_{S} = Y(1 - h\xi)$. Substituting,
the unconstrained consumption term disappears entirely, leaving
\begin{equation*}
  (1-h)\lambar \;-\; (1-h)\theta Y \;+\; \theta Y (1 - h\xi) \;=\; h\,\lamout ,
\end{equation*}
and since $-(1-h) + 1 - h\xi = h(1-\xi)$ this is
$(1-h)\lambar + \theta Y h (1-\xi) = h \lamout$, which rearranges to \eqref{eq:hW}. Positivity
follows from $\lambar > 0$ and $h > 0$. No feature of unconstrained behaviour survives into the
result.
\end{proof}

The sufficient statistic of Theorem~\ref{thm:sufficient} needs the rank-one loading, while the
feasibility identity needs none of it, only that constrained households consume current income,
that saving is income minus consumption, and that the inflow hazard is linear in average saving.
Within the household block the identity follows from the definition of saving, goods-market
clearing and stationarity, and that is why the assignment disappears from it together with the
functional form of the unconstrained decision. Whatever responsiveness does to an unconstrained
household's consumption it does in the opposite direction to that household's saving, and in $N$
the two movements cancel. The cancellation is of terms inside the sum, and the direct channel
$\mathcal{G}_{M}(1-\mathcal{H}_{h})$ and the composition channel $\mathcal{G}_{h}\mathcal{H}_{M}$
can carry opposite signs. At the parameter vector of the negative-aggregate example below, where
$Y = -1.1341$, they are $-3.0158$ and $+0.7849$, and they still sum to $\psi Y W$. Accounting
delivers the sign of the total, which the comparative static needs and which in the abstract system
had to be assumed.

\begin{corollary}[The numerator factorizes]
\label{cor:N-factor}
\begin{equation}
  N \;=\; \mathcal{G}_{M}(1 - \mathcal{H}_{h}) + \mathcal{G}_{h} \mathcal{H}_{M} \;=\; \psi\,Y\,W
  \;=\; \frac{\psi\,\lambar\,Y}{h}.
  \label{eq:N-factor}
\end{equation}
\end{corollary}

\begin{proof}
From \eqref{eq:partials}, $N = \psi Y (1-\mathcal{H}_{h}) + (\xi Y + \sigma r)\theta \psi Y
= \psi Y\left[(1-\mathcal{H}_{h}) + \theta \mathcal{G}_{h}\right]$. Writing out
$1 - \mathcal{H}_{h}$ from \eqref{eq:H} and \eqref{eq:hazard}, the terms in
$\theta \psi Y \Mstat/(1-h)$ cancel against $\theta \mathcal{G}_{h}$ and what remains is
$\lamout + \lambar - \theta Y(1-\xi) = W$. The last equality is Theorem~\ref{thm:feasibility}.
\end{proof}

\begin{theorem}[Assignment monotonicity from household feasibility]
\label{thm:main}
Under Assumption~\ref{ass:regular}, with $h \in (0,1)$, $\lambar > 0$, $\psi > 0$ and $D > 0$,
\begin{equation}
  \frac{dY}{d\Mstat} \;=\; \frac{\psi\,\lambar\,Y}{h\,D},
  \qquad
  \frac{dh}{d\Mstat} \;=\; \frac{h\,\theta\,\psi\,(1-\xi)}{D}\,Y ,
  \label{eq:main}
\end{equation}
at every point of the branch, including any at which the aggregate vanishes. The first relation
is a linear homogeneous differential equation, so either $Y \equiv 0$ on the branch or $Y$ never
vanishes on it. In the second case
\begin{equation}
  \frac{d\log|Y|}{d\Mstat} \;=\; \frac{\psi\,\lambar}{h\,D} \;>\; 0 ,
  \label{eq:main-log}
\end{equation}
so $|Y|$ is strictly increasing in the assignment statistic and $Y$ keeps its sign, and
$\operatorname{sign}(h_{M}) = \operatorname{sign}\!\left[(1-\xi)\,Y\right]$. In the first case the
aggregate does not respond to the assignment at all and the identified set is a single point.
\end{theorem}

\begin{proof}
The first expression is Cramer's rule \eqref{eq:cramer} with Corollary~\ref{cor:N-factor}, and
it holds wherever the branch is defined. A solution of a linear homogeneous differential
equation with a locally bounded coefficient either vanishes identically or never vanishes, which
gives the dichotomy. On a non-vanishing branch, dividing by $Y$ gives \eqref{eq:main-log}, which
is strictly positive under the stated conditions. For the composition response, differentiate
$h = \lambar / W$ from Theorem~\ref{thm:feasibility}, using $W_{M} = -\theta(1-\xi)Y_{M}$, to obtain
$h_{M} = \lambar\,\theta(1-\xi)Y_{M}/W^{2} = \left(h\,\theta(1-\xi)/W\right)Y_{M}$, and
substitute the first expression together with $\lambar / W = h$.
\end{proof}

\begin{remark}[What depends on the specification]
\label{rem:general-loading}
Under the general loading \eqref{eq:cS-general} the same steps give $N = B\,W$, so
\begin{equation}
  \frac{dY}{d\Mstat} \;=\; \frac{B\,\lambar}{h\,D},
  \qquad
  \frac{d\log|Y|}{d\Mstat} \;=\; \frac{B\,\lambar}{Y\,h\,D} ,
  \label{eq:main-general}
\end{equation}
on a non-vanishing branch, so the direction of the assignment effect is the sign of $B/Y$. The
sufficient statistic and the feasibility identity hold for any $A$ and $B$, and the choice
$B = \psi Y$ makes $B/Y = \psi$ a positive constant, so the direction holds unconditionally.
\end{remark}

The logarithmic form does not condition on the sign of the aggregate, while a statement about
$dY/d\Mstat$ has to carry it, and in logs each increment of the assignment statistic scales the
aggregate response by a factor instead of shifting it. The sign of the composition response, on
the other hand, involves the aggregate as well as the income incidence. On a branch with $Y > 0$,
$h_{M} \ge 0$ exactly when $\xi \le 1$, so the first case of Theorem~\ref{thm:connected} applies and
the feasible set is an interval with no further condition. The sign of $Y$ is a property of the
branch and not of the experiment, and a negative rate deviation does not imply it. At
$\xi = 1/2$, $\psi = 2$, $\sigma = 1/4$, $r = -1/2$, $\theta = 1/2$, $\lamout = 1/5$,
$\lambar = 1/2$ and $\Mstat = 2/5$, the unique feasible root of \eqref{eq:quadratic} is
$Y = -1.1341$ with $D > 0$ and an interior coupling, and there $h_{M} = -8.32$, so positivity of the
aggregate has to be carried as a condition on the branch.

Combining Theorem~\ref{thm:main} with Theorem~\ref{thm:ge-sharp}, the identified set for the
aggregate is bounded by the two extremal feasible assignments. Theorem~\ref{thm:ge-sharp}
characterises the set of admissible couplings, while Lemma~\ref{lem:stationary} says this economy
can hold only part of it, and the next result reconciles the two.

\begin{corollary}[The stationary identified set]
\label{cor:stationary-set}
Let the hypotheses of Theorem~\ref{thm:ge-sharp} hold in the economy of this section, with
$\Mfeas = [\Mlo^{\ast}, \Mhi^{\ast}]$ non-degenerate and $Y$ not identically zero on it, and
suppose that $h_{M} \ge 0$ on $I$ or that $\bar\rho \sup|h_{M}| < 1$. Call a value of the
statistic stationary when some joint law attaining it at the equilibrium composition is
stationary under some inflow profile. Then
\begin{enumerate}
\item[(i)] Every value in the open interval $(\Mlo^{\ast}, \Mhi^{\ast})$ is stationary.
\item[(ii)] An endpoint at which the corresponding rearrangement bound does not bind, as when it
is an endpoint of $I$ lying strictly inside that bound, is stationary. If
$\Mlo^{\ast} = \Mlo(h(\Mlo^{\ast}))$, the endpoint $\Mlo^{\ast}$ is stationary if and only if the
antitone coupling at $h(\Mlo^{\ast})$ leaves every responsiveness type some unconstrained mass,
and if $\Mhi^{\ast} = \Mhi(h(\Mhi^{\ast}))$, the endpoint $\Mhi^{\ast}$ is stationary if and only
if the comonotone coupling at $h(\Mhi^{\ast})$ does.
\item[(iii)] The stationary identified set for the aggregate is the interval \eqref{eq:ge-sharp}
with each endpoint included exactly when the corresponding value of the statistic is stationary,
so its closure is always \eqref{eq:ge-sharp}.
\end{enumerate}
\end{corollary}

\begin{proof}
For (i), the stated conditions make $f_{L}$ strictly increasing and $f_{U}$ strictly decreasing
in the proof of Theorem~\ref{thm:connected}, since their derivatives are bounded away from zero
almost everywhere, so an interior value $m$ satisfies
$\Mlo(h(m)) < m < \Mhi(h(m))$ strictly. At that composition the independent coupling gives
$\Prob(s = S \mid \rho) = 1 - h > 0$ for every $\rho$ and attains $(1-h)\E[\rho]$, which lies
weakly inside the rearrangement interval. If $m$ is at least that value, mix the independent
coupling with the comonotone one, and otherwise with the antitone one. The weight on the
independent coupling needed to reach $m$ is positive because $m$ is strictly inside the interval,
so the mixture keeps $\Prob(s = S \mid \rho) > 0$ for every $\rho$ and is stationary by
Lemma~\ref{lem:stationary}(ii). For (ii), an endpoint lying strictly inside the rearrangement
interval at its composition is reached by the same mixture. At a binding endpoint, a coupling
attains $\Mlo(h)$ only if it places no
unconstrained mass above the quantile $\Qrho(1-h)$ and no constrained mass below it, since
otherwise exchanging the two masses lowers $\E[\rho\,\mathbf{1}\{s = S\}]$, and the split of
an atom at that quantile is fixed by the state marginal. The conditional law
$\Prob(s = S \mid \rho)$ is therefore the antitone one $\Frho$-almost everywhere, and
Lemma~\ref{lem:stationary}(ii) and (iii) give the equivalence. The upper endpoint is symmetric.
Part (iii) follows because $|Y|$ is strictly monotone in the statistic on $\Mfeas$ by
Theorem~\ref{thm:ge-sharp}.
\end{proof}

For continuous $\Frho$ the bounds are therefore a supremum and an infimum, while for finite support
satisfying the condition recorded after Lemma~\ref{lem:stationary} they are a maximum and a minimum,
and in between the two endpoints can fail separately. Two atoms with $q = 4/5$, $h = 3/10$ and
$\mu = 3/10$ give a half-open set, because the comonotone coupling leaves the low type entirely
constrained while the antitone coupling leaves both types represented. The direction of the effect
does not depend on any of this. Responsiveness located among unconstrained households raises
$\Mstat$ and $|Y|$, and responsiveness located among constrained households lowers both, so a given
policy transmits least well when the households who respond most to aggregate news are the ones
least able to act on that response. If $\psi = 0$, on the other hand, the forward-looking channel is
closed, $dY/d\Mstat$ is zero and the identified set collapses to a point, so in a backward-looking
economy it does not matter who holds which mechanism, however large the heterogeneity.

\begin{proposition}[Existence and selection of the branch]
\label{prop:existence}
In this economy the equilibrium system reduces to a quadratic in the aggregate. Writing
$\zeta = \theta(1-\xi)$, a symbol kept apart from the bridge scale of
Section~\ref{sec:empirical}, and substituting the feasibility identity into
goods-market clearing to eliminate the constrained share,
\begin{equation}
  -\zeta\left(1 - \psi \Mstat\right) Y^{2}
  \;+\; \left[\left(\lamout + \lambar\right)\left(1 - \psi \Mstat\right)
  - \lambar\,\xi - \sigma r \zeta \right] Y
  \;+\; \sigma r\,\lamout \;=\; 0 .
  \label{eq:quadratic}
\end{equation}
A real root of \eqref{eq:quadratic} is a candidate, and it is an equilibrium only if in addition $W > 0$, $h = \lambar / W$ lies in $(0,1)$, and $\Mstat$ is
feasible at that $h$. When $\xi \neq 1$ there are at most two candidates and none when the
discriminant is negative. At $\xi = 1$ the leading coefficient vanishes and
\eqref{eq:quadratic} is linear, with a unique root when
$(\lamout + \lambar)(1 - \psi\Mstat) \neq \lambar$. When that coefficient vanishes the
equation is an identity if $r = 0$ and inconsistent otherwise.
\end{proposition}

\begin{proof}
The feasibility identity gives $h = \lambar / W$ with $W = \lamout + \lambar - \zeta Y$.
Substituting into $Y\left(1 - h\xi - \psi\Mstat\right) = -(1-h)\sigma r$ and clearing the
denominator gives \eqref{eq:quadratic}. At $\xi = 1$, $\zeta = 0$.
\end{proof}

The proposition narrows the equilibrium set without delivering Assumption~\ref{ass:regular}, since
a real root can fail admissibility and the degenerate linear case is reachable, and
Appendix~\ref{app:feasibility} gives an example of each together with the frequency with which the
determinant selects a single root in economies drawn widely. The existence and uniqueness clause of
the assumption therefore remains a restriction on the economies considered.

\begin{corollary}[The two-type theorem]
\label{cor:binary}
Let $\Frho$ place mass $q$ at $\rho = 1$ and mass $1-q$ at $\rho = \mu$ with
$\mu \in [0,1)$ and $q \in (0,1)$, and let $z$ index the coupling as in
Example~\ref{ex:binary}, with $z$ interior to a non-degenerate coupling interval. On a
non-vanishing branch with $1 + \mu\,h_{M} > 0$,
\begin{equation}
  \frac{dY}{dz}
  \;=\; -\,c(z)\,Y ,
  \qquad
  c(z) \;=\; \frac{(1-\mu)\,\psi\,\lambar}{h\,D\,\left(1 + \mu\,h_{M}\right)} \;>\; 0 ,
  \label{eq:binary-ode}
\end{equation}
a linear homogeneous differential equation in the coupling, with $c(z) > 0$ requiring
$\psi > 0$ and $\mu < 1$ in addition to $h > 0$, $\lambar > 0$ and $D > 0$.
\end{corollary}

\begin{proof}
Once composition responds, $h$ is a function of the coupling, so the derivative of
\eqref{eq:binary-M} is total,
\begin{equation*}
  \frac{d\Mstat}{dz} \;=\; -(1-\mu) \;-\; \mu\,\frac{dh}{dz} ,
\end{equation*}
and substituting $dh/dz = h_{M}\,d\Mstat/dz$ and solving gives
$d\Mstat/dz = -(1-\mu)/(1 + \mu h_{M})$, which requires $1 + \mu h_{M} \neq 0$ for the local
inverse to exist. The chain rule with $dY/d\Mstat$ from Theorem~\ref{thm:main} then delivers
\eqref{eq:binary-ode}.
\end{proof}

The term in $h_{M}$ is the composition response, and treating the partial derivative of
\eqref{eq:binary-M} as the total one would misstate the coefficient whenever composition moves.
The feasible set for the coupling,
\begin{equation}
  \Zfeas \;=\; \left\{ z \;:\; 0 \le z \le q, \quad z \le h(z), \quad
  z \ge h(z) + q - 1 \right\} ,
  \label{eq:Zfeas}
\end{equation}
is the image of $\Mfeas$ under the map that inverts \eqref{eq:binary-M},
$z(\Mstat) = \left[\,q + \mu(1-q) - \mu\,h(\Mstat) - \Mstat\,\right] / (1-\mu)$, which is
single-valued and continuous on a regular branch, so connectedness of $\Mfeas$ delivers
connectedness of $\Zfeas$. The argument has to run in this direction, because once composition
responds $\Mstat$ is not an affine function of $z$ and preimages of intervals under a non-affine map
need not be intervals. When composition does not respond, $h$ is constant and \eqref{eq:Zfeas}
reduces to the Fr\'echet interval \eqref{eq:frechet-binary}.

\subsection{Two benchmark economies}
\label{sub:benchmarks}

Every quantity that follows is computed from assumed primitives, so the economies are illustrations
of the construction and not estimates. The assignments compared are all stationary states, since
$h < q$ and $h + q < 1$ keep them inside the range Lemma~\ref{lem:stationary}(ii) covers, and they
differ only in who is exposed to becoming constrained.

\begin{table}[H]
\centering
\caption{The reference economy}
\label{tab:reference}
\footnotesize
\setlength{\tabcolsep}{4pt}
\renewcommand{\arraystretch}{1.05}
\begin{tabular}{@{}l p{0.335\textwidth} c p{0.295\textwidth}@{}}
\toprule
 & Economic meaning & Value & Role in the theory \\
\midrule
$\xi$      & Income incidence on constrained households & \RefXi
           & Enters the demand channel $G_h$ \\
$\psi$     & Forward-looking elasticity of savers & \RefPsi
           & Assignment matters only if positive \\
$\mu$      & Discounting of news by the alternative & \RefMu
           & Assignment matters only if below one \\
$\sigma$   & Interest elasticity of savers & \RefSigma
           & Scales the policy experiment \\
$r$        & Real rate deviation, the experiment & \RefR
           & Policy experiment, direct demand impulse \\
$q$        & Prevalence of the rational mechanism & \RefQ
           & One marginal of the assignment \\
$\theta$   & Hazard sensitivity to saver saving & \RefTheta
           & Strength of the wealth channel \\
$\lamout$  & Exit rate from constrained status & \RefLamOut
           & Distributional turnover \\
$\lambar$  & Baseline inflow into constrained status & \RefLamBar
           & Fixes $W$ through $h\,W = \lambar$ \\
\midrule
\multicolumn{4}{@{}l}{\emph{Implied objects}} \\
\multicolumn{2}{@{}l}{Feasible assignment set $\Zfeas$}
  & \multicolumn{2}{l}{$[\ZfeasLo,\ \ZfeasHi]$} \\
\multicolumn{2}{@{}l}{Constrained share $h$ on $\Zfeas$}
  & \multicolumn{2}{l}{$\RefHbar$, constant} \\
\multicolumn{2}{@{}l}{Identified set for $Y$}
  & \multicolumn{2}{l}{$[\IdSetLo,\ \IdSetHi]$} \\
\multicolumn{2}{@{}l}{Width of the identified set}
  & \multicolumn{2}{l}{$\IdSetWidth$, or $\IdSetWidthMidPc$ percent of the interval midpoint} \\
\bottomrule
\end{tabular}

\vspace{0.4em}
\begin{minipage}{0.95\textwidth}
\footnotesize
\emph{Notes.} The parameter vector is a reference point for a theoretical illustration and
is not estimated, calibrated, or matched to any economy. The response variables are deviations from a steady state and $r < 0$ is a monetary expansion.
The shares $h$ and $q$ and the two intensities are levels. The endpoints of $\Zfeas$ are located by
bisection on the feasibility restrictions in \eqref{eq:frechet-binary}. With $\xi = 1$ the scalar
$W$ carries no term in $Y$, so $h\,W = \lambar$ fixes $h = \lambar / (\lamout + \lambar)$ at
every assignment.
\end{minipage}
\end{table}

The reference economy has $\xi = \RefXi$, so the scalar $W$ in Theorem~\ref{thm:feasibility}
carries no term in the aggregate and the feasibility identity pins
\begin{equation}
  h \;=\; \frac{\lambar}{\lamout + \lambar} \;=\; \RefHbar ,
  \label{eq:h-pinned}
\end{equation}
independently of the assignment and of $\theta$. Composition therefore does not move, which isolates
the assignment problem and leaves the fixed point of Definition~\ref{def:Mfeas} with nothing to do.
I call it the no-composition benchmark. A second benchmark switches composition on. It keeps every
entry of Table~\ref{tab:reference} except the income incidence, set to $\xi = \BtwoXi$, and the
hazard sensitivity, set to $\theta = \BtwoTheta$, so that saving among the unconstrained moves the
inflow hazard enough for composition to respond. Across the feasible set the constrained share now
runs from \BtwoHlo{} to \BtwoHhi{}, with $h_{M} = \BtwoHm$ at the midpoint, and the feasible set for
the statistic is $[\BtwoMlo, \BtwoMhi]$. The identified set for the aggregate is
$[\BtwoYlo, \BtwoYhi]$, which spans \BtwoPc{} percent of its midpoint.

\begin{figure}[H]
  \centering
  \begin{subfigure}[t]{0.48\textwidth}
    \centering
    \includegraphics[width=\linewidth]{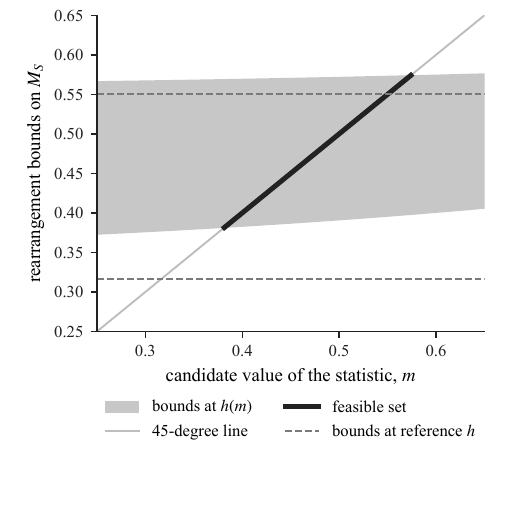}
    \caption{Feasible assignments}
  \end{subfigure}
  \hfill
  \begin{subfigure}[t]{0.48\textwidth}
    \centering
    \includegraphics[width=\linewidth]{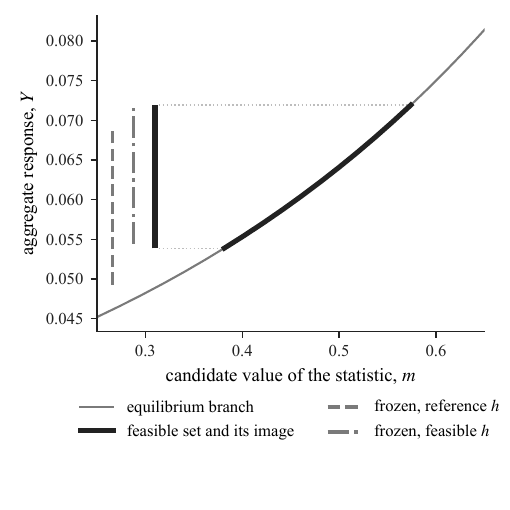}
    \caption{Counterfactual outcomes}
  \end{subfigure}
  \caption{Constructing the counterfactual set}
  \label{fig:construction}
  \begin{minipage}{0.95\textwidth}
  \vspace{0.5em}
  \footnotesize
  \emph{Notes.} Second benchmark, with $\xi = \BtwoXi$, $\theta = \BtwoTheta$ and every other
  parameter as in Table~\ref{tab:reference}. In panel (a) the shaded band gives the rearrangement
  bounds of Theorem~\ref{thm:sharp-M} at the composition $h(m)$ that each candidate value of the
  statistic induces, and a candidate is feasible where the 45-degree line lies inside the band. The
  dashed lines are the bounds at the composition of the reference economy, which no assignment of
  this economy supports. Panel (b) maps candidates into the aggregate along the equilibrium branch.
  The solid bar is the identified set, the image of the feasible set, and the two broken bars are the
  intervals obtained by freezing composition at the equilibrium composition of the midpoint
  assignment, $h = \BtwoAnchorH$, and at the reference composition, both mapped through the same
  equilibrium.
  \end{minipage}
\end{figure}

Freezing composition at the equilibrium composition of the midpoint assignment, $h = \BtwoAnchorH$,
and mapping the resulting rearrangement bounds through the same equilibrium gives \BtwoAnchorPc{}
percent, which understates the width by \BtwoAnchorUnderPc{} percent because with $h_{M} < 0$ a
feasible anchor delivers an inner set (Proposition~\ref{prop:frozen}). A cruder construction carries
over the composition of the reference economy, $h = \RefHbar$, which no assignment of this economy
supports. It returns $[\BtwoFrozenMlo, \BtwoFrozenMhi]$ for the statistic, an interval that admits
assignments no equilibrium supports and excludes others that are feasible, and a width of
\BtwoFrozenPc{} percent, \BtwoFrozenOverPc{} percent above the correct one. The error from freezing
composition changes sign with the anchor, and only the fixed point gives the identified set
(Figure~\ref{fig:construction}). Appendix~\ref{app:additional} varies income incidence with every
other primitive at its reference value, and there the frozen and equilibrium-consistent endpoints
stay close, because at $\theta = \RefTheta$ the aggregate moves the constrained share little
relative to the rates at which households cross the constraint.

The generalization to arbitrary responsiveness distributions allows a comparison the two-type model
cannot pose, which holds the primitives and the mean of responsiveness fixed and varies only how
dispersed responsiveness is. The two-type benchmark of the reference economy has mass $\RefQ$ at
$\rho = 1$ and mass $\RefQ$ at $\rho = \RefMu$, so mean responsiveness is $\RefMeanRho$. Replacing the
two atoms by a uniform law on the interval they bound, $\rho \sim U[\RefMu, 1]$, keeps that mean by
construction and adds no parameter, and the only change is that responsiveness is continuous instead
of concentrated at the two ends of its support. Collapsing the distribution to
$\rho \equiv \RefMeanRho$ gives the case of a common responsiveness parameter, in which the
assignment stops mattering. The two-point distribution gives the widest set, at \YBinPc{} percent of
its midpoint, the uniform narrows it to \YUnifPc{} percent, and common responsiveness removes
assignment uncertainty altogether (Figure~\ref{fig:dispersion} and Table~\ref{tab:marginals} in
Appendix~\ref{app:additional}). The uniform endpoints are sharp bounds that no stationary state
attains, since a continuous marginal puts an interval of responsiveness entirely into the
constrained state at either extreme, so that row reports the closure of the stationary identified
set.

\begin{figure}[H]
  \centering
  \includegraphics[width=0.78\textwidth]{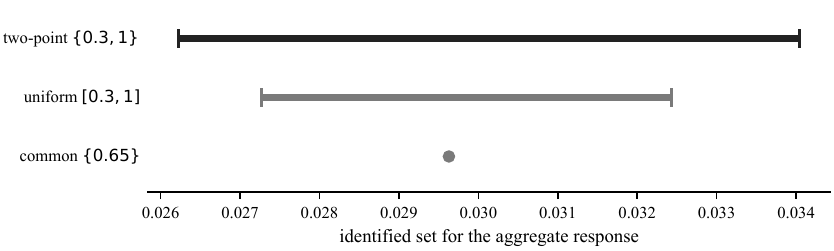}
  \caption{The identified set and the dispersion of responsiveness}
  \label{fig:dispersion}
  \begin{minipage}{0.78\textwidth}
  \vspace{0.5em}
  \footnotesize
  \emph{Notes.} Reference economy. Each segment is the identified set for the aggregate, or its
  closure where the endpoints are sharp bounds that no stationary assignment attains, under one
  responsiveness marginal, drawn on a common horizontal scale. Mean responsiveness is the same in
  all three and the first two share a support. The bottom row is a point.
  \end{minipage}
\end{figure}

The ordering extends beyond these three marginals. By Theorem~\ref{thm:sufficient} the equilibrium
sees the marginal only through the statistic, so on the regular branch $h(\Mstat)$ and $Y(\Mstat)$
are the same functions whatever $\Frho$ is, and the marginal enters the feasible set
\eqref{eq:Mfeas} only through the rearrangement bounds. Corollary~\ref{cor:mean-support} places those
bounds, at every composition, inside the bounds of the two-point law with the same mean and support,
so the feasible set and the identified set of any responsiveness distribution on $[\RefMu, 1]$ with
mean $\RefMeanRho$ are contained in those of the two-point law, whether or not composition
responds. In the reference economy the corollary gives the statistic the interval
$[\AssignMlo, \AssignMhi]$, the pair of extremal assignments of the two-type benchmark, so
\YBinPc{} percent is the largest width any marginal with that mean and support can produce.

Read the reference experiment as a rate change of \PolRate{} percent. Across the identified set the
output response runs from \PolMultLo{} to \PolMultHi{} times that change. Someone who does not
observe the assignment has a ready default, which is to impute the joint distribution by matching
the two marginals. That is the independent assignment, and it delivers \PolMultInd{}, while the
truth can sit anywhere from \PolImputeLo{} to $+\PolImputeHi{}$ percent away from it. The identified
set does not contain zero, so no admissible assignment reverses the direction of the experiment, and
the ambiguity is about magnitude. The imputation also does more than misstate a magnitude. At
$\xi = 1$ it sets $\Mstat = (1-h)\E[\rho]$, so the denominator of \eqref{eq:Ysolved} becomes
$(1-h)\left(1 - \psi\E[\rho]\right)$ and the constrained share cancels against the numerator.
Moving $\lambar$ so that the share ranges over $[\PolShareLo, \PolShareHi]$ leaves the aggregate
response unchanged to $\PolShareSpread$, so under an imputed assignment it does not matter whether
six percent or eighty percent of households are hand to mouth. In this economy every effect the
constrained share has on the aggregate runs through the assignment, and imputing the assignment
deletes that channel instead of approximating it. Assuming the expectations heterogeneity away is
a different error and a larger one. With every household rational the response is \PolMultRat{},
\PolRatGap{} percent above the upper endpoint of the identified set, so heterogeneity moves the
answer whatever the sorting turns out to be.

\subsection{Bounded transition hazards}
\label{sub:hazard}

The identified sets above admit every hazard profile that Lemma~\ref{lem:stationary}(ii) allows,
and some of those profiles are extreme. Balance type by type gives
$\Prob(s = C \mid \rho) = \lambda_{\mathrm{in}}(\rho) / \left(\lambda_{\mathrm{in}}(\rho) +
\lamout\right)$, so the extremal assignments of the reference economy, which place one
responsiveness type at a constrained share of two thirds and the other at zero, require one type
to become constrained at \HzNeed{} times the average inflow hazard, $\bar\lambda_{\mathrm{in}} =
\lamout h/(1-h) = \HzAvg$, and the other type never to become constrained. A natural restriction
bounds every type's hazard relative to that average, $\lambda_{\mathrm{in}}(\rho) \le
m\,\bar\lambda_{\mathrm{in}}$, which by the balance condition is
\begin{equation}
  \Prob(s = C \mid \rho) \;\le\; \frac{m\,\bar\lambda_{\mathrm{in}}}{m\,\bar\lambda_{\mathrm{in}} + \lamout},
  \label{eq:hazard-cap}
\end{equation}
and a two-sided version adds $\lambda_{\mathrm{in}}(\rho) \ge \bar\lambda_{\mathrm{in}}/m$. The
multiple $m$ is unit free, and $m = 1$ gives every type the average hazard, so that
Lemma~\ref{lem:stationary}(i) returns the independent assignment. Both bounds are linear
restrictions on the joint law of the kind Theorem~\ref{thm:moments} admits, so the identified set
for the statistic remains an interval, with endpoints that put the largest admissible constrained
share on the least or the most responsive households and the smallest on the rest. Where composition
responds the caps move with $h$, and the feasible set is again the fixed point of
Definition~\ref{def:Mfeas} with \eqref{eq:hazard-cap} added to the rearrangement bounds.

\begin{table}[H]
\centering
\caption{The identified set when type-specific inflow hazards are bounded}
\label{tab:hazard}
\footnotesize
\begin{tabular}{@{}c cc cc cc@{}}
\toprule
 & \multicolumn{2}{c}{Reference, two-point} & \multicolumn{2}{c}{Reference, uniform} & \multicolumn{2}{c}{$\xi = \BtwoXi$, two-point} \\
\cmidrule(lr){2-3}\cmidrule(lr){4-5}\cmidrule(lr){6-7}
Bound $m$ & upper & two-sided & upper & two-sided & upper & two-sided \\
\midrule
1 & 0.00 & 0.00 & 0.00 & 0.00 & 0.00 & 0.00 \\
1.5 & 7.41 & 6.48 & 5.76 & 3.46 & 9.50 & 7.84 \\
2 & 12.96 & 10.37 & 8.64 & 5.76 & 16.99 & 12.34 \\
3 & 20.74 & 14.81 & 11.52 & 8.64 & 28.02 & 17.29 \\
4 & 25.93 & 17.28 & 12.96 & 10.37 & 28.79 & 19.95 \\
6 & 25.93 & 19.94 & 14.40 & 12.35 & 28.79 & 22.75 \\
10 & 25.93 & 22.22 & 15.56 & 14.14 & 28.79 & 25.10 \\
none & 25.93 & 25.93 & 17.28 & 17.28 & 28.79 & 28.79 \\
\bottomrule
\end{tabular}
\begin{minipage}{0.9\textwidth}
\vspace{0.5em}
\footnotesize
\emph{Notes.} Width of the identified set for the aggregate, in percent of its midpoint. The upper bound requires $\lambda_{\mathrm{in}}(\rho) \le m\,\bar\lambda_{\mathrm{in}}$ for every type, where $\bar\lambda_{\mathrm{in}} = \lamout h/(1-h)$ is the average inflow hazard that stationarity fixes, and the two-sided bound adds $\lambda_{\mathrm{in}}(\rho) \ge \bar\lambda_{\mathrm{in}}/m$. At $m = 1$ every type carries the average hazard and the assignment is the independent one. The one-sided bound stops binding in the reference economy once $m$ reaches the multiple the extremal assignments require, while the two-sided bound binds for every finite $m$. The reference columns use Table~\ref{tab:reference}, with responsiveness on $\{\RefMu, 1\}$ or uniform on $[\RefMu, 1]$. The last two columns use the second benchmark, which sets $\xi = \BtwoXi$ and $\theta = \BtwoTheta$, and there the caps are evaluated at the composition each candidate assignment induces.
\end{minipage}
\end{table}

Most of the ambiguity survives restrictions that rule out the extreme profiles
(Table~\ref{tab:hazard}). In the reference economy, if no type becomes constrained at more than
twice the average rate, the identified set still spans \HzRefUpTwo{} percent of its midpoint, half of
the unrestricted \HzRefUpNone{} percent, and a cap at three times the average leaves \HzRefUpThree{}
percent. The two-sided bound, which also rules out types that almost never become constrained, is
more restrictive, at \HzRefTwTwo{} and \HzRefTwThree{} percent for the same two values, and it binds
for every finite $m$, reaching \HzRefTwTen{} percent at $m = 10$. Under the uniform marginal the caps
also bind at the unrestricted endpoints, so a cap at four times the average still narrows that set
while it no longer narrows the two-point one. In the second benchmark the same caps leave
\HzBtwoUpTwo{} and \HzBtwoUpThree{} percent. The size of the counterfactual set is therefore a
statement about how segregated expectations mechanisms can be across economic states, and the table
gives the mapping from one to the other. Data on transitions by household type would turn the
multiple into an empirical bound.

\begin{proposition}[The coefficient in primitives]
\label{prop:delta-primitives}
In the economy of this section, on a branch satisfying Assumption~\ref{ass:regular}, the
coefficient in Proposition~\ref{prop:delta-band} is
\begin{equation}
  c \;=\; \frac{\psi\,\lambar}{h\,D} .
  \label{eq:c-primitives}
\end{equation}
If in addition the conditions of Proposition~\ref{prop:delta-band}(iii) hold at the unsorted point,
so that it is interior to a non-degenerate feasible interval with
$1 + \E[T^{C}]h_{M} \neq 0$, the band is small enough that the relevant component does not meet the
boundary of that interval, and $Y \neq 0$ there, then
\begin{equation}
    \frac{W_{Y}(\delta)}{\left|Y\right|}
  \;=\; \frac{2\,\psi\,\lambar}{h\,D\,\left|1 + \E[T^{C}]h_{M}\right|}\,\delta
  \;+\; o(\delta),
  \qquad h_{M} = 0 \ \text{ when } \ \xi = 1 .
  \label{eq:c-width}
\end{equation}
None of those conditions follows from Assumption~\ref{ass:regular}. A degenerate $\Frho$ satisfies
it while feasibility pins a single assignment, so every band gives zero width and no positive
coefficient can describe it.
\end{proposition}

\begin{proof}
The comparative static is $dY/d\Mstat = N/D$ from \eqref{eq:cramer}, with $N = \psi Y W$ by
Corollary~\ref{cor:N-factor} and $W = \lambar/h$ by Theorem~\ref{thm:feasibility}. So
$dY/d\Mstat = c\,Y$ with $c = \psi\lambar/(hD)$, which is the hypothesis of
Theorem~\ref{thm:ge-sharp} with that coefficient and gives \eqref{eq:c-primitives}. Under the
further conditions stated, Proposition~\ref{prop:delta-band}(iii) applies and gives
\eqref{eq:c-width}.
\end{proof}

With $h$ and $D$ held fixed, the same ignorance about the matching widens the set more when demand
is more forward looking, when households move through the constrained state faster, and when the
constrained share is smaller, the statistic then being a larger share of a smaller group. Holding
the numerator bounded away from zero, $c$ diverges as $D$ approaches zero from above, which marks
the neighbourhood Assumption~\ref{ass:regular} excludes. A researcher who can bound the heterogeneity
of the behavioural loadings obtains $\delta$ through Corollary~\ref{cor:dispersion} and then a band
on the aggregate through \eqref{eq:c-primitives}, using a known $\Prob(S)$ where composition is fixed
and its path along the branch or a uniform bound on it otherwise. If that band is too wide to be
useful, \eqref{eq:c-primitives} also says how much narrower it would become under a given
improvement in the measurement of $\delta$.

\subsection{What a spending contrast sees}
\label{sub:contrast}

One object the empirical section reads is already determined by the model. By \eqref{eq:cC} a
constrained household's spending response is $\xi$ times the aggregate response, identical for every
value of its responsiveness, and by \eqref{eq:cS} an unconstrained household's is
$-\sigma\dot{r} + \psi\rho\dot{Y}$. Differentiating the aggregation identity along the equilibrium
and separating the average of the individual within-state responses from the movement of
composition,
\begin{equation}
  \Delta_{\mathrm{true}}
  \;=\; \left(\xi - 1\right)\dot{Y} \;+\; \dot{h}\left(\xi Y + \sigma r\right)
  \;+\; \psi Y \dot{\Mstat} ,
  \label{eq:deltagen}
\end{equation}
with a dot denoting the derivative along the policy experiment. The last term is the movement of
the statistic itself, and a counterfactual has to say what happens to the joint law of state and
responsiveness while the experiment runs, since that rule fixes $\dot{\Mstat}$. When composition
changes the joint law necessarily changes with it, so a rule specifies what is held fixed, for
example the sorting coordinate $z$ or a transition rule, and not the joint law itself.

\begin{proposition}[The no-composition benchmark has no observable contrast]
\label{prop:knife}
Suppose that along the experiment the joint law of state and responsiveness changes only through
the constrained share, so that it is held fixed whenever $h$ is. Then at $\xi = 1$,
$\Delta_{\mathrm{true}} = 0$ at every admissible assignment, while the aggregate continues to
respond to the assignment at every point of a non-vanishing branch.
\end{proposition}

\begin{proof}
At $\xi = 1$ Theorem~\ref{thm:feasibility} reads $h\,W = \lambar$ with $W = \lamout + \lambar$,
which involves neither the aggregate nor the assignment, so $h$ takes the same value at every
admissible assignment and is constant along the experiment, giving $\dot{h} = h_{M} = 0$. Under
the stated rule the joint law is then constant along the experiment, so $\dot{\Mstat} = 0$ as
well. Every term of \eqref{eq:deltagen} then vanishes, the first with $\xi - 1$. The aggregate
response is Theorem~\ref{thm:main}, whose first relation does not vanish on a branch where $Y$
does not vanish identically.
\end{proof}

The hypothesis is a property of the counterfactual, and the rest of the paper maintains it. A policy
that reallocates households across states at fixed composition violates it, since in the two-type
case it moves the coupling $z$ with $h$ fixed and the contrast becomes $-(1-\mu)\psi Y\dot{z}$. Its
size is easy to bound in the reference economy. With $Y$ between \ReaYlo{} and \ReaYhi{} on the
feasible set, a reallocation large enough to produce the smallest contrast found at $\xi = \XidVal$
below would have to move $z$ by \ReaEtaPoint{} per percentage point of the policy rate, more than the
whole feasible range of $z$, whose width is \ReaZwidth. Within the stated class of rules, at
$\xi = 1$ the aggregate stays sensitive to $\Mstat$ and is set identified, while the observable
contrast is insensitive to it, so the assignment moves the aggregate over $\ChainWunrestricted$
percent of its midpoint and this contrast sees none of it.

Away from the benchmark the last term of \eqref{eq:deltagen} has to be evaluated. In the two-type
case, \eqref{eq:binary-M} gives $\dot{\Mstat} = -\mu\dot{h} - (1-\mu)\dot{z}$ in general, so that
\begin{equation}
  \Delta_{\mathrm{true}}
  \;=\; \dot{h}\left(\xi Y + \sigma r - \mu\psi Y\right) \;+\; \dot{Y}\left(\xi - 1\right)
  \;-\; (1-\mu)\,\psi Y \dot{z} .
  \label{eq:deltatrue}
\end{equation}
Section~\ref{sec:empirical} works with the rule $\dot{z} = 0$, which holds $\Prob(s = C \mid \rho =
1)$ fixed and lets the less responsive type absorb every movement of composition. Holding
$\Prob(s = C \mid \rho = \mu)$ fixed instead, or the composition of the constrained pool, leaves the
sign of the contrast unchanged at every incidence in the grid of Section~\ref{sec:empirical} and
changes the scale window reported there by at most \ReaRelPct{} percent.

\section{What data restrict the counterfactual}
\label{sec:empirical}

\subsection{What grouped data can restrict}
\label{sub:groups}

Evidence rarely delivers a household-level responsiveness, and what it does deliver are
restrictions on the joint distribution, so the restrictions the construction can use decide which
data make the counterfactual set smaller. Suppose households are also observed in groups $g$ with
shares $\pi_{g}$, where the grouping is something a survey records, such as an income or liquidity
category. The restrictions that data of this kind produce are linear in the joint law. They include
the responsiveness marginal, the state marginal, the group shares, group-average responsiveness
$\E[\rho \mid g] = m_{g}$, and, where a second source supplies it, how each group divides across
economic states, $\Prob(s = C \mid g)$.

\begin{theorem}[Sharp bounds under moment restrictions]
\label{thm:moments}
Let $\mathcal{G}$ be finite. Let the admissible joints be those laws on
$\{C,S\} \times [0,\bar\rho] \times \mathcal{G}$ satisfying any finite collection of linear
restrictions of the kind listed above, and suppose the restrictions are jointly satisfiable, so
that at least one admissible law exists, and that $\pi_{g} > 0$ for every group whose conditional
moment is restricted. The admissible laws then form a non-empty weakly compact convex set, and since
$\Mstat$ is a bounded linear functional its image is a compact interval whose endpoints solve two
linear optimization problems over probability measures. When $\Frho$ has finite support these reduce
to ordinary finite-dimensional linear programs. Adding restrictions shrinks the admissible set, so
the identified sets for $\Mstat$ are nested, and because the aggregate is a continuous function of
the statistic on a regular branch its identified sets are nested by inclusion in the same order.
\end{theorem}

\begin{proof}
Every restriction listed is linear in the joint and the objective
$\Mstat = \E[\rho\,\mathbf{1}\{s=S\}]$ is linear and bounded on the stated support. The
admissible set is an intersection of the space of probability measures on a compact product
space with finitely many closed half-spaces and hyperplanes, hence weakly compact and convex, and
non-empty by hypothesis, so the image of a bounded linear functional is a compact interval and the
endpoints are attained. Satisfiability has to be assumed, because restrictions of the listed kinds
can conflict. With a single group carrying the whole population, $\Frho = \delta_{0}$ forces
$\E[\rho \mid g] = 0$, so pairing it with $\E[\rho \mid g] = 1$ admits no law at all and neither
endpoint exists. Intermediate values are attained by mixing the two optimizers, which preserves every
linear constraint. Nesting is immediate because adding constraints shrinks the admissible set, and it
carries to the aggregate as inclusion of images, since a continuous map sends a subset into the
image of the superset. Monotonicity is not used, and regularity would not supply it. With
$H \equiv h_{0}$ and $G = 2 + \Mstat(1 - \Mstat)$ the branch $Y = 2 + \Mstat(1 - \Mstat)$ is
unique, continuously differentiable and non-vanishing with $D = 1 > 0$, yet $Y' = 1 - 2\Mstat$
changes sign on $[0,1]$, so monotonicity is a hypothesis of Theorem~\ref{thm:ge-sharp} and not a
consequence of Assumption~\ref{ass:regular}.
\end{proof}

\begin{figure}[H]
  \centering
  \begin{subfigure}[t]{0.48\textwidth}
    \centering
    \includegraphics[width=\linewidth]{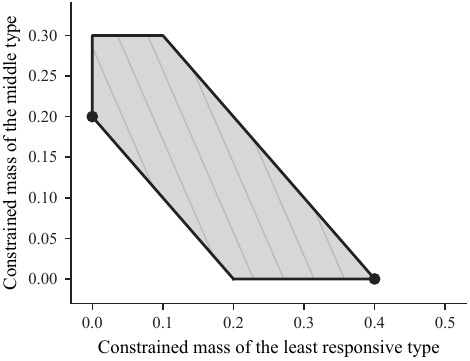}
    \caption{The two marginals alone}
  \end{subfigure}
  \hfill
  \begin{subfigure}[t]{0.48\textwidth}
    \centering
    \includegraphics[width=\linewidth]{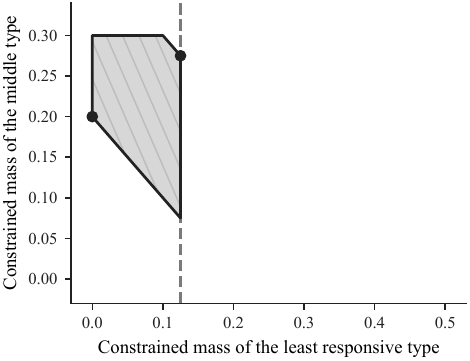}
    \caption{One further restriction}
  \end{subfigure}
  \caption{The assignment problem as a transportation polytope}
  \label{fig:polytope}
  \begin{minipage}{0.95\textwidth}
  \vspace{0.5em}
  \footnotesize
  \emph{Notes.} Three responsiveness types, taking the values $\FigSatSupport$ with masses
  $\FigSatMass$. A coupling is a point in the polygon that the two marginals cut out of a box, the
  axes give the constrained mass of the two lower types, and the third is residual. The statistic is
  linear on that polygon, so its level sets are the parallel lines and its sharp bounds sit at the
  marked vertices. In panel (a) the bounds are $[\FigPolyLo, \FigPolyHi]$, the quantile integrals of
  Theorem~\ref{thm:sharp-M}. Panel (b) adds one linear restriction of the kind
  Theorem~\ref{thm:moments} allows, drawn as the dashed half-plane, and the identified set contracts
  to $[\FigPolyCutLo, \FigPolyCutHi]$, a reduction of \FigPolyCutPc{} percent.
  \end{minipage}
\end{figure}

Theorem~\ref{thm:sharp-M} is the special case with only the two marginals imposed, and the bounded
hazards of Section~\ref{sub:hazard} are another case. The assignment problem is a transportation
polytope whose vertices are the extreme couplings, and a linear restriction cuts it
(Figure~\ref{fig:polytope}).

Which datasets are informative is then settled by a negative result and a positive one.

\begin{theorem}[Group-average responsiveness alone is uninformative]
\label{thm:groups-useless}
Add to the two marginals the group shares $\pi_{g}$ and the group averages $m_{g}$, with no
restriction linking the grouping to the economic state. Suppose the three are jointly
satisfiable, with $\pi_{g} > 0$ for every group whose average is imposed. The identified set for
$\Mstat$ is unchanged and remains the interval of Theorem~\ref{thm:sharp-M}.
\end{theorem}

\begin{proof}
One inclusion is immediate because the constraints are a superset. For the other, take any joint
of $(\rho, g)$ meeting $\Frho$, the group shares and every group average, of which the truth is
one. Define the conditional law of $s$ given $\rho$, independently of $g$, by the comonotone
coupling that places the top $1-h$ of the responsiveness distribution into $S$, splitting the atom
at the quantile if needed. This changes no marginal of $(\rho, g)$, so every group-average
constraint continues to hold, and it attains $\Mhi(h)$. The antitone rule attains $\Mlo(h)$, and
mixtures fill the interval. Satisfiability cannot be dropped, for the same reason as in
Theorem~\ref{thm:moments}, since $\Frho = \delta_{0}$ with one group of unit share and $m_{g} = 1$
admits no law and the augmented set is empty where Theorem~\ref{thm:sharp-M} would give a singleton.
It is automatic when the group moments are taken from a population, which is the case whenever the
theorem is applied.
\end{proof}

Group averages restrict the joint of responsiveness and group, while $\Mstat$ depends on the joint
of responsiveness and economic state, and with nothing tying the grouping to the state the group
dimension can always be rearranged out of the way. A survey reporting average responsiveness by
income group, however large and however precisely measured, therefore says nothing about the
assignment on its own, and what identifies $\Mstat$ is a classification tied to the economic state.

\begin{theorem}[When the grouping reveals the state]
\label{thm:groups-reveal}
Suppose each group lies wholly inside one economic state, so that the observed partition refines
the state partition. Then
\begin{equation}
  \Mstat \;=\; \sum_{g \subseteq S} \pi_{g}\, m_{g} ,
  \label{eq:M-from-groups}
\end{equation}
which is point identified from group shares and group averages alone, with no need for $\Frho$,
for the within-group laws or for any household-level responsiveness.
\end{theorem}

\begin{proof}
Under the hypothesis $\mathbf{1}\{s = S\}$ is a function of $g$, so
$\E[\rho\,\mathbf{1}\{s=S\}] = \sum_{g \subseteq S} \E[\rho\,\mathbf{1}\{g\}]
= \sum_{g \subseteq S}\pi_{g} m_{g}$.
\end{proof}

A repeated cross-section is therefore enough, because a group average is estimable without
following the same household over time.\footnote{A panel would be needed to recover a
household-level responsiveness, which is a within-person object.} The converse fails, since by
Proposition~\ref{prop:nondegenerate} a degenerate responsiveness marginal point identifies the
statistic whatever the grouping looks like, so a classification can cut across the states and still
leave nothing to bound.

\begin{definition}[Scale-free sorting measures]
\label{def:RS}
Assume $\E[\rho] > 0$, which rules out only the case of no responsiveness anywhere, and
$\Prob(s = S) > 0$, equivalently $h < 1$, without which the conditional mean below is not
defined. The statistic $\Mstat$ itself needs neither, being $\E[\rho\mathbf{1}\{s = S\}]$, which
equals zero at $h = 1$. Absolute scale is absorbed into $\psi$, so normalize by
$\bar{m} = \sum_{g} \pi_{g} m_{g}$ and define
\begin{equation}
  \Lambda_{S} \;=\; \frac{\Mstat}{\E[\rho]}
  \;=\; \frac{\sum_{g \subseteq S}\pi_{g} m_{g}}{\bar{m}},
  \qquad
  R_{S} \;=\; \frac{\E[\rho \mid s = S]}{\E[\rho]} .
  \label{eq:RS}
\end{equation}
Under independence of state and responsiveness $\Lambda_{S} = \Prob(s = S)$ and $R_{S} = 1$.
Values of $R_{S}$ below one place responsiveness disproportionately among constrained
households, and values above one among the unconstrained.
\end{definition}

The rest of the section asks how much of the statistic an actual household survey recovers. The
European Central Bank's Consumer Expectations Survey gives a precise upper bound on a spending
contrast across liquidity and income cells, but carrying it into the model requires a composite
scale $\kappa$ that the survey does not identify, so the exercise shows what an observable spending
contrast can and cannot do for the identified set and does not deliver an estimated bound on the
aggregate. The answer depends on the incidence of income. At proportional incidence the contrast is
insensitive to the assignment whatever its precision, by Proposition~\ref{prop:knife}, and away from
it the contrast restricts the assignment only for values of $\kappa$ inside a narrow window.
Section~\ref{sub:cfm} then reports an exercise on dated financial news whose classification is of
the kind Theorem~\ref{thm:groups-reveal} needs.

\subsection{From an observable contrast to the statistic}
\label{sub:chain}

The survey identifies an observable response contrast, while the assignment statistic stays
unmeasured, and five maintained conditions carry the contrast to the model, an exclusion and four
mappings. I state each once here, and the calculations below condition on all of them.

The exclusion comes first because the others presume it. Country-by-round effects remove whatever
the signal does to every cell alike, so what identifies the map is the difference across cells
within a country and a round, and any channel that moves cells differently enters the estimate. A
scale does not remove such a channel, because it multiplies the structural part and leaves the rest
where it is. The assumption is that, conditional on the included effects and on a predetermined
cell, the differential association between the signal and the spending revision runs only through
the news the loading responds to. Section~\ref{sub:cfm} carries the same kind of restriction for its
own design under the name exposure exogeneity.

The outcome bridge runs from a spending question to consumption. Of the four spending questions I
use the two open-ended ones, because a percentage change is closer to something the model can meet
than an ordinal category is. The gap is more than one of units. Expenditure is not consumption, so
the spending concept and the normalisation per household have to be reconciled, and the outcome in
\eqref{eq:ces-spec} is a difference between consecutive rounds of a twelve-month growth rate whose
windows overlap, so the coefficient is a revision in an annual rate. That rate is realised in the
retrospective question and expected in the forward-looking one, and both are used. The bridge is
therefore an operator,
\begin{equation}
  \Delta_{\mathrm{obs}} \;=\; \mathcal{L}_{C}\!\left(\text{structural consumption response}\right),
  \label{eq:opbridge}
\end{equation}
with $\mathcal{L}_{C}$ carrying the twelve-month horizon, the overlap of the windows, expenditure
against consumption and any difference in timing and normalisation, and it collapses to a scalar
under a proportionality restriction on the response. The ordinal questions have a scale with no
structural meaning under any scoring, so they do not discipline the band, but they corroborate the
pattern. With the categories placed in economic order and scored three ways, one of them compressing
the extremes and one expanding them, no configuration rejects across either ordinal outcome or
either signal family, so the absence of detectable heterogeneity is not an artefact of the scoring.

The signal bridge, $\mathcal{L}_{Z}$, runs from one standard deviation of an observed macro series
to one unit of the news the loading responds to, and it is an operator for the same reason, because
an observed series is not an identified shock and its comovement with the aggregate is not a
structural response. Where it is represented by a scale, I measure $\kappa$ in units of the
structural loading per unit of the observed response, so that the bound multiplies by $\kappa$. If
one instead writes the model's news as $\kappa_{Z}$ times the observed signal, then $\kappa$ is the
reciprocal of $\kappa_{Z}$ and a larger $\kappa_{Z}$ tightens the bound. Only the product of the
outcome and signal scales enters, so they are carried as one composite.

The classification bridge runs from an observable partition to the structural state. The theory
writes $s = S$ for the unconstrained household, so I write $\mathbf{1}_{C}$ for the indicator of the
constrained one. The two indicators sum to one, so
$\Cov(T^{C}, \mathbf{1}\{s = S\}) = -\Cov(T^{C}, \mathbf{1}_{C})$, and consistently with
\eqref{eq:decomp} $\Cov(T^{C}, \mathbf{1}_{C}) = M_{0} - \Mstat$. The bridge is stated for
$\mathbf{1}_{C}$, which the observable partition proxies, and the letter $D$ stays reserved for the
equilibrium determinant of \eqref{eq:cramer}.
\begin{assumption}[Non-differential classification]
\label{ass:nondiff}
Let $\widehat{C}$ be the classification, with
$\Prob(\widehat{C} = 1 \mid \mathbf{1}_{C} = 1) = 1 - e_{1}$ and
$\Prob(\widehat{C} = 1 \mid \mathbf{1}_{C} = 0) = e_{0}$, and let
\begin{equation}
  \E\!\left[\widehat{C} \mid y, T^{C}, \mathbf{1}_{C}\right] \;=\;
  \E\!\left[\widehat{C} \mid \mathbf{1}_{C}\right] \;=\; e_{0} +
  \left(1 - e_{0} - e_{1}\right)\mathbf{1}_{C} .
  \label{eq:nondiff}
\end{equation}
\end{assumption}
The measured response $y$ appears in the conditioning set alongside the loading, and both are
needed, because conditioning on the loading alone delivers the identity for a contrast in loading
units and not for one in the units the survey measures. A classification that reads the response
within a true state satisfies the weaker version and still breaks the correction. With a constant
loading, rates of a quarter each and a response independent of the state, the weaker version holds
by construction while the correction returns a contrast of one half where the truth is zero.
Independence of $\widehat{C}$ from $(y, T^{C})$ given the state is sufficient and stronger than
needed. The response channel is the one that binds, so a household that misreports its liquidity for
reasons connected to how much its spending moved breaks the correction even when the loading is
uninformative. Taking the loading channel as the tractable case and writing
$e_{0}(\rho) = e_{0} + \tau\left(\rho - \E[\rho]\right)$ for the differential part with $e_{1}$
fixed, the contrast recovered below acquires the additive term
$\tau\psi\dot{Y}(1-h)\Var(\rho) / \left[h(1 - e_{0} - e_{1})\right]$, which is present even when the
assignment is independent. At $\tau = \RankTau$ it is $\RankArtXid$, against a contrast that never
falls below $\RankXidDlo$ over the swept assignments in the economy the exercise uses, so the
artefact averages $\RankArtXidPct$ percent of that contrast, while at the benchmark of
Proposition~\ref{prop:knife} it is the whole of the recovered contrast, because the true one is zero.
Assume also
\begin{equation}
  e_{0} + e_{1} < 1,
  \label{eq:informative}
\end{equation}
which costs no generality because $e_{0} + e_{1} > 1$ means the proxy is negatively related to the
state and one relabels it. Writing $\Delta_{T} = \E[T^{C} \mid \widehat{C} = 1] - \E[T^{C}]$ for the
contrast in loading units between the classified group and the average gives
\begin{equation}
  \left|\Cov\!\left(T^{C}, \mathbf{1}_{C}\right)\right|
  \;=\; \frac{\gamma\,\left|\Delta_{T}\right|}{1 - e_{0} - e_{1}},
  \qquad \gamma = \Prob(\widehat{C} = 1),
  \label{eq:misclass}
\end{equation}
with $\gamma$ the share classified as constrained. The latent constrained share cancels, which
matters because a state that is structurally unobserved has no identified prevalence. As
$e_{0} + e_{1}$ approaches one the bound diverges, because $\widehat{C}$ then carries no information
about the structural state and cannot bound the matching however sharp the observable contrast is.
The survey observes a spending contrast and not $\Delta_{T}$, and \eqref{eq:truecontrast} below is
this same correction written in those units.

The representativeness bridge runs from the estimation sample to the population the model
describes. The covariance in \eqref{eq:decomp} is an expectation over that population, while every
ingredient of the observable contrast is computed on the sample of consecutive-round revisions, and
the bridge is the equality of $\Delta_{\mathrm{obs}}$ on the two. Preserving the cell shares under
selection is not sufficient for it, since selection can move the responses inside a cell. The survey
supplies a respondent weight calibrated to the adult population, which the estimates here do not
use, and Appendix~\ref{sub:weighting} shows that neither weighting reproduces the model's
population. In order, the steps between the inference and the aggregate are
\begin{align*}
  \small
  \underbrace{\mathcal{C}_{R}}_{\text{inference}}
  \;&\longrightarrow\;
  \underbrace{d_{\mathrm{obs}}}_{\text{data}}
  \;\longrightarrow\;
  \underbrace{\mathcal{L}_{C}}_{\substack{\text{outcome and}\\ \text{dynamic bridge}}},\;
  \underbrace{\mathcal{L}_{Z}}_{\text{signal bridge}},\;
  \underbrace{(e_{0}, e_{1})}_{\text{state bridge}},\;
  \underbrace{\mathcal{W}}_{\substack{\text{representativeness}\\ \text{bridge}}}
  \\[4pt]
  \;&\longrightarrow\;
  \underbrace{\Mfeas^{\mathrm{data}}(\kappa)}_{\substack{\text{assignments the bound}\\ \text{leaves admissible}}}
  \;\longrightarrow\;
  \underbrace{Y\!\left(\Mfeas^{\mathrm{data}}(\kappa)\right)}_{\text{the aggregate}} ,
\end{align*}
where the outcome and signal bridges enter only through the composite $\kappa$ and the state bridge
is exact given its two rates together with Assumption~\ref{ass:nondiff}.

\subsection{The Consumer Expectations Survey}
\label{sub:ces}

The Consumer Expectations Survey is a monthly panel of households in eleven euro area countries,
Austria, Belgium, Finland, France, Germany, Greece, Ireland, Italy, the Netherlands, Portugal and
Spain, running from April 2020. It carries 1,315,684 household-month observations on 156,554
households over seventy five rounds, and the master file of consecutive-round revisions, from which
each map takes the observations its own outcome and signals leave, has 1,072,891 observations on
87,893 households. Expectations and spending are recorded for the same household in the same month,
which allows the two maps to be compared on the households that answer both. Estimated separately
the two use different samples, because the open-ended spending questions carry a non-response code
often enough to cost about one revision in five and a half, roughly one round in ten, while the
expectation questions carry none.

The economic state is proxied by a household's own report of whether it has sufficient liquidity to
meet an unexpected expense, taken in the previous round so that it is predetermined with respect to
the signal, and crossed with the household's disposable income quintile, computed within country and
round, which gives ten cells. Liquidity is correlated with income without being income under another
name, since within the constrained group the cell weights fall across quintiles from 8.5 percent of
the sample in the lowest to 2.3 percent in the highest, while within the unconstrained group they
rise from 9.5 to 19.9 percent. The outcome is household spending, which the survey asks about in a
retrospective and a forward-looking question, each in an open-ended form recording a percentage
change over twelve months and in an ordinal form recording a category. I use the two open-ended
measures, and the two ordinal ones corroborate. The variation is of two kinds. The external signals
are the monthly change in the country's annual HICP inflation rate and in its unemployment rate, from
the ECB Data Portal and dated so that the release had occurred before the interview, and the
intraday surprise around Governing Council announcements from the euro area monetary policy database
of \citet{altavilla2019}. The surprises are run over the same grid of twenty-four configurations and
detect nothing either, before or after a multiplicity correction, so Table~\ref{tab:ces} reports the
price and unemployment family, and Appendix~\ref{app:inference} returns to the surprises because the
timing rule binds hardest there. The internal variation, which I call survey-common variation, is the
round-level mean revision of an expectation across all households, so it is the common movement in
the survey's own measured expectations, which no identification makes a shock.

The survey measures a response, estimated within respondent and between consecutive rounds,
\begin{equation}
  \Delta C_{ict}
  \;=\; \alpha_{i} + \tau_{ct}
      + \sum_{g,q,k}\beta_{gqk}\,\mathbf{1}_{igq}\,Z^{k}_{ct}
      + \varepsilon_{ict},
  \label{eq:ces-spec}
\end{equation}
where $\mathbf{1}_{igq}$ picks out the cell with liquidity classification $g$ and income quintile
$q$, both dated $t-1$. The classification is the binary $\widehat{C}$ of Section~\ref{sub:chain}, so
the ten cells are its two values crossed with the five quintiles. The household state is
predetermined, the signal had been published before the interview, and country-by-round effects
absorb every movement common to a country in a month, so what is identified is whether cells inside
the same country and month respond differently, and the estimand is the coefficient matrix demeaned
across cells.

Under an external anchor nothing is detectable on either side (Table~\ref{tab:ces}). Under the
survey's own common variation two expectation-map tests reject while the same variation reveals
nothing in spending across twelve configurations built from the two open-ended measures. Those
estimates are a diagnostic, because their signal is built from the outcome sample itself, so every
structural bound below uses the external-signal specification, and Appendix~\ref{app:inference}
reports what the survey-common one does when the signal is separated from the estimation sample.
Comparing the two maps to one another does not change this. Separate tests against zero do not
establish that the maps differ, and neither does a test of equality between them, since the outcomes
are measured in different units and \eqref{eq:opbridge} leaves the bridge between them unidentified.
What survives a change of units is whether one scalar bridge reconciles them, and that is not
rejected in any of the $\PropN$ pairings, with the inverted sets for the scalar all containing zero
(Table~\ref{tab:pairings}).

\begin{table}[H]
\centering
\caption{The two heterogeneity maps and the observable bound}
\label{tab:ces}
\footnotesize
\setlength{\tabcolsep}{4pt}
\begin{tabular}{@{}lcc>{\raggedright\arraybackslash}p{0.26\textwidth}@{}}
\toprule
  & \multicolumn{2}{c}{$p$-value for $H_{0}: R = 0$} & \\
\cmidrule(lr){2-3}
source of variation & expectations & spending & interpretation \\
\midrule
external macro signals & $\TThreeInflRaw$ / $\TThreeInc$ & $\TThreePubSpend$ & nothing
detectable \\
survey-common variation & $0.0013$ / $0.0064$ & $0.0649$ & generated signal, a diagnostic \\
\midrule
 & \multicolumn{2}{c}{ninety-five percent upper bound} & \\
\cmidrule(lr){2-3}
observable contrast & --- & $d_{\mathrm{obs}} = \TimDobsSegment$ & the input to what
follows \\
\bottomrule
\end{tabular}
\begin{minipage}{0.9\textwidth}
\vspace{0.5em}
\footnotesize
\emph{Notes.} Entries are $p$-values for $H_{0}: R = 0$ on the cell-demeaned map, with cells given by
liquidity crossed with income lagged one round. Under external signals they are the largest over the
segment of timing mixtures with one share common to every country and round, which requires both
candidate signals for the same observation and so uses $\TThreeNexp$ revisions for the
inflation-expectation map, $\TThreeNexpInc$ for the income-expectation map, $\TThreeNspend$ for the
expected-spending map and $\TThreeNspendPast$ for the retrospective-spending map, on which the bound
is attained. The survey-common construction is contemporaneous and admits no timing choice. The
spending column is the smallest $p$-value over the two open-ended measures, and under survey-common
variation over the six signals crossed with them. The entries use the rule of \citet{ddg2026}, which
sets the two-way arm aside when its own statistic is negative. A variant that also sets it aside
wherever the estimated two-way matrix fails to be positive definite makes rejection easier and gives
$\TThreeInfl$, $\TThreeInc$ and $\TThreeSpend$ in the same three cells. The bound is the largest
value of the contrast the data cannot rule out at ninety-five percent, maximised over the timing
segment with one share common to every country and round, in percentage points of a twelve-month
spending revision per standard deviation of signal. On the sample supporting it, $\TimGamma$ of
households are classified as constrained. Appendix~\ref{app:inference} gives the inference, the
ordinal corroboration and the timing sensitivity of Table~\ref{tab:timing}.
\end{minipage}
\end{table}

The dependence is two-way, since households recur across rounds and share them, and I use the
procedure of \citet{ddg2026} because it is the only candidate with approximately correct size in both
validation designs (Appendix~\ref{app:inference}). The survey records the round of interview but not
the day, so respondents inside one country and round may have seen different releases and the true
signal is a household-level mixture. Write $d_{ct}$ for the difference between the two candidate
signals and $L_{i}$ for the indicator that respondent $i$ had seen the later one, so the true
regressor is $Z_{c,t-2} + d_{ct}L_{i}$ and its interaction with the cell is
$\mathbf{1}_{igq}Z_{c,t-2} + \mathbf{1}_{igq}d_{ct}L_{i}$. If the chance of having seen the later
release does not depend on the cell within a country and round, the second piece has conditional
mean $\mathbf{1}_{igq}d_{ct}\pi_{ct}$ and the rest is orthogonal noise, so the mixture is a pure
design with the convex signal
\begin{equation}
  Z(\pi) \;=\; (1-\pi)\,Z_{c,t-2} \;+\; \pi\,Z_{c,t-1} .
  \label{eq:zpi}
\end{equation}
The share is $\pi_{ct}$ in the derivation and a single $\pi$ in the signal, which restricts it to be
the same in every country and round, and the two designs the lags name are the endpoints of the
nuisance. Every configuration is evaluated along the whole segment and summarised by
\begin{equation}
  p_{\mathrm{robust}} \;=\; \max_{\pi \in [0,1]} p(\pi),
  \label{eq:probust-app}
\end{equation}
which rejects only if every admissible mixture does. Taking the endpoints alone would not deliver
that for the bound, because the $p$-value is maximised at an endpoint while the bound is maximised in
the interior, at $\TimPiStar$, where it is $\TimDobsSegment$ against $\TimDobsEndpoints$ at the
endpoints. The rule binds in the monetary-surprise family, where the liquidity-by-income cells on the
ordinal spending measure reject at one month and come nowhere near rejecting at two.

The single share is a restriction, and the bound is sensitive to it. Letting the share take a
separate value in each of the \TimNcty{} countries or in each of the \TimNyr{} survey years, the
largest bound found on the retrospective measure is $\TimBlkPastCty$ with shares by country and
$\TimBlkPastYr$ with shares by year, against $\TimComPast$ with one share, and on the expected
measure the three figures are $\TimBlkExpCty$, $\TimBlkExpYr$ and $\TimComExp$. These are numerical
maxima, found by coordinate ascent from \TimNstart{} starting points and checked over every vertex of
the share box and \TimNrand{} uniform draws, so they bound the supremum over each family from below
and are not certified, and on the expected measure the two searches stop at different local maxima.
A numerical maximum cannot serve as a confidence bound for its family, so the largest figure found,
$\TimDobsBlock$, $\TimDobsRatioPct$ percent above the one-share value, is a sensitivity, and the
confidence statements below are made for the single-share family. That bound is itself located on a
grid whose refinement in Appendix~\ref{app:inference} leaves it unchanged at the reported precision.
Enlarging the family can only raise a maximum $p$-value, so the non-detections of
Table~\ref{tab:ces} survive either relaxation.

The bound comes from inverting the test and not from an estimate. Inversion gives a confidence set
for the map, and the observable analogue of the matching contrast is a linear functional of the
response map, the difference between the average response in the classified group and the average
response overall, with one coordinate per signal, $\ProjDim$ of them against $\ProjFull$ for the map.
I conduct the inference on the projected contrast directly, because inverting a simultaneous test on
the whole map and reading a low-dimensional functional off it pays for directions of the map that
the aggregate never loads on. Over the two open-ended measures the timing-robust bound on the
observable contrast is $\TimDobsSegment$ per standard deviation of signal, the largest value
\eqref{eq:bvector} that the confidence set for the projected contrast admits, attained on the
retrospective question with $\TimGamma$ of the sample classified as constrained. The reported
construction is the componentwise one, whose validity conditions are the weaker of the two, and the
single-ellipsoid majorant gives $\TimDobsMatrixMax$ as a check.

The bound restricts a spending response, while the object the theory needs is a loading, so the two
are connected through the model. Under Assumption~\ref{ass:nondiff}, writing $y$ for the measured
response, $\Cov(y, \widehat{C}) = (1 - e_{0} - e_{1})\Cov(y, \mathbf{1}_{C})$, and expanding both
covariances in terms of group contrasts,
\begin{equation}
  \Delta_{\mathrm{true}}
  \;=\; \frac{\gamma\,\Delta_{\mathrm{obs}}}{h\,(1 - e_{0} - e_{1})} ,
  \qquad
  \gamma \;=\; (1 - e_{1})\,h + e_{0}\,(1 - h) ,
  \label{eq:truecontrast}
\end{equation}
where $\Delta_{\mathrm{obs}}$ is the measured contrast between the classified group and the sample
and $\Delta_{\mathrm{true}}$ is the model's contrast between the constrained group and the
population. The classified share is implied by the constrained share and the two rates, and under
perfect classification $\gamma = h$ and the correction is one. In the two-type economy
$\Delta_{\mathrm{true}}$ is the contrast \eqref{eq:deltatrue} under the rule $\dot{z} = 0$, fixed
before any survey is read. It is not the covariance $\Cov(T^{C}, \mathbf{1}_{C}) = M_{0} - \Mstat$ up
to any scale, because the covariance vanishes at the independent assignment, which is interior to
the feasible set, while in each economy used below the contrast vanishes nowhere on that set, and a
positive scale carries zeros to zeros. Both objects restrict the assignment, and they restrict it
differently.

\begin{figure}[H]
  \centering
  \begin{subfigure}[t]{0.48\textwidth}
    \centering
    \includegraphics[width=\linewidth]{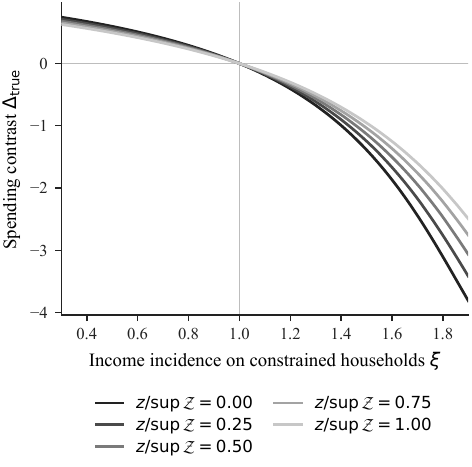}
    \caption{Sensitivity of the spending contrast}
    \label{fig:informative-contrast}
  \end{subfigure}
  \hfill
  \begin{subfigure}[t]{0.48\textwidth}
    \centering
    \includegraphics[width=\linewidth]{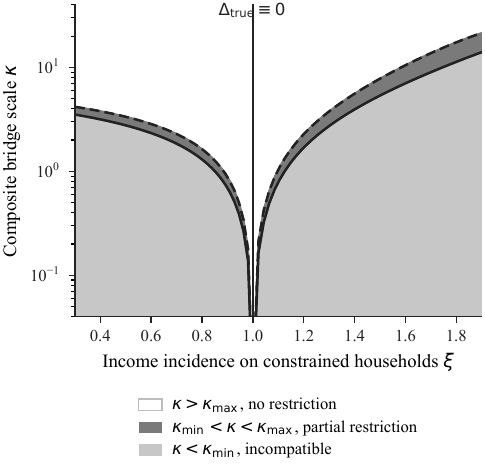}
    \caption{Regions of the composite scale}
    \label{fig:informative-regions}
  \end{subfigure}
  \caption{The spending contrast and the assignment}
  \label{fig:informative}
  \begin{minipage}{\textwidth}
  \vspace{0.5em}
  \footnotesize
  \emph{Notes.} Every parameter other than $\xi$ is held at its value in Table~\ref{tab:reference}.
  Panel (a) plots \eqref{eq:deltatrue} with $\dot{z} = 0$ at five assignments, indexed by position in
  that economy's own feasible interval, and every one crosses zero at $\xi = 1$. Panel (b) plots the
  two thresholds in the composite scale $\kappa$ that \eqref{eq:mdata} implies under perfect
  classification, on a logarithmic axis. Both fall to zero as $\xi$ approaches one and leave the
  plotted range there.
  \end{minipage}
\end{figure}

Differentiating $h = \lambar / W$ with $W = \lamout + \lambar + \theta Y(\xi - 1)$ gives
$\dot{h} = h^{2}\theta(1-\xi)\dot{Y}/\lambar$, and substituting into \eqref{eq:deltatrue} with
$\dot{z} = 0$ factors the contrast exactly,
\begin{equation}
  \Delta_{\mathrm{true}}
  \;=\; \left(1 - \xi\right)\dot{Y}
  \left\{\, \frac{h^{2}\theta}{\lambar}
  \left(\xi Y + \sigma r - \mu\psi Y\right) - 1 \,\right\} .
  \label{eq:signfactor}
\end{equation}
The reversal at $\xi = 1$ is an identity, since the first factor vanishes there and so does
$\dot{h}$. Which side is positive depends on the sign of $\dot{Y}$ and on whether the brace crosses
zero, and both are properties of the economy. In the economies swept below the brace stays in
$[-1.004, -0.974]$ and $\dot{Y}$ is negative throughout, so the contrast is positive below
proportional incidence and negative above (Figure~\ref{fig:informative}a), while an economy with a
large enough aggregate response puts the brace above zero and reverses the pattern. The economy in
which the frozen and equilibrium-consistent calculations agree is therefore also the economy in which
the spending contrast is orthogonal to the assignment, and a survey measuring that contrast without
error would still learn nothing there. I therefore use the reference economy as an analytical
benchmark and run the quantitative exercise as a sensitivity in the income incidence, over the grid
of Table~\ref{tab:xi}, along which the marginals-only width runs from $\XiaPct$ percent at
$\xi = \XiaVal$ to $\XiePct$ percent at $\xi = \XieVal$.

At each incidence the observable bound leaves admissible the assignments
\begin{equation}
  \Mfeas^{\mathrm{data}}(\kappa)
  \;=\;
  \left\{\, m \in \Mfeas \;:\;
  \left|\Delta_{\mathrm{true}}(m)\right|
  \;\le\;
  \frac{\kappa\,\gamma\,d_{\mathrm{obs}}}{h(m)\left(1 - e_{0} - e_{1}\right)} \,\right\} .
  \label{eq:mdata}
\end{equation}
Writing $\kappa_{\min}$ and $\kappa_{\max}$ for the smallest and largest value the ratio on the right
must take to admit an assignment, three regimes follow. Below $\kappa_{\min}$ no assignment survives,
so the model, the bridges and the data are jointly incompatible, and since in each economy used here
the theoretical identified set is non-empty, the empty set comes from the data and the bridges.
Between the two thresholds the bound excludes some assignments and leaves the rest, and above
$\kappa_{\max}$ nothing is excluded and the marginals are all that bind
(Figure~\ref{fig:informative}b).

Without independent information on $\kappa$ the data cannot say which of the three regimes the
economy is in, and since the level of $\kappa$ also carries a change of units, only the ratio of the
two thresholds is interpretable. That ratio is the factor in the unidentified scale over which the
survey discriminates at all, and it is narrow. Under perfect classification it is
$\RankXiaZeroRatio$ at $\xi = \XiaVal$, $\RankXibZeroRatio$ at $\xi = \XibVal$, $\RankXidZeroRatio$
at $\xi = \XidVal$ and $\RankXieZeroRatio$ at $\xi = \XieVal$. The window is wider above
proportional incidence than below it, and below the benchmark it narrows as incidence falls, so it
does not order by distance from the benchmark. Misclassification moves both thresholds by nearly the
same factor and leaves the ratio almost unchanged, at $\RankXidTwoRatio$ and $\RankXidFourRatio$ for
$\xi = \XidVal$ when the two rates sum to one fifth and two fifths. The thresholds are proportional to
$1/d_{\mathrm{obs}}$, so under the one-share bound the window is $[\TimXiaKminCom, \TimXiaKmaxCom]$
at $\xi = \XiaVal$ and $[\TimXieKminCom, \TimXieKmaxCom]$ at $\xi = \XieVal$, and evaluated at the
block-wise sensitivity value both thresholds fall by the factor $\TimKappaFactor$, to
$[\TimXiaKminRev, \TimXiaKmaxRev]$ and $[\TimXieKminRev, \TimXieKmaxRev]$, levels that carry no
coverage guarantee. Appendix~\ref{app:additional} shows how fast the width falls across the window,
and Table~\ref{tab:window} there reports which combinations of incidence, position in the window and
classification error produce a substantial reduction.

The quantity $d_{\mathrm{obs}}$ is the upper end of a ninety-five percent confidence set for the
observable contrast, and $\Mfeas^{\mathrm{data}}(\kappa)$ is built from it, while
Proposition~\ref{prop:delta-band} is stated for a known bound. The set the data leave admissible
therefore covers the identified set for the aggregate with asymptotic probability at least
ninety-five percent, with no adjustment for the intersection and conditional on the bridges holding
exactly \citep{imbens2004, cct2007}, and it is a confidence set and not itself an identified set. The marginals-only widths are
of the other kind, computed from assumed primitives with no sampling content.

\subsection{What would identify the statistic}
\label{sub:cfm}
\label{sec:evidence}

The survey does not identify the statistic, and precision is not what stands in the way.
Theorem~\ref{thm:groups-useless} and Theorem~\ref{thm:groups-reveal} are the two poles. A
classification unrelated to the economic state leaves the identified set where the marginals put it
at any sample size, while one whose groups lie inside the states delivers the statistic from group
shares and group averages with no distributional object and no panel. Between them is everything
Theorem~\ref{thm:moments} covers, where a restriction tying the groups to the states shrinks the
identified set without closing it, and the survey's classification is of that intermediate kind,
tied to the state without lying inside it. The binding constraint is therefore one of measurement. A
register recording liquid balances and income at the household level can implement the split
between constrained and unconstrained households directly, and a repeated cross-section carrying the
same information suffices.

The requirement has been met on other data. \citet{ekici2026} study how household expectations
respond to financial-crisis events in the Consumer Finance Monthly survey, a monthly repeated
cross-section of United States households. Households are classified as poor hand to mouth, wealthy
hand to mouth or unconstrained by the \citet{kaplan2014} conditions, which gives the group shares,
and their estimating equation gives a group-specific coefficient on exposure to a dated shock. The
exercise is a conditional implementation of Theorem~\ref{thm:groups-reveal} and not a direct
observation of its statistic, because three mappings stand between their estimates and the
statistic. Exposure is an indicator that a retained event fell on the interview day or one of the two
before it, so the coefficients are responses if the timing of an interview relative to those events
is unrelated to whatever else moves expectations, within the controls and the liquidity groups. A
balance-sheet classification is not by construction the model's behavioural state, which is defined
by consumption tracking current resources. And a response of inflation forecasts to financial news
is the consumption loading only if one scalar governs both decisions, which is the rank-one
restriction of Section~\ref{sec:assignment} applied across decisions. Appendix~\ref{app:news} states
the three, together with the estimating equation, the exposure construction, the sign convention,
the testing restriction and the six published specifications.

Under those mappings the exercise runs the construction end to end on real data, from an observable
classification through group shares and group averages to an assignment statistic. The primary
specification does not reject the hypothesis that mean responsiveness is the same across liquidity
states, while multiple imputation over the full sample rejects it, and the non-rejection rests on
configurations that give one liquidity group negative responsiveness. Requiring the group responses
to be non-negative, the primary specification rejects at $p = \ConTzeroPthree$ under a critical value
valid whichever constraint binds, and the sorting ratios acquire confidence sets just below their
independence values. The restriction reaches the regression only through the mapping from forecast
coefficients to responsiveness, so the rejection, and the assignment measure it supports, are
conditional on that mapping and on the classification, and weighting and multiple imputation move
the conclusion as Appendix~\ref{app:news} reports.

\section{Conclusion}
\label{sec:conclusion}

Two economies can agree on every distribution a survey reports and still respond differently to the same policy, because the response depends on which households hold which expectations mechanism. This paper shows how to construct the counterfactual in that situation. Under a scalar responsiveness channel the assignment reaches the equilibrium through one statistic, which rearrangement bounds sharply. Because those bounds are evaluated at the composition each candidate assignment induces, the admissible assignments form a fixed point, and its image is the identified set for the aggregate response. In the reference economy that set spans a quarter of its midpoint, and it remains wide when no household type is allowed to become constrained at more than twice the average rate, so the ambiguity does not rest on extreme transition profiles.

The equilibrium restrictions matter for which assignments are admissible. When household composition responds to the assignment, bounds computed at a frozen composition misstate the set in a direction that depends on where composition is frozen, while the fixed point gives it exactly. The counterfactuals studied here hold a sorting rule fixed along the policy experiment, such as the share of the responsive type that is constrained, and that rule is part of the definition of the counterfactual, since the joint law of state and responsiveness necessarily changes when composition does.

The data that make the set smaller are the ones that identify the assignment relevant for decisions, and not necessarily the marginal distribution of beliefs. Group averages of responsiveness by income or liquidity say nothing about the assignment at any sample size unless the groups are tied to the economic state, while a classification that refines the state identifies the statistic from a repeated cross-section. In euro area survey data a precise spending contrast restricts the assignment only within a narrow range of an unidentified scale, and in a United States survey with a balance-sheet classification the same construction delivers an assignment statistic under explicit mappings. Measuring how prevalent each expectations mechanism is will therefore not close the counterfactual set, while measuring which households hold each mechanism can.

\clearpage
\bibliography{refs}

\begin{thebibliography}{}

\bibitem[Altavilla et~al., 2019]{altavilla2019}
Altavilla, C., Brugnolini, L., G{\"u}rkaynak, R.~S., Motto, R., and Ragusa, G.
  (2019).
\newblock Measuring euro area monetary policy.
\newblock {\em Journal of Monetary Economics}, 108:162--179.

\bibitem[Auclert, 2019]{auclert2019}
Auclert, A. (2019).
\newblock Monetary policy and the redistribution channel.
\newblock {\em American Economic Review}, 109(6):2333--2367.

\bibitem[Bigio et~al., 2025]{bigio2025}
Bigio, S., Silva, D., and Zilberman, E. (2025).
\newblock Heterogeneous beliefs, asset prices, and business cycles.
\newblock {\em NBER Working Paper 33672}.

\bibitem[Bilbiie et~al., 2025]{hanksson2025}
Bilbiie, F.~O., Galaasen, S.~M., G{\"u}rkaynak, R.~S., M{\ae}hlum, M., and
  Molnar, K. (2025).
\newblock {HANKSSON}.
\newblock Discussion Paper 20090, Centre for Economic Policy Research.

\bibitem[Broer et~al., 2026]{broer2026}
Broer, T., Kohlhas, A.~N., Mitman, K., and Schlafmann, K. (2026).
\newblock Expectation and wealth heterogeneity in the macroeconomy.
\newblock {\em Journal of Political Economy}.
\newblock Forthcoming; CEPR Discussion Paper 15934.

\bibitem[Cambanis et~al., 1976]{cambanis1976}
Cambanis, S., Simons, G., and Stout, W. (1976).
\newblock {I}nequalities for {$Ek(X,Y)$} when the marginals are fixed.
\newblock {\em Zeitschrift f{\"u}r Wahrscheinlichkeitstheorie und verwandte
  Gebiete}, 36(4):285--294.

\bibitem[Cameron et~al., 2011]{cgm2011}
Cameron, A.~C., Gelbach, J.~B., and Miller, D.~L. (2011).
\newblock Robust inference with multiway clustering.
\newblock {\em Journal of Business and Economic Statistics}, 29(2):238--249.

\bibitem[Chernozhukov et~al., 2007]{cct2007}
Chernozhukov, V., Hong, H., and Tamer, E. (2007).
\newblock Estimation and confidence regions for parameter sets in econometric
  models.
\newblock {\em Econometrica}, 75(5):1243--1284.

\bibitem[Coibion and Gorodnichenko, 2015]{coibion2015}
Coibion, O. and Gorodnichenko, Y. (2015).
\newblock Information rigidity and the expectations formation process: A simple
  framework and new facts.
\newblock {\em American Economic Review}, 105(8):2644--2678.

\bibitem[Datta and Sethi, 2023]{dattasethi2023}
Datta, B. and Sethi, R. (2023).
\newblock The dynamics of leverage and the belief distribution of wealth.
\newblock {\em arXiv:2304.03436}.

\bibitem[Davezies et~al., 2025]{ddg2026}
Davezies, L., D'Haultf{\oe}uille, X., and Guyonvarch, Y. (2025).
\newblock Analytic inference with two-way clustering.
\newblock Technical Report 2506.20749, arXiv.
\newblock First posted 25 June 2025, revised February 2026.

\bibitem[Ekici et~al., 2026]{ekici2026}
Ekici, T., Geiger, M., and Zachariadis, M. (2026).
\newblock Understanding expectations formation for hand-to-mouth households:
  Lessons from the financial crisis.
\newblock {\em Scandinavian Journal of Economics}.
\newblock doi:10.1111/sjoe.70020.

\bibitem[Franguridi and Liu, 2025]{franguridiliu2026}
Franguridi, G. and Liu, L. (2025).
\newblock Inference in partially identified moment models via regularized
  optimal transport.
\newblock Technical Report 2512.18084, arXiv.
\newblock First posted 19 December 2025, revised 8 June 2026.

\bibitem[Fr{\'e}chet, 1951]{frechet1951}
Fr{\'e}chet, M. (1951).
\newblock Sur les tableaux de corr{\'e}lation dont les marges sont donn{\'e}es.
\newblock {\em Annales de l'Universit{\'e} de Lyon, Section A}, 14:53--77.

\bibitem[Gabaix, 2020]{gabaix2020}
Gabaix, X. (2020).
\newblock A behavioral new keynesian model.
\newblock {\em American Economic Review}, 110(8):2271--2327.

\bibitem[Guerreiro, 2023]{guerreiro2023}
Guerreiro, J. (2023).
\newblock {Belief Disagreement and Business Cycles}.
\newblock Working paper, Northwestern University.

\bibitem[Hoeffding, 1940]{hoeffding1940}
Hoeffding, W. (1940).
\newblock {Ma{\ss}stabinvariante Korrelationstheorie}.
\newblock {\em Schriften des Mathematischen Instituts und des Instituts f{\"u}r
  Angewandte Mathematik der Universit{\"a}t Berlin}, 5:179--233.

\bibitem[Imbens and Manski, 2004]{imbens2004}
Imbens, G.~W. and Manski, C.~F. (2004).
\newblock Confidence intervals for partially identified parameters.
\newblock {\em Econometrica}, 72(6):1845--1857.

\bibitem[Kaplan et~al., 2014]{kaplan2014}
Kaplan, G., Violante, G.~L., and Weidner, J. (2014).
\newblock The wealthy hand-to-mouth.
\newblock {\em Brookings Papers on Economic Activity}, 45(1):77--153.

\bibitem[Liu et~al., 2026]{lpt2026}
Liu, L., Plagborg-M{\o}ller, M., and Tan, N. M.~P. (2026).
\newblock Limited-information estimation of heterogeneous agent models.
\newblock Technical Report 2608.13953, arXiv.

\bibitem[Luetticke et~al., 2026]{lrww2026}
Luetticke, R., Roth, C., Wiederholt, M., and Wohlfart, J. (2026).
\newblock Macro theory with measured expectations.
\newblock Discussion Paper 21554, Centre for Economic Policy Research.

\bibitem[Luo et~al., 2026]{luo2026}
Luo, S., Tsang, K.~P., and Yang, Z. (2026).
\newblock Partial identification of spatial production networks.
\newblock {\em arXiv:2606.17079}.

\bibitem[Macaulay, 2026]{macaulay2026}
Macaulay, A. (2026).
\newblock The causal effects of heterogeneous expectation formation in general
  equilibrium.
\newblock Working paper, University of Surrey.

\bibitem[Macaulay and Moberly, 2026]{macaulaymoberly2026}
Macaulay, A. and Moberly, J. (2026).
\newblock Heterogeneity in imperfect inflation expectations: Theory and
  evidence from a novel survey.
\newblock {\em Journal of Money, Credit and Banking}, 58(4):969--994.

\bibitem[Manski, 2003]{manski2003}
Manski, C.~F. (2003).
\newblock {\em Partial Identification of Probability Distributions}.
\newblock Springer, New York.

\bibitem[Meinshausen et~al., 2009]{mmb2009}
Meinshausen, N., Meier, L., and B{\"u}hlmann, P. (2009).
\newblock p-values for high-dimensional regression.
\newblock {\em Journal of the American Statistical Association},
  104(488):1671--1681.

\bibitem[Owen, 2007]{owen2007}
Owen, A.~B. (2007).
\newblock The pigeonhole bootstrap.
\newblock {\em Annals of Applied Statistics}, 1(2):386--411.

\bibitem[Patterson, 2023]{patterson2023}
Patterson, C. (2023).
\newblock The matching multiplier and the amplification of recessions.
\newblock {\em American Economic Review}, 113(4):982--1012.

\bibitem[Pf{\"a}uti and Seyrich, 2026]{pfaeuti2026}
Pf{\"a}uti, O. and Seyrich, F. (2026).
\newblock A behavioral heterogeneous agent new keynesian model.
\newblock {\em Working paper}.

\end{thebibliography}

\clearpage
\appendix
\renewcommand{\thesection}{\Alph{section}}
\counterwithin{equation}{section}
\counterwithin{figure}{section}
\counterwithin{table}{section}
\renewcommand{\theequation}{\thesection\arabic{equation}}
\renewcommand{\thefigure}{\thesection\arabic{figure}}
\renewcommand{\thetable}{\thesection\arabic{table}}
\section{Derivations}
\label{app:proofs}

The statements in the main text carry their proofs. This appendix collects the derivations that
are compressed there, in the order they are used.

The partial derivatives of the equilibrium system come first. With $G$ and $H$ as in
\eqref{eq:G} and \eqref{eq:H} and the hazard as in \eqref{eq:hazard}, write $\lambda_{\mathrm{in}} = \lambar - \theta a$ with
$a = Y + \sigma r - \psi Y \Mstat/(1-h)$. Then
\begin{align}
  \mathcal{G}_{Y} &= h\xi + \psi \Mstat, &
  \mathcal{G}_{h} &= \xi Y + \sigma r, &
  \mathcal{G}_{M} &= \psi Y,
  \label{eq:A-Gpartials}\\[2pt]
  \mathcal{H}_{Y} &= -(1-h)\,\theta\left(1 - \frac{\psi \Mstat}{1-h}\right), &
  \mathcal{H}_{h} &= 1 - \lambda_{\mathrm{in}} - \lamout + \frac{\theta\,\psi\,Y\,\Mstat}{1-h}, &
  \mathcal{H}_{M} &= \theta\,\psi\,Y .
  \label{eq:A-Hpartials}
\end{align}
The expression for $\mathcal{H}_{h}$ uses
$\partial a/\partial h = -\psi Y \Mstat/(1-h)^{2}$, so that
$(1-h)\,\partial \lambda_{\mathrm{in}}/\partial h = \theta \psi Y \Mstat/(1-h)$.

Three of these deserve a word. $\mathcal{G}_{M} = \psi Y$ is the direct demand channel: responsiveness
located among the unconstrained raises their consumption in proportion to the aggregate.
$\mathcal{H}_{M} = \theta \psi Y$ is the composition channel: the same consumption is saving foregone, so
the inflow hazard rises. Both are strictly signed only when $\theta > 0$, $\psi > 0$ and
$Y \neq 0$, and all three conditions are carried explicitly wherever a strict sign is claimed.

The factorization in Corollary~\ref{cor:N-factor} follows from a cancellation between the two
summands of the numerator. From \eqref{eq:A-Gpartials} and \eqref{eq:A-Hpartials},
\begin{align*}
  N &= \mathcal{G}_{M}(1 - \mathcal{H}_{h}) + \mathcal{G}_{h} \mathcal{H}_{M}
     = \psi Y \left(\lambda_{\mathrm{in}} + \lamout
       - \frac{\theta \psi Y \Mstat}{1-h}\right)
       + (\xi Y + \sigma r)\,\theta \psi Y \\
    &= \psi Y \left[\lambda_{\mathrm{in}} + \lamout
       - \frac{\theta \psi Y \Mstat}{1-h}
       + \theta\left(\xi Y + \sigma r\right)\right].
\end{align*}
Substituting $\lambda_{\mathrm{in}} = \lambar - \theta\left(Y + \sigma r
- \psi Y \Mstat/(1-h)\right)$, the two terms in $\theta \psi Y \Mstat/(1-h)$ cancel and so do
the two in $\theta \sigma r$, leaving
\begin{equation*}
  N \;=\; \psi Y \left[\lambar + \lamout - \theta Y + \theta \xi Y\right]
     \;=\; \psi Y \left[\lamout + \lambar - \theta Y (1-\xi)\right]
     \;=\; \psi\,Y\,W .
\end{equation*}
Theorem~\ref{thm:feasibility} then replaces $W$ by $\lambar / h$. Note that the cancellation
occurs before the feasibility identity is used, so the factorization $N = \psi Y W$ is an
algebraic fact about the partial derivatives, while $W = \lambar/h$ is the equilibrium content.

The system \eqref{eq:system} is bilinear and cannot be solved by treating it
as linear in $(Y,h)$. The term
$h \xi Y$ in $G$ and the term $h\,\lambda_{\mathrm{in}}$ in $H$ are both products of the two
unknowns, which is why the reduction in Proposition~\ref{prop:existence} produces a quadratic, not a linear equation. Eliminating the constrained share through the feasibility identity, without eliminating the aggregate, makes that reduction a quadratic in $Y$ with
coefficients explicit in the primitives. Among its at most two roots, interiority of the
constrained share is generally not enough to select one, and the determinant requirement does. At $\xi = 1$ the quadratic term disappears and the constrained share is pinned at
\eqref{eq:h-pinned}, so the question does not arise.

The two-type case reduces to a single free parameter. With $\Frho$ carrying mass $q$ at $\rho = 1$ and mass $1-q$ at $\rho = \mu$, an assignment is
described by the four cell masses of a two-by-two table, and the marginals leave one degree of
freedom. Taking $z = \Prob(s = C, \rho = 1)$ as that degree of freedom, the four cells are
$z$, $q - z$, $h - z$ and $1 - h - q + z$, so
\begin{equation}
  \Mstat \;=\; 1 \cdot (q-z) \;+\; \mu \cdot (1 - h - q + z),
  \label{eq:A-binary}
\end{equation}
which is \eqref{eq:binary-M}. Non-negativity of the four cells is
\begin{equation}
  \max\{0,\; h + q - 1\} \;\le\; z \;\le\; \min\{h,\, q\},
  \label{eq:frechet-binary}
\end{equation}
the Fr\'echet--Hoeffding interval for the table,
and once $h$ responds to the assignment the bounds are evaluated at $h(z)$, not at a fixed value. The feasible set for $z$ is therefore the continuous image of $\Mfeas$ under the inverse of
\eqref{eq:A-binary}, which is how connectedness transfers from
Theorem~\ref{thm:connected} to the two-type economy.

\section{Assignment feasibility}
\label{app:feasibility}

This appendix supports two claims made in the general-equilibrium analysis. The first is that a
condition placed on the two summands of $N$ separately is neither sufficient nor necessary for
the endpoint characterization. The second is that the set of admissible assignments is an
equilibrium object once the constrained share responds, so that a Fr\'echet interval computed
at a frozen value of that share is the wrong object.

Take the first. Proposition~\ref{prop:endogenous} requires the sign of $N$ to be constant on the feasible set.
A more intuitive requirement would be that the direct assignment channel and the distributional
channel reinforce one another at every assignment, that is, that $G_z(1-H_h)$ and $G_h H_z$
agree in sign pointwise. That requirement is neither sufficient nor necessary, and both
failures occur.

Agreement at each assignment does not prevent both summands from migrating together across
assignments, so the pointwise requirement is not sufficient. If both are positive at one end of
the feasible
set and both are negative at the other, the pointwise requirement holds everywhere and $N$
still changes sign. It fails to be necessary because $N$ can hold its sign while the summands
disagree throughout, which happens whenever one summand dominates the other uniformly.

Consider a class of economies in which the assignment
enters the derivatives as well as the levels,
\begin{align}
  \mathcal{G}(Y,h,z) &= g_0 + g_Y Y + c_1 h + c_2 h^2 + \left(e_0 + e_1 Y + e_2 h\right) z,
  \nonumber\\
  \mathcal{H}(Y,h,z) &= h_0 + d_1 Y + d_2 Y^2 + h_h h + \left(f_0 + f_1 Y + f_2 h\right) z,
  \label{eq:B-class}
\end{align}
so that $G_z = e_0 + e_1 Y + e_2 h$ and $H_z = f_0 + f_1 Y + f_2 h$ both vary with the
equilibrium. A class in which $G_z$, $H_z$ and $H_h$ are constants cannot exhibit the failure
at all, since $G_z(1-H_h)$ is then a constant whose sign cannot vary with the assignment.

Table~\ref{tab:cross} cross-tabulates the two candidate conditions against the claim over
$\LSevenTotal$ economies in this class with a unique stable equilibrium on the whole
assignment path.

\begin{table}[H]
\centering
\caption{The pointwise condition against constancy of $N$}
\label{tab:cross}
\small
\begin{tabular}{@{}llrr@{}}
\toprule
Summands agree pointwise & Sign of $N$ constant & Economies & Endpoint failures \\
\midrule
yes & yes & \LSevenTTn  & \LSevenTTfail \\
yes & no  & \LSevenTFn  & \LSevenTFfail\ \,(\LSevenTFfailPc\ percent) \\
no  & yes & \LSevenFTn  & \LSevenFTfail \\
no  & no  & \LSevenFFn  & \LSevenFFfail\ \,(\LSevenFFfailPc\ percent) \\
\bottomrule
\end{tabular}

\vspace{0.4em}
\begin{minipage}{0.9\textwidth}
\footnotesize
\emph{Notes.} Economies drawn from \eqref{eq:B-class}. An economy is counted only if a
unique stable equilibrium exists at every assignment on the path. An endpoint failure is a
path on which the aggregate leaves the interval spanned by its two endpoint values.
\end{minipage}
\end{table}

The second row is the case that matters. The pointwise requirement holds at every assignment
on the path, and the extremal assignments nonetheless fail to bound the identified set in
$\LSevenTFfailPc$ percent of those economies. In the most extreme such economy the numerator
moves from $\CexNlo$ at one end of the feasible set to $\CexNhi$ at the other, and the two
endpoint values of the aggregate miss the identified set by $\CexMiss$ on an interior range of
$\CexRange$, so the reported set would understate the true one by most of its width. The third
row shows the other side: $\LSevenFTn$ economies violate the pointwise requirement, keep the
sign of $N$, and bound correctly.

Now the second. With $h$ fixed, the admissible assignments are the interval \eqref{eq:frechet-binary}. Once $h$
responds, that interval cannot be formed, and the correct object is $\Zfeas$ as defined in
\eqref{eq:Zfeas}. The two differ in both directions.

Locating the endpoints of $\Zfeas$ requires solving the two restrictions jointly with the
equilibrium, since each is a comparison between the assignment and a constrained share that
depends on it. Over $\LSixfEcon$ economies drawn widely, $\Zfeas$ extends below the lower
endpoint of the frozen construction in $\LSixfBelowPc$ percent of cases and above its upper
endpoint in $\LSixfAbovePc$ percent, so the two objects differ in $\LSixfMovedPc$ percent of
economies. In the worst case encountered, the frozen construction overstates the width of the
identified set by $\LSixfWorstPc$ percent by admitting assignments that no equilibrium
supports. The reverse error, excluding assignments that are feasible under their own $h(z)$,
is the more common one.

An economy that differs from the reference one only in $\xi$ shows the second error.
With every other reference parameter held fixed and $\xi = \IllusXi$, which is enough
for the constrained share to vary over $[\IllusHlo, \IllusHhi]$ across the feasible set. The
true upper endpoint is $\IllusZhi$ and the frozen construction returns $\IllusFrozenZhi$,
so assignments that an equilibrium supports are discarded, and they are discarded at the
extreme of the set, which is exactly where the sharp bounds are attained. Moving $\xi$ to the
other side of one reverses the direction, since at $\xi = \XiLowExample$ the true endpoint is
$\XiLowZhi$ against a frozen construction of $\XiLowFrozenZhi$, so the naive object is too
large instead of too small.

Sharpness over the corrected object holds. Taking the two extreme elements of $\Zfeas$ and
evaluating the aggregate there bounds the aggregate over the whole of $\Zfeas$ in
$\LSixfSharpN$ of $\LSixfSharpN$ economies, with $\LSixfSharpFail$ failures. 

Theorem~\ref{thm:connected} reduces the bounds to two global extremes. Writing $\varphi(z) = h(z) - z$, the restriction $z \ge h(z) + q - 1$ is
$\varphi(z) \le 1-q$, so
\begin{equation}
  \Zfeas \;=\; \varphi^{-1}\!\left([\,0,\, 1-q\,]\right) \cap [\,0,\, q\,],
  \label{eq:B-preimage}
\end{equation}
and $\Zfeas$ is an interval whenever $\varphi$ is monotone. Since
$\varphi'(z) = dh/dz - 1$, a sufficient condition is that the constrained share respond less
than one for one to the assignment.

That route does not close. Over $\ConnPoints$ admissible points, $dh/dz \ge 1$ at $\ConnViol$
of them, or $\ConnViolPc$ percent, with a maximum of $\ConnMaxDh$. Checking $\varphi$ directly,
it is monotone in $\ConnMono$ of $\ConnEcon$ economies, or $\ConnMonoPc$ percent. In the worst
non-monotone economy $\varphi$ ranges over $[\ConnPhiLo, \ConnPhiHi]$ while $1-q =
\ConnOneMinusQ$, so the binding restriction sits where $\varphi$ turns, which is the
configuration that could disconnect the set. It did not disconnect: $\Zfeas$ was an interval in
$\ConnIntervalN$ of the $\ConnIntervalN$ economies whose feasible set meets the grid in at least
three points, which is the least that distinguishes an interval from a gap. In the rest of the
$\ConnEcon$ the feasible set is too small on the grid for the question to arise, and every
non-monotone economy is among those tested. 

\subsection*{What freezing composition costs}

Definition~\ref{def:Mfeas} is a fixed point because the rearrangement bounds are evaluated at the
composition the assignment itself induces. Section~\ref{sec:ge} states that freezing composition is neither an inner nor an outer rule.
This proves it for the two-type economy.

\begin{proposition}[What a feasible frozen composition delivers]
\label{prop:frozen}
Let $\Frho$ place mass $q$ at $\rho = 1$ and mass $1-q$ at $\rho = \mu$ with $\mu \in [0,1)$.
Suppose that at every composition arising on $\Mfeas$ one has $h + q < 1$ and $h < q$, that
$\Mfeas = [m_{-}, m_{+}]$ is a compact interval, and that both endpoints are set by the rearrangement bounds, not by the boundary of $I$. Write $A = q + \mu(1-q)$ and
$\Mfrozen(\bar{h}) = [\Mlo(\bar{h}), \Mhi(\bar{h})]$ for the interval a frozen composition
$\bar{h}$ delivers. Then
\begin{enumerate}
\item[(i)] $\Mlo(h) = A - h$ and $\Mhi(h) = A - \mu h$, so
  $m_{-} = A - h(m_{-})$, $m_{+} = A - \mu h(m_{+})$ and
  $\Mfrozen(\bar{h}) = [A - \bar{h},\; A - \mu\bar{h}]$;
\item[(ii)] for $\mu \in (0,1)$, $\Mfeas \subseteq \Mfrozen(\bar{h})$ if and only if
  $h(m_{-}) \le \bar{h} \le h(m_{+})$, and $\Mfrozen(\bar{h}) \subseteq \Mfeas$ if and
  only if $h(m_{+}) \le \bar{h} \le h(m_{-})$. At $\mu = 0$ the upper bound is $A$ whatever
  the composition, so $m_{+} = A$ and the two conditions lose their second half, the first
  inclusion holding if and only if $\bar{h} \ge h(m_{-})$ and the second if and only if
  $\bar{h} \le h(m_{-})$;
\item[(iii)] consequently, for every \emph{feasible} anchor $\bar{h} = h(m)$ with $m \in \Mfeas$,
  \begin{equation*}
    \begin{aligned}
      h_{M} > 0 \;&\Longrightarrow\; \Mfeas \subseteq \Mfrozen(\bar{h}), \\
      h_{M} < 0 \;&\Longrightarrow\; \Mfrozen(\bar{h}) \subseteq \Mfeas, \\
      h_{M} = 0 \;&\Longrightarrow\; \Mfrozen(\bar{h}) = \Mfeas .
    \end{aligned}
  \end{equation*}
\end{enumerate}
\end{proposition}

\begin{proof}
In the stated regime the rearrangement constraint is $z \in [0, h]$, and
$M(z; h) = (q - z) + \mu(1 - h - q + z) = A - \mu h - (1-\mu)z$ is strictly decreasing in $z$
because $\mu < 1$. Hence $\Mhi(h) = M(0; h) = A - \mu h$ and $\Mlo(h) = M(h; h) = A - h$, which
gives $\Mfrozen(\bar{h})$. Both endpoints of $\Mfeas$ being set by those bounds, they satisfy
$m_{-} = \Mlo(h(m_{-}))$ and $m_{+} = \Mhi(h(m_{+}))$, which completes (i). For (ii), $\Mfeas \subseteq \Mfrozen(\bar{h})$ holds exactly when $A - \bar{h} \le
A - h(m_{-})$ and $A - \mu\bar{h} \ge A - \mu h(m_{+})$. The first is $\bar{h} \ge
h(m_{-})$. The second is $\bar{h} \le h(m_{+})$ when $\mu > 0$ and is $A \ge A$ when
$\mu = 0$, which restricts nothing. The reverse inclusion reverses both. This is where $\mu$
may not be divided out. For (iii), $h_{M}$ keeps its sign along the branch by Theorem~\ref{thm:main}, so $h$ is
monotone on $\Mfeas$ and a feasible anchor satisfies $h(m_{-}) \le h(m) \le h(m_{+})$ when
$h_{M} > 0$ and the reverse when $h_{M} < 0$, which (ii) asks for in each case. At
$\mu = 0$ only the condition on $h(m_{-})$ remains and a feasible anchor satisfies it in the
same way, so (iii) holds on the whole of $\mu \in [0,1)$.
\end{proof}

The proposition covers anchors inside the range of compositions the feasible set generates.
Table~\ref{tab:xi} in Appendix~\ref{app:additional} freezes at the composition prevailing at one
assignment. It is not a statement about widths. Since
$\lvert \Mfrozen(\bar{h})\rvert = \bar{h}(1-\mu)$ and
$\lvert \Mfeas \rvert = h(m_{-}) - \mu\,h(m_{+})$,
\begin{equation}
  \lvert \Mfeas \rvert - \lvert \Mfrozen(\bar{h}) \rvert
  \;=\; \left[h(m_{-}) - \bar{h}\right] \;+\; \mu\left[\bar{h} - h(m_{+})\right],
  \label{eq:widthgap}
\end{equation}
whose sign depends on where $\bar{h}$ sits, not on the sign of $h_{M}$: freezing at the
composition of either endpoint reverses the comparison against freezing at the no-feedback value,
at the same $h_{M}$. Which interval is wider is therefore not a question about the response, and
inclusion is.

Both statements carry to the identified set for the aggregate. Inclusion is preserved by any map applied to both sides, and the map applied is the
same one. Monotonicity, which \eqref{eq:main-log} supplies, is what makes the endpoints of the
image the images of the endpoints.

Appendix~\ref{app:additional} varies $\xi$ with every other primitive fixed and reports the frozen
endpoint next to the correct one. The two endpoints nowhere differ by more than $\XiEndGap$, and
the widths of the identified set they deliver by more than $\XiWidthGap$ percentage points, both
gaps widest in the row with the strongest incidence, because at these transition rates the
aggregate moves the constrained share very little.

What is not in Appendix~\ref{app:additional} is how far the response has to go before the
difference stops being small. Raising it while holding $\xi$ fixed, the frozen calculation
overstates the width by five percent of it once $|h_{M}|$ reaches somewhere between
$\CompHmFiveLo$ and $\CompHmFiveHi$, and by twenty-five percent once it reaches between
$\CompHmTFLo$ and $\CompHmTFHi$. These are ranges because $|h_{M}|$ orders the effect at a given $\xi$ and is not a sufficient
statistic for it across $\xi$.

Across the \CompNswept{} economies visited in this exercise the fixed-point feasible set was
connected in every one, with \CompNholes{} exceptions, so the hypothesis of
Theorem~\ref{thm:connected} is undemanding in this family.

\subsection*{Existence and selection}

Proposition~\ref{prop:existence} narrows the equilibrium set without delivering
Assumption~\ref{ass:regular}, and two things can go wrong. A real root can fail admissibility. At
$\xi = 1/2$, $\psi = 1$, $\Mstat = 1/2$, $\lambar = \lamout = 1/10$, $\theta = 1/10$, $\sigma = 1$
and $r = -1$ the discriminant is zero and the double root is $Y = 2$, at which $W = 1/10$ and
$h = 1$. No household is then unconstrained, so $\Mstat = \E[\rho\,\mathbf{1}\{s=S\}]$ is zero where
the root was solved with $1/2$, and the candidate violates feasibility, because the conditional mean
$\E[\rho \mid S]$ ceases to exist at $h = 1$ while the statistic itself does not. The degenerate
linear case is also reachable. At $\xi = 1$, $\psi = 1$, $\Mstat = 1/2$ and
$\lambar = \lamout = 1/5$ the coefficient of $Y$ vanishes, so with $r = 0$ every admissible $Y$ is an
equilibrium and with $r = -1/10$ none is. Away from those cases the equilibrium set is finite and
the determinant selects within it. Over $\ExistN$ economies drawn widely with $\xi$ away from one and
a real discriminant, the number of roots with an interior constrained share and a positive
determinant was one in $\ExistOne$ cases and two in $\ExistTwo$, and both roots are admissible on the
interiority criterion alone in most of those economies, so the determinant does the selecting. The
quadratic is satisfied at the solved fixed point to $\ExistTol$.

\section{Higher rank}
\label{app:rank}

When the unconstrained decision loads on more than one function of responsiveness, the rank-one
condition of Theorem~\ref{thm:sufficient} fails, and it fails in a graded way.

\begin{remark}[The relevant dimension is a rank]
\label{rem:rank}
If unconstrained consumption takes the finite-rank form
\begin{equation}
  c_{S}(\rho) \;=\; A(Y,r) \;+\; \sum_{j=1}^{J} B_{j}(Y,r)\,T_{j}(\rho) ,
  \label{eq:rankJ}
\end{equation}
the same aggregation step shows that the joint law enters only through the constrained share and
the vector $\left(M_{1}, \dots, M_{J}\right)$ with
$M_{j} = \E\!\left[T_{j}(\rho)\mathbf{1}\{s = S\}\right]$, under the same resource condition, so
that the saving entering the hazard is a function of the aggregate, the constrained share and that
vector. The relevant dimension of what has to be bounded is therefore the rank with which
expectations heterogeneity enters behaviour, and not the dimension of the joint distribution. At
$J = 1$ this is Theorem~\ref{thm:sufficient} and the identified set for the statistic is an interval.
At $J > 1$ the admissible values form a convex body, the image of the coupling set under $J$ linear
functionals, whose dimension is at most $J$ and can be strictly less. Where $\Frho$ has finite
support Proposition~\ref{prop:saturation} gives that dimension exactly, as the rank of the
loading-difference matrix, and the body is an interval whenever that rank is one, which happens for
any collection of loadings that are affine functions of one another on the support. For a general
$\Frho$ the matrix is not defined and the claim is the inequality alone.

That rank is the dimension of the identified set for the vector, and it bounds what the equilibrium
needs without always equalling it, because the coefficients in \eqref{eq:rankJ} can leave a
direction of the vector behaviourally redundant. Two loadings entering through the same coefficient
leave the equilibrium reading their sum and nothing else, at any rank. Writing $\mathcal{B}$ for the
span of $\left(B_{1}, \dots, B_{J}\right)$ over the domain the experiment covers, the equilibrium
requires the dimension of the assignment variation after projection onto $\mathcal{B}$, which equals
the rank when $\mathcal{B}$ annihilates no direction the loading differences span, for which linear
independence of the $B_{j}$ as functions of $(Y, r)$ is sufficient, and is smaller otherwise. The
equilibrium analysis has to be redone in the vector only when that projected dimension exceeds one,
and the last part of this appendix does that.
\end{remark}

How much the reduction achieves is a question about identification alone, and it depends on how
many types the responsiveness distribution has.

\begin{proposition}[Saturation]
\label{prop:saturation}
Let $\Frho$ be supported on $K$ points $\rho_{1},\dots,\rho_{K}$ with masses $f_{i} > 0$, and let
$h \in (0,1)$. The admissible couplings are
$\{(c_{1},\dots,c_{K}) : 0 \le c_{i} \le f_{i},\ \sum_{i} c_{i} = h\}$, where $c_{i}$ is the
constrained mass of type $i$, and they form a polytope of dimension $K-1$. Suppose the assignment
enters through $\left(M_{1},\dots,M_{J}\right)$ as in \eqref{eq:rankJ}. Then the identified set
for that vector has dimension equal to the rank of the $J \times (K-1)$ matrix with entries
$T_{j}(\rho_{i}) - T_{j}(\rho_{K})$, and the couplings consistent with a given value of the vector
form a set of dimension at most $K-1$ less that rank, with equality at every value in the relative
interior of the identified set.
\end{proposition}

\begin{proof}
Taking $c_{i} = h f_{i}$ gives a point with $0 < c_{i} < f_{i}$ for every $i$, so the polytope
has an interior point in the hyperplane $\sum_{i} c_{i} = h$ and its dimension is $K-1$. Each
statistic is affine in $c$, since
$M_{j} = \sum_{i} T_{j}(\rho_{i})f_{i} - \sum_{i} T_{j}(\rho_{i})c_{i}$. Eliminating $c_{K}$
through the adding-up constraint leaves the stated matrix as the linear part of the map. An affine
map whose linear part has rank $k$ carries a polytope of dimension $K-1$ onto a set of dimension $k$,
and its fibres have dimension at most $K-1-k$, with equality above the relative interior of the
image. The inequality can be strict on the boundary. Under $(c_{1},c_{2}) \mapsto c_{1}+c_{2}$ the
square $[0,1]^{2}$ has one-dimensional fibres above the interior of the image and single points
above each of its two endpoints.
\end{proof}

The rank cannot exceed $J$, and it cannot exceed $K-1$, because functions on $K$ points span a space
of dimension $K$ and the constant already occupies one direction in it. No collection of loadings,
however large, pushes the rank past $K-1$, and at that ceiling the vector of statistics determines
the coupling and compresses nothing, being another way of writing the joint law. That ceiling is a
statement about finite support. When $\Frho$ has infinite support the coupling is infinite
dimensional and no finite collection of statistics identifies it generically, although particular
values can still pin it, since for the baseline loading $T(\rho) = \rho$ with $\Frho$ continuous the
rearrangement extremizers are almost surely unique.

\begin{figure}[H]
  \centering
  \begin{subfigure}[t]{0.48\textwidth}
    \centering
    \includegraphics[width=\linewidth]{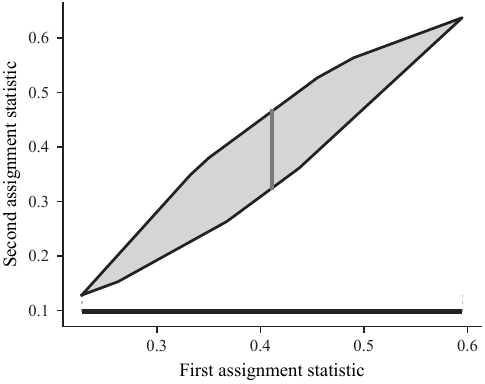}
    \caption{Two loadings instead of one}
  \end{subfigure}
  \hfill
  \begin{subfigure}[t]{0.48\textwidth}
    \centering
    \includegraphics[width=\linewidth]{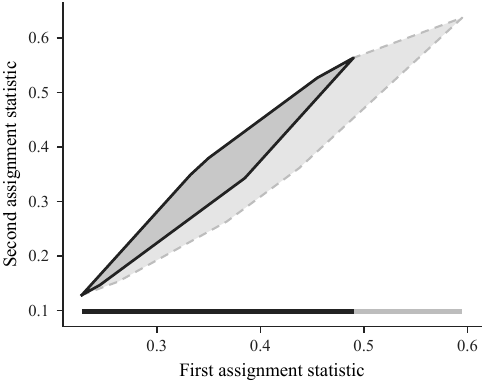}
    \caption{With one further restriction}
  \end{subfigure}
  \caption{Rank of the loading and what the statistics fix}
  \label{fig:rank}
  \begin{minipage}{0.95\textwidth}
  \vspace{0.5em}
  \footnotesize
  \emph{Notes.} \FigRankTypes{} responsiveness types and two loadings, the level and its
  square. Responsiveness takes the values $\FigRankSupport$ with masses $\FigRankMass$. With one
  loading the identified set is the interval drawn as the heavy bar, $[\FigRankMOneLo,
  \FigRankMOneHi]$. With two it is the shaded region, and the interval is only its shadow. At the
  midpoint of the first statistic the vertical segment shows the second still ranging over
  $[\FigRankSliceLo, \FigRankSliceHi]$, which is \FigRankSlicePc{} percent of its full range. Panel
  (b) imposes one linear restriction, with the unrestricted region left as a dashed outline. The
  first statistic contracts to an upper end of \FigRankCutHi{} and the area of the region falls by
  \FigRankCutArea{} percent. Both regions are exact, being convex hulls of the images of the
  polytope's vertices under a linear map.
  \end{minipage}
\end{figure}

Adding $T_{2}$ raises the rank only if it is not an affine function of $T_{1}$ on the support, and
that condition is exact because rank is discrete. Two loadings close to affine transforms of one
another still give rank two, and the identified set still has the dimension that rank supplies. On
$\{0,1,2\}$ with equal masses, $T_{1}(\rho) = \rho$ and $T_{2}(\rho) = 2\rho + \varepsilon\rho^{2}$
make the matrix of Proposition~\ref{prop:saturation} have determinant $2\varepsilon$, so the rank is
two for every $\varepsilon \neq 0$ however small. Near-affinity reduces width and leaves the
dimension unchanged, so the second direction is close to redundant, the identified body is thin in
it, and a nominal $J = 2$ adds little to $J = 1$ (Figure~\ref{fig:rank}).

\subsection*{The vector case}
\label{sub:vector}

Above $J = 1$ finitely many moments still suffice, by Proposition~\ref{prop:saturation}, but the
statistic no longer sits on a line, so the ordering behind Proposition~\ref{prop:endogenous} and
Theorem~\ref{thm:ge-sharp} has no statement to generalise, neither the monotonicity of the aggregate
nor the attainment of the bounds at two endpoints. A characterization of the identified set by linear
programming survives.

\begin{theorem}[Vector equilibrium inversion]
\label{thm:inversion}
Let $\Frho$ be supported on $K$ points with masses $f_{i}$, and let the admissible couplings be
$\{c : 0 \le c_{i} \le f_{i}\}$ with $h = \sum_{i} c_{i}$, as in
Proposition~\ref{prop:saturation}. Suppose that at a fixed aggregate $y$ the equilibrium
conditions can be written as expectations under the coupling,
\begin{equation}
  \E_{c}\!\left[g_{k}(s, \rho;\, y)\right] \;=\; b_{k}(y),
  \qquad k = 1,\dots,m .
  \label{eq:balances}
\end{equation}
Write $P(y)$ for the set of admissible couplings satisfying \eqref{eq:balances} and
$\mathcal{Y} = \{y : P(y) \neq \emptyset\}$. Then $P(y)$ is a polytope for every $y$, the set
$\mathcal{Y}$ is the sharp identified set for the aggregate, and membership in it is decided by a
linear program in $K$ variables with $m$ equality constraints.
\end{theorem}

\begin{proof}
An expectation is linear in the law it is taken under, so
\begin{equation*}
  \E_{c}\!\left[g_{k}(\cdot\,;y)\right]
  \;=\; \sum_{i} \Big\{\, c_{i}\,g_{k}(C,\rho_{i};y)
  \;+\; (f_{i}-c_{i})\,g_{k}(S,\rho_{i};y) \,\Big\}
\end{equation*}
is affine in $c$, and each condition in \eqref{eq:balances} is one hyperplane. The admissible
couplings are a box. A box intersected with finitely many hyperplanes is a polytope, and deciding
whether one is non-empty is a linear program. Sharpness holds by construction, since $y$ is
attainable exactly when some admissible coupling supports it as an equilibrium and the coupling set
is never relaxed.
\end{proof}

Market clearing takes this form, being an average of household consumption, and so does the
composition condition, being a balance of flows, provided the second is left as a balance and not
solved for $h$, which introduces a ratio and destroys linearity. Stationarity of the distributional
state adds a restriction for every responsiveness set, and by Lemma~\ref{lem:stationary} it costs
this economy one more condition, that no responsiveness type may be entirely constrained. It is cheap
here only because the inflow hazard may vary with responsiveness and the lemma pins nothing but its
average. A specification that fixed the hazard by type would add one balance for each type and could
determine the coupling outright, leaving nothing to bound.

The polytope of the theorem is the closed set the equalities and the box define, and in the economy
of Section~\ref{sec:tractable} it must also satisfy the strict support condition $c_{i} < f_{i}$ that
stationarity implies. Being strict, that condition does not cut a polytope, so the stationary
couplings form a relatively open polyhedral set, and whether one exists at a given aggregate is
still settled by a linear programme through a common slack,
\begin{equation*}
  \max\ \epsilon
  \qquad\text{subject to}\qquad
  \eqref{eq:balances}, \quad 0 \le c_{i}, \quad c_{i} \le f_{i} - \epsilon, \quad \epsilon \ge 0 ,
\end{equation*}
a stationary coupling existing exactly when the optimum is strictly positive. Strictness costs
attainment, because the closed programme can return a bound no stationary coupling reaches, so the
extremes of the stationary set may be a supremum and an infimum only, as in the case of a continuous
marginal in Section~\ref{sec:tractable}.

Which restrictions belong in $P(y)$ is part of specifying the economy. Nothing in the proof refers to
the rank or to the geometry of the moments, which is why it remains useful once that geometry fails,
and the set it characterises is the equilibrium-compatible one, before any restriction that selects
among equilibria. Higher rank therefore costs the scalar ordering behind
Proposition~\ref{prop:endogenous} and Theorem~\ref{thm:ge-sharp}, while the sufficiency of finitely
many moments and the sharpness of the characterisation survive.

\section{Numerical verification}
\label{app:verification}

The numbers in this appendix are neither model magnitudes nor estimates. They are agreement
tolerances between an analytical expression and its numerical counterpart, and counts of drawn
economies. Every statement in the paper is proved analytically, and the checks exist because
several proofs pass through algebra that is easy to get wrong, and because a claim that a condition is not vacuous is a claim about a class of economies. One economy
does not make it.
A check that failed to exercise its claim is labelled.

Table~\ref{tab:verification} lists each check against the statement it tests.

\begin{table}[H]
\centering
\caption{Verification of the analytical statements}
\label{tab:verification}
\footnotesize
\setlength{\tabcolsep}{4pt}
\begin{tabular}{@{}p{0.30\textwidth} p{0.30\textwidth} p{0.30\textwidth}@{}}
\toprule
Statement & Check & Result \\
\midrule
The six partials of \eqref{eq:A-Gpartials} and \eqref{eq:A-Hpartials}
  & each against a numerical derivative of its block
  & agreement to $\TolPartials$ \\
The factorization of the numerator in \eqref{eq:N-factor}
  & both sides evaluated independently
  & agreement to $\TolFactor$ \\
The feasibility identity $h\,W = \lambar$ in \eqref{eq:hW}
  & evaluated at $\IdentityN$ equilibria, interiority of $h$ not imposed
  & maximum relative departure $\IdentityTol$ \\
Cramer's rule for $dY/d\Mstat$ in \eqref{eq:cramer}
  & against a numerical derivative of the solved equilibrium path
  & agreement to $\TolCramer$ \\
The differential equation \eqref{eq:binary-ode}
  & $-c(z)Y$ against a numerical derivative at $\OdeN$ equilibria
  & maximum relative departure $\OdeTol$ \\
Positivity of $W$ at every interior equilibrium
  & $\LSixdEquil$ admissible equilibria drawn widely
  & $\LSixdWneg$ with $W < 0$ \\
Constancy of the sign of $N$ on the feasible set
  & $\LSixdPaths$ complete assignment paths
  & $\LSixdFlips$ sign changes of $YW$ \\
Monotonicity and the sign of $Y$ from \eqref{eq:binary-ode}
  & $\MonoPaths$ complete paths
  & $\MonoSignFlips$ sign changes of $Y$, $\MonoFail$ endpoint failures \\
Strict decrease of $|Y|$ in the assignment
  & largest step ratio $|Y(z_{k+1})|/|Y(z_k)|$ over all paths
  & $\MaxStepRatio$, below one as required \\
\bottomrule
\end{tabular}

\vspace{0.4em}
\begin{minipage}{0.9\textwidth}
\footnotesize
\emph{Notes.} Economies are drawn over wide ranges of the primitives and retained when a
unique equilibrium exists with an interior constrained share and a positive determinant. Tolerances for analytical identities are absolute. Tolerances for comparisons against numerical
derivatives are relative and reflect the differencing step.
\end{minipage}
\end{table}

At $\xi = 1$ the identity $h\,W = \lambar$ with $W = \lamout + \lambar$ fixes the
constrained share at $\lambar/(\lamout + \lambar)$ at every assignment, so the binding
restriction is $z \le h(z)$ with $h$ constant and the supremum is available in closed form.
The reported feasible set $[\ZfeasLo, \ZfeasHi]$ and identified set
$[\IdSetLo, \IdSetHi]$ agree with it. The sign relation between $W$ and $h$ is not a
numerical finding either: \eqref{eq:hW} forces
$\operatorname{sign}(W) = \operatorname{sign}(h)$ whenever $\lambar > 0$.

\section{Additional comparative statics}
\label{app:additional}

Table~\ref{tab:marginals} gives the endpoints behind Figure~\ref{fig:dispersion}.

\begin{table}[H]
\centering
\caption{Identified sets under three responsiveness marginals}
\label{tab:marginals}
\footnotesize
\begin{tabular}{@{}l c c c c c@{}}
\toprule
Responsiveness marginal & Mean & Support & $\Ylo$ & $\Yhi$ & Width over midpoint \\
\midrule
Two-point   & \RefMeanRho & $\{\RefMu, 1\}$   & \YBinLo  & \YBinHi  & \YBinPc\,\%  \\
Uniform     & \RefMeanRho & $[\RefMu, 1]$     & \YUnifLo & \YUnifHi & \YUnifPc\,\% \\
Common      & \RefMeanRho & $\{\RefMeanRho\}$ & \YCommLo & \YCommHi & \YCommPc\,\%  \\
\bottomrule
\end{tabular}
\begin{minipage}{0.86\textwidth}
\vspace{0.5em}
\footnotesize
\emph{Notes.} All three rows use the reference economy of Table~\ref{tab:reference} and hold mean
responsiveness at $\RefMeanRho$. The first two range over $[\RefMu, 1]$, the two-point law placing
its mass at the two ends of it and the uniform spreading mass over the whole of it. Bounds are the
quantile integrals of Theorem~\ref{thm:sharp-M} evaluated at the pinned $h$ of \eqref{eq:h-pinned},
mapped through the equilibrium. The uniform endpoints are closures of the stationary identified set.
\end{minipage}
\end{table}

\begin{figure}[H]
  \centering
  \begin{subfigure}[t]{0.48\textwidth}
    \centering
    \includegraphics[width=\linewidth]{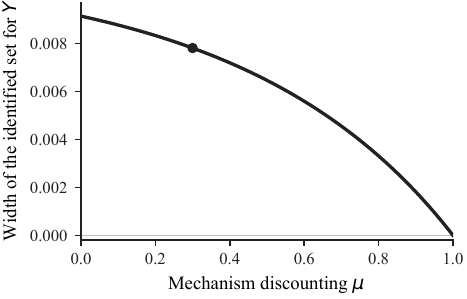}
    \caption{Discounting by the alternative}
    \label{fig:width-mu}
  \end{subfigure}
  \hfill
  \begin{subfigure}[t]{0.48\textwidth}
    \centering
    \includegraphics[width=\linewidth]{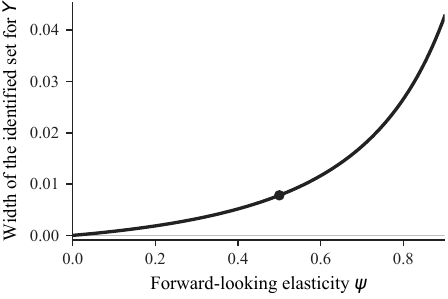}
    \caption{Strength of the forward-looking channel}
    \label{fig:width-psi}
  \end{subfigure}
  \caption{Width of the identified set across two parameters}
  \label{fig:width}
  \begin{minipage}{\textwidth}
  \vspace{0.5em}
  \footnotesize
  \emph{Notes.} Each panel moves one parameter of the reference economy of
  Table~\ref{tab:reference} and holds the rest fixed. The vertical axis is the width of the
  identified set for the aggregate.
  \end{minipage}
\end{figure}

The magnitudes here are computed from assumed primitives, like those in the main text and
unlike the estimates in the application. Two parameters are jointly necessary for the assignment
to matter at all, by
Theorem~\ref{thm:main} and Corollary~\ref{cor:binary}, and Figure~\ref{fig:width} shows how each
moves the width of the identified set in the reference economy. The width vanishes as the
alternative mechanism approaches the responsive one, since there is then nothing for the
assignment to sort, and it rises with the strength of the forward-looking channel, since that
channel is what the mechanism acts on. At $\mu = 0$ the width is $\WidthAtMuZero$, and at the
upper end of the plotted range for $\psi$ it is $\WidthAtPsiUpper$.

The two panels move parameters that enter the necessity condition of Proposition~\ref{prop:nondegenerate},
so what they trace is how wide the set is across economies in which the assignment matters at all.
Each panel runs to the boundary of that condition, and the width goes to zero there, because at
$\mu = 1$ the two mechanisms coincide and at $\psi = 0$ demand stops being forward looking, so in
either case who holds which mechanism does not reach the aggregate.

The incidence of aggregate income on constrained households does not enter that necessity
condition, so it cannot switch the assignment problem off, but it decides whether composition
responds to the assignment. Where it does, the rearrangement bounds are evaluated at a composition
the assignment itself moves and the feasible set is the fixed point of Definition~\ref{def:Mfeas}.
Table~\ref{tab:xi} reports how the width varies with that incidence and how far the endpoint a
frozen composition returns sits from the one the equilibrium admits.

\begin{table}[H]
\centering
\caption{The identified set and the feasible set as income incidence varies}
\label{tab:xi}
\footnotesize
\begin{tabular}{@{}cccccc@{}}
\toprule
$\xi$ & $\sup \Zfeas$ & Frozen-$h$ endpoint & Identified set for $Y$ & Width, percent of midpoint \\
\midrule
\XiaVal & \XiaZhi & \XiaFrozen & $[\XiaYlo,\ \XiaYhi]$ & \XiaPct \\
\XibVal & \XibZhi & \XibFrozen & $[\XibYlo,\ \XibYhi]$ & \XibPct \\
\XicVal & \XicZhi & \XicFrozen & $[\XicYlo,\ \XicYhi]$ & \XicPct \\
\XidVal & \XidZhi & \XidFrozen & $[\XidYlo,\ \XidYhi]$ & \XidPct \\
\XieVal & \XieZhi & \XieFrozen & $[\XieYlo,\ \XieYhi]$ & \XiePct \\
\bottomrule
\end{tabular}

\vspace{0.4em}
\begin{minipage}{0.9\textwidth}
\footnotesize
\emph{Notes.} Every parameter other than $\xi$ is held at its value in
Table~\ref{tab:reference}, and the row $\xi = \XicVal$ is the reference economy. The frozen-$h$ endpoint applies \eqref{eq:frechet-binary} at the constrained share the
equilibrium induces at the coupling $z = 0.15$, which is one assignment, not a
composition read off outside the model. The lower endpoint of $\Zfeas$ is zero in every row. Endpoints are located by
bisection on the restrictions in \eqref{eq:frechet-binary}.
\end{minipage}
\end{table}

The width of the identified set rises steeply in income incidence, from $\XiaPct$ percent of
the midpoint at $\xi = \XiaVal$ to $\XiePct$ percent at $\xi = \XieVal$ (Table~\ref{tab:xi}). The economics is that
$\xi$ enters the aggregate-demand channel $G_h$, so a stronger incidence makes the aggregate
more sensitive to household composition, and composition is what the assignment moves. This is
a distinct margin from the two in the main text. There, the assignment
mattered or did not depending on whether mechanisms differ and demand is forward looking. Here
the assignment matters for a given degree of mechanism heterogeneity, and how much depends on
how strongly the constrained group transmits aggregate income.

The error made by freezing the constrained share reverses direction at $\xi = 1$. Below one,
the frozen construction returns an endpoint above the true one and therefore admits
assignments that no equilibrium supports. Above one, it returns an endpoint below the true one
and discards assignments that are feasible. At $\xi = 1$ the two coincide exactly, because the
identity $h\,W = \lambar$ with $W = \lamout + \lambar$ then fixes the constrained share at
$\lambar/(\lamout + \lambar)$ independently of the assignment, and a constant marginal makes
the Fr\'echet interval and the feasible set the same object. The reference economy sits at that point, which is why Figure~\ref{fig:construction}
uses the second benchmark, and why the agreement of the two constructions in the
reference economy is an identity.

\subsection*{How fast the informative window closes}

\begin{figure}[H]
  \centering
  \includegraphics[width=0.62\textwidth]{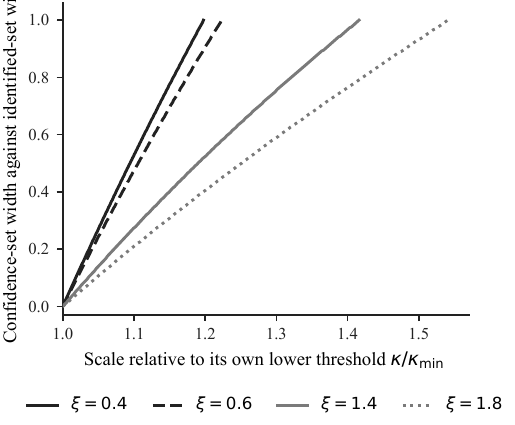}
  \caption{The width of the data-admissible set across the informative window}
  \label{fig:window}
  \begin{minipage}{0.62\textwidth}
  \vspace{0.5em}
  \footnotesize
  \emph{Notes.} Every parameter other than $\xi$ is held at its value in
  Table~\ref{tab:reference}, and the classification is perfect. The vertical axis divides two widths of different type. The numerator is the width after
intersecting with the observable bound, which is a confidence set for the identified set at
the level inherited from $d_{\mathrm{obs}}$ and conditional on the bridges. The denominator
is the width the two marginals deliver on their own, which is computed from assumed
primitives and carries no sampling content, so it is an identified-set width. One means the
survey adds nothing. Each curve begins where a single assignment survives and ends
  where none is excluded, and its horizontal extent is the ratio reported in
  Section~\ref{sec:empirical}. The $\xi = 1$ benchmark is excluded because its lower threshold is
  zero, so the normalisation is undefined. There the spending contrast is uninformative for
every positive scale.
  \end{minipage}
\end{figure}

Section~\ref{sec:empirical} reports two thresholds in the composite scale at each income
incidence, and the ratio between them instead of their level, because the level carries a change
of units. Between the two the observable bound excludes some assignments, not others, and how
quickly it stops excluding anything is a separate question from how wide the window is.
Figure~\ref{fig:window} answers it, with each economy's scale divided by its own lower threshold so
that four economies sit on one axis.

Table~\ref{tab:window} reads the same object at three positions inside the window and adds the
classification error. Two regularities organise it. The reduction depends on where the scale
falls inside the window and hardly at all on the incidence or the error rate. A scale a quarter
of the way in removes about three quarters of the marginals-only width, and one three quarters
of the way in removes about a fifth. What incidence and misclassification change is the
location of the window. Errors summing to two fifths move both thresholds down by roughly half,
so a worse classification makes the same observable bound informative at a smaller composite
scale. A substantial reduction therefore requires the composite scale to lie in the lower part of
a window whose two ends differ by a factor between \RankXiaZeroRatio{} and
\RankXieZeroRatio{}, and the data say nothing about where in the scale the economy sits.

\begin{table}[H]
\centering
\caption{Reduction of the identified set across incidence, scale and classification error}
\label{tab:window}
\footnotesize
\begin{tabular}{@{}c c c c c c c c@{}}
\toprule
 & & \multicolumn{3}{c}{Window $[\kappa_{\min}, \kappa_{\max}]$, by $e_{0}+e_{1}$} & \multicolumn{3}{c}{Reduction at position in window} \\
\cmidrule(lr){3-5}\cmidrule(lr){6-8}
$\xi$ & Marginals only & $0$ & $0.2$ & $0.4$ & $25\%$ & $50\%$ & $75\%$ \\
\midrule
$0.4$ & $\XiaPct\%$ & $[3.16, 3.79]$ & $[2.31, 2.76]$ & $[1.59, 1.90]$ & $73\%$ & $48\%$ & $23\%$ \\
$0.6$ & $\XibPct\%$ & $[2.33, 2.85]$ & $[1.70, 2.08]$ & $[1.17, 1.43]$ & $73\%$ & $47\%$ & $23\%$ \\
$1.4$ & $\XidPct\%$ & $[3.95, 5.59]$ & $[2.86, 4.05]$ & $[1.96, 2.77]$ & $72\%$ & $46\%$ & $22\%$ \\
$1.8$ & $\XiePct\%$ & $[11.31, 17.44]$ & $[8.16, 12.52]$ & $[5.58, 8.51]$ & $72\%$ & $46\%$ & $22\%$ \\
\bottomrule
\end{tabular}

\vspace{0.4em}
\begin{minipage}{\textwidth}
\footnotesize
\emph{Notes.} Every parameter other than $\xi$ is held at its value in Table~\ref{tab:reference}, and the assignment is held fixed along the experiment, $\dot{z} = 0$. The second column is the width of the identified set for the aggregate from the marginals alone, in percent of its midpoint. The window is the range of the composite scale over which the observable bound excludes some assignments and not others, under symmetric error rates summing to the column heading. The last three columns give the reduction in that width, relative to the second column, when the scale lies a quarter, half and three quarters of the way from $\kappa_{\min}$ to $\kappa_{\max}$. They are computed under perfect classification and differ by at most 0.4 percentage points under the other two error rates. The second column repeats Table~\ref{tab:xi}. The rest is computed on a grid of 2001 couplings, which returns marginals-only widths at most 0.02 percentage points below that table and converges to it as the grid is refined, and a grid sixteen times finer moves no reduction by more than 0.1 percentage points. The window is built from the ninety-five percent bound $d_{\mathrm{obs}}$, so the reductions describe a confidence set conditional on the bridges.
\end{minipage}
\end{table}

\section{Inference for the survey estimand}
\label{app:inference}

The bound in Section~\ref{sub:ces} inverts a test on the projected contrast, so it inherits
the properties of that test. This appendix sets out the estimand, the inference the reported
bound uses, the size of that inference under nulls that hold the design at its data values,
and the sensitivity of the results to weighting and to rank. Where an alternative procedure was available its size is reported alongside.

\subsection*{The estimand}

The reported object is the coefficient matrix of \eqref{eq:ces-spec} demeaned across cells, since the
response common to all cells is absorbed by the country-by-round effects. It is stored with
$\mathrm{cells}\times\mathrm{signals}$ entries but lies in a subspace of dimension
$k = (\mathrm{cells}-1)\times\mathrm{signals}$, so every variance estimate of it is singular by
construction, since ten cells and two signals give twenty coefficients and $k = 18$. Inverting the singular
object with a pseudo-inverse at a default tolerance is not a fix, because whichever numerically small
eigenvalues survive an inclusion-exclusion subtraction are then inverted and carry enormous weight.
The problem is written in the identifiable subspace instead. With $Q$ an orthonormal contrast basis
of shape $(\mathrm{cells}, \mathrm{cells}-1)$ satisfying $Q'Q = I$ and $Q'\mathbf{1} = 0$, the
reduced estimand and variance are $(I\otimes Q')R$ and $(I\otimes Q')V(I\otimes Q)$, the latter
exactly $k$ by $k$ and inverted by an ordinary solve. Rank, extreme eigenvalues and condition number
are computed on every row, and no $p$-value is returned when the rank falls short of $k$ or the
condition number exceeds $10^{10}$.

The comparison between the two maps is made on the same cells, the same signals and the same
inference, with the outcome swapped, precisely so that an asymmetry cannot be attributed to using a
survey-built regressor on one side and an external one on the other. Where the two maps are stacked,
as in the two-measure exercise below, the covariance of the combined coefficient vector is estimated jointly across equations and not block by block, because the equations share households and rounds, and
their influence functions correlate at $0.462$ in the case reported, so treating them as separate
problems would be a different exercise.

The two ordinal spending questions are not coded in economic order. One is an increase a lot, two a
decrease a lot, three an increase a little, four a decrease a little and five no change, so the
order is $2 < 4 < 5 < 3 < 1$. The categories are therefore reordered before any index is built, and
because attaching numbers to ordered categories is a choice, the index is constructed under three
monotone scorings: $(-2,-1,0,1,2)$, a version that pulls the extremes in at $(-1.25,-1,0,1,1.25)$
and one that pushes them out at $(-4,-1,0,1,4)$. The last two are not affine transformations of the first. Across both ordinal outcomes, both signal families and the three scorings the
smallest timing-robust $p$-value is $0.3599$, and most exceed $0.6$.

These measures are used only as corroboration. The difference of an ordinal index is not a change in
consumption under any scoring, so they cannot feed the structural bridge, and the bound in
Section~\ref{sub:ces} comes from the open-ended questions, which record a percentage change.

The fixed effects are re-estimated inside every replicate, not held at their full-sample values, and levels that a resampling draw leaves without support are dropped, not absorbed by a pseudo-inverse. 

The construction of \citet{ddg2026} delivers asymptotically valid inference under conditions
on the two-way array, namely that the scores are separately exchangeable in the household and round
indices up to the included effects, both dimensions grow, and the limiting one-way variance
components are non-degenerate in the directions being tested. Two further conditions matter. The first concerns the
multivariate test. \citet{ddg2026} prove the minimum-of-three $F$-test under an additional
condition on the limiting variance components, whose leading sufficient case is that the sum of
the two one-way components be invertible, and they show by example that it cannot be dropped.
Over the whole timing segment the estimated sum has smallest eigenvalue at least
$\DdgSumEig$ with condition number at most $\DdgSumCond$, so the sample satisfies the
sufficient case. Their same theorem shows that the componentwise construction dispenses with
the condition entirely, which is a further reason to prefer it. The second
concerns the regression estimator. The ratio of the extreme
eigenvalues of the variance of the summed moment vector must stay bounded, so that different
linear combinations of the moments converge at compatible rates and the influence-function
linearisation holds. That condition lives in the space the estimator lives in, not in the
projection, and they give linear-regression examples in which it fails while the two-way
structure is intact. Their regression result is stated for a
parameter of fixed dimension, while \eqref{eq:ces-spec} absorbs household and country-by-round
effects whose number grows with both clustering dimensions. What is assumed here is that
residualising those effects leaves the cell-by-signal coefficients with the asymptotically
linear two-way score their result requires. The part of these conditions that leaves a trace in the sample is measured. The sample for the retrospective-spending map, which is the one the reported bound is attained
on, carries $\DdgN$ revisions on $\DdgNh$ households over $\DdgNr$ rounds, and neither dimension rests on a few heavy units, since the inverse Herfindahl of the
per-household contributions is $\DdgEffH$ and of the per-round contributions $\DdgEffR$,
with the largest single household contributing $\DdgMaxH$ of the observations and the largest
round $\DdgMaxR$. Write $\mathcal{P}$ for the matrix that carries an estimated response map into the difference between
the classified group's average response and the average, one row per signal, so that
$\widehat{\Delta} = \mathcal{P}\widehat{R}$ is the projected contrast the bound is a supremum over.
In those directions both one-way components are well away from degeneracy over the whole
timing segment, where the smallest eigenvalue of $\mathcal{P} V_{1} \mathcal{P}^{\prime}$ is $\DdgEigOne$ and of
$\mathcal{P} V_{2} \mathcal{P}^{\prime}$ is $\DdgEigTwo$, with condition numbers of $\DdgCondOne$ and
$\DdgCondTwo$, so the arm the minimum-of-three statistic would lose to a degenerate component
is nowhere near being lost. The bounded-ratio condition is a statement about the full
$\DdgFullDim$-dimensional object, and there the ratio of the extreme eigenvalues over the
segment reaches $\DdgFullOne$ for $V_{1}$, $\DdgFullTwo$ for $V_{2}$ and $\DdgFullMaj$ for
their positive semidefinite majorant. The experiments establish that the procedure attains its nominal rate under two concrete null
laws, one holding the country-round signals at their observed values and one redrawing the
design.

\subsection*{Size experiments}

Design A holds the survey design at its real value, the households, their observation pattern, the
predetermined states and the country-by-round signals, and draws only the errors, which is the conditional target a score-based sandwich approximates. Design B draws the design as well, which is
closer to what a resampling scheme reproduces. In both the map is exactly zero, and the errors carry
household and round dependence through a household loading on a common round factor, calibrated in A
to the observed decomposition of the residual variance.

\begin{table}[H]
\centering
\caption{Rejection rates against a true null, nominal five percent}
\label{tab:size-app}
\begin{tabular}{@{}lcc@{}}
\toprule
inference law & survey design held fixed & design also drawn \\
\midrule
inclusion-exclusion, \citet{cgm2011} & \SizeAUsual & \SizeBUsual \\
minimum of three, \citet{ddg2026} & \SizeADDG & \SizeBDDG \\
pigeonhole, \citet{owen2007} & \SizeAPig & \SizeBPig \\
product of Rademacher weights & \SizeAProd & \SizeBProd \\
\bottomrule
\end{tabular}
\begin{minipage}{0.86\textwidth}
\vspace{0.5em}
\footnotesize
\emph{Notes.} \SizeANsim{} simulations with bootstraps of \SizeAB{} in the first column and
\SizeBNsim{} with bootstraps of \SizeBB{} in the second. Monte Carlo standard errors near five
percent are $\SizeAMcse$ and $\SizeBMcse$. The heterogeneity map is exactly zero in both. The designs, the distribution of the $p$-value
under the null and the reason the usual estimator fails are given below.
\end{minipage}
\end{table}

The rejection rate at five percent is one point of a distribution (Table~\ref{tab:size-app}).
Under design A the quantiles of the $p$-value under
the null are $\SizeAQUsualQa$, $\SizeAQUsualQb$, $\SizeAQUsualQc$, $\SizeAQUsualQd$ and
$\SizeAQUsualQe$ for the usual estimator against a uniform reference of $0.01$, $0.05$, $0.10$,
$0.25$ and $0.50$, so its entire distribution is displaced. For the minimum of three they are
$\SizeAQDDGQa$, $\SizeAQDDGQb$, $\SizeAQDDGQc$, $\SizeAQDDGQd$ and $\SizeAQDDGQe$, mildly
conservative. For pigeonhole resampling the first quantile is $\SizeAQPigQa$: ninety-nine percent of its
$p$-values under the null exceed that, which is why it is not used. Because the simulations share draws across laws the
comparisons are paired, and the usual estimator rejects $\SizeAPairDiff$ more often than the minimum of three with a paired
standard error of $\SizeAPairSE$.

The mechanism also explains a diagnostic in the data. The usual estimator is a difference,
$V_{1}+V_{2}-V_{12}$, so it need not be positive semidefinite and the subtraction can leave very little variance along
particular directions. A Wald statistic depends on the matrix in the direction of the estimand, not on the average of its diagonal. In the data the ratio of resampled to usual
standard errors along the eigen-directions of the usual matrix rises monotonically from $1.44$ in
the widest to $3.38$ in the narrowest, while the round-clustered matrix is flat at $1.00$ throughout.
Across the grid of specifications the minimum of three almost always selects the household-only matrix, not the usual one.

Two nuisances remain. The interview date is handled by \eqref{eq:probust-app} in the main text,
and the rule binds, because in the monetary-surprise family the liquidity-by-income cells on the
ordinal spending measure give $0.0023$ at one month and $0.7667$ at two. The other is the sample restriction. Requiring every candidate state to be observed in the previous round binds only
through employment status, whose coverage is zero in every round to July 2022 and one in two months
of every three thereafter, so that restriction selects rounds, not households. It is therefore
reported as a period split, run on all observations in each block, not through the variable that encodes it, and the split does not reproduce the rejection that the round-selected version
produces at nearly identical sample size.

Two further exercises answer different questions. Rotating the monetary surprises, from the short
end, the long end or by principal components, returns an identical statistic to four decimals,
because the Wald statistic on the full interaction block is invariant to an invertible linear
transformation of the signals. And the expected financial situation is not admitted as a structural
state, since conditioning on it puts an expectation on the classification side.

\subsection*{Inference on the projected contrast}

The bound is a supremum of $\lvert\Delta_{\mathrm{obs}}(u)\rvert = \lvert u'B\widehat{R}\rvert$ over unit
combinations, so what it needs is the projected contrast $\widehat{\Delta} = \mathcal{P}\widehat{R}$ of the
size experiments above. It has one
coordinate per signal: $\ProjDim$ of them here against $\ProjFull$ for the map. Inverting a
simultaneous test on the map and reading the functional off the result pays for directions the
aggregate never loads on, and it produced a numerical problem. The two-way matrix is a difference, $V_{1}+V_{2}-V_{12}$, and in eighteen dimensions it
stops being positive semidefinite at interior mixtures. An indefinite quadratic form has an
acceptance region that is not an ellipsoid, because moving out along a positive eigendirection and
a negative one together keeps the form inside the band while the vector grows without limit, so the
region is unbounded and the support function of a union containing it is infinite. Taking the
largest of three ellipsoid support functions returns a finite number from a set that is not bounded.

After projection that does not arise here. The smallest eigenvalue of $\mathcal{P} V_{u} \mathcal{P}^{\prime}$ is positive over
the whole admissible segment, at least $\ProjEigMin \times 10^{-4}$, minimised over $\pi$ by continuous optimisation, not read off a grid, with the minimum at $\pi = \ProjEigPi$. The confidence regions are bounded and the indefiniteness of the
eighteen-dimensional covariance is irrelevant for this functional.

Two constructions are used, both of them \citet{ddg2026}'s. The reported one is componentwise. For
each coordinate the standard error is the largest of the two one-way ones and the positive part of
the two-way one, the normal quantile is taken at $1 - \alpha/(2K)$ with $K$ the number of signals,
and the supremum of the Euclidean norm over the resulting box is attained at a corner. It is reported because its validity conditions are the weaker of the two. That alternative is their positive semidefinite
majorant, $\max(V_{u}, \max(V_{1}, V_{2}))$ in the matrix sense, which is one ellipsoid by
construction and yields $\TimDobsMatrixMax$ against $\TimDobsSegment$, both with one timing share.

Both were sized. Under $\widehat{\Delta} = 0$, with disturbances from a two-way wild bootstrap on the
residuals of the restricted fit so that the dependence in the data is preserved, the componentwise rule rejects $\ProjSizeBonf$ of the time and the majorant
$\ProjSizeMM$, against a nominal $0.05$ with a Monte Carlo standard error of $\ProjSizeSE$ over
$\ProjSizeN$ draws at $\pi = \ProjSizePi$.

The construction the manuscript first used gives $\TimDobsOld$ over the segment and
$\TimDobsOldEnd$ at the two lags. It is
the radius of a confidence region for the whole map, so it bounds every direction of the map at
once and not the one combination the aggregate loads on. And it is not the inversion of the
published test, which sets the two-way arm aside only when that arm's own quadratic form is
negative. Where the two-way covariance is indefinite its acceptance region is unbounded, since
the quadratic form stays below the critical value along directions of arbitrary length, so the
published rule has no finite support bound there at all. The finite figure comes from the modified procedure of the whole-map subsection below, which
sets the arm aside on the matrix. 

\subsection*{The whole-map tests and the sign check}

Table~\ref{tab:ces} reports tests of $R = 0$, which are hypotheses about the map itself and not about the projected contrast, so the
indefiniteness above is live for them. \citet{ddg2026} replace
the two-way arm by infinity when its quadratic form comes out negative. The check is one-sided:
where the same indefiniteness leaves the form small and positive it survives, and a statistic that
is a minimum is then set by it. At $\pi = \TThreeInflRawPi$ the three arms of the inflation
expectation map are $\TThreeArmF$ against $\TThreeArmFh$ and $\TThreeArmFr$, with the smallest
eigenvalue of the two-way matrix negative, and the $p$-value at that one mixture is
$\TThreeInflRaw$.

Table~\ref{tab:ces} reports that rule as published. A variant applies the same check to the matrix, not to one of its forms, setting the two-way arm aside wherever
$V_{1}+V_{2}-V_{12}$ fails to be positive definite. Along a continuous path of mixtures the smallest eigenvalue
reaches zero before it turns negative, and at that boundary the matrix is singular rather
than indefinite, so its inverse does not exist and \eqref{eq:cset} would be undefined
under the narrower wording. Dropping an arm from a minimum raises the statistic, so the
variant makes rejection easier, which is the unfavourable direction for a finding that is
a non-detection. In the three cells where it is active it gives $\TThreeInfl$,
$\TThreeInc$ and $\TThreeSpend$ against $\TThreeInflRaw$, $\TThreeInc$ and
$\TThreePubSpend$ under the published rule, so nothing detectable is found either way. Its size was measured the same way as above, at $\SizeIntPis$
interior mixtures with $\SizeIntN$ draws each, and the published rule, the modified one and the rule
that never uses the two-way arm all reject $\SizeIntPub$ of the time, and the two-way matrix was
indefinite in at most $\SizeIntIndPc$ percent of draws. Under the null the modification is almost
never active and does not change the rate. It is active in the sample.

\subsection*{Comparing the two maps}

The scalar-bridge null of Section~\ref{sub:ces} is tested over every direction of the half
circle and the reported $p$-value is the supremum, so it rejects only where no direction
supports a common scalar. Inverting the same statistic returns a set for the scalar.

\begin{table}[H]
\centering
\caption{Whether one scalar bridge reconciles the expectation and spending maps}
\label{tab:pairings}
\footnotesize
\begin{tabular}{@{}llcc@{}}
\toprule
signal & spending measure & $p$ for proportionality & inverted set for the scalar \\
\midrule
inflation         & expected, open ended       & 0.3829 & $[-0.75,\ 0.86]$ \\
inflation         & retrospective, open ended  & 0.7922 & $[-1.03,\ 1.00]$ \\
own income growth & expected, open ended       & 0.9011 & $[-1.46,\ 0.47]$ \\
own income growth & retrospective, open ended  & 0.4634 & $[-1.59,\ 0.88]$ \\
\bottomrule
\end{tabular}

\vspace{0.4em}
\begin{minipage}{0.92\textwidth}
\footnotesize
\emph{Notes.} Each row pairs one expectation map with one spending map. The null is that a single
scalar $a$ reconciles them, the spending map equalling $a$ times the expectation map, which is the
statement that survives a change of units. The reported $p$-value is the supremum over directions of the half circle, so it rejects
only if every direction does, and the inverted set is the set of $a$ the data do not reject at
ninety-five percent. Every set contains zero, which is why the comparison is reported as
uninformative about whether the two maps differ rather than as evidence that they agree.
\end{minipage}
\end{table}

\subsection*{A signal built from the outcome}

The size experiments above hold the country-round signals at their real values. For the external
series that is the right target, since a published price index is not a function of the sample. It
is the wrong target for the survey-common signal, which is the round mean of the same revision that
is the dependent variable. Holding it fixed removes exactly the feature that makes it a generated
regressor, so the rejection rate it delivers says nothing about the specification that uses it.

The channel is short. Let two cells have mean disturbances $a$ and $b$ in a round. The signal is
$(a+b)/2$ and the demeaned cell contrast is $(a-b)/2$, so their covariance is
$[\mathrm{Var}(a) - \mathrm{Var}(b)]/4$. It vanishes only if the cells have the same disturbance
scale, which is not true here, since the cell scales run from $4.69$ to
$9.08$ for inflation and from $4.78$ to $10.55$ for own income growth. Country-round effects
attenuate the term, because the signal pools eleven countries while the contrast is taken inside
one, but they do not remove it.

Design C measures what is left. The null has no heterogeneous response,
\begin{equation}
  y_{it} \;=\; \mu_{c,t} \;+\; \sigma_{g(i)}\,c_{t}\,e_{it},
  \label{eq:designc}
\end{equation}
with the country-round means, the cell scales and the round scales held at their data values and
$e$ resampled from the real standardised residuals, so the shape and the tails are the data's own.
Each of the three pieces is calibrated. The country-round
means fix how much common movement the signal carries relative to sampling noise, which decides whether the mechanism operates. The cell scales are what switch it on. The round scales
are what the two-way law has to get right. Disturbances are drawn independently across households,
since the household and cell pieces are the same size in the real data, standard errors of $0.00540$ against $0.00542$. The round-level dependence in the score does not come from the disturbances in any case:
every household in a round faces the same signal, so the score sums to that signal times a cell
aggregate.

Over $\GenN$ draws, with a Monte Carlo standard error of $\GenSE$ at the nominal five percent:

\begin{table}[H]
\centering
\caption{Rejection rates when the signal is built from the outcome}
\label{tab:generated}
\footnotesize
\begin{tabular}{@{}lccc@{}}
\toprule
 & signal held fixed & signal rebuilt & leaving the cell out \\
\midrule
inflation           & $\GenInflFixed$ & $\GenInflPooled$ & $\GenInflLout$ \\
own income growth   & $\GenIncFixed$  & $\GenIncPooled$  & $\GenIncLout$ \\
\bottomrule
\end{tabular}
\end{table}

For inflation the two constructions agree. For own income growth the rebuilt signal puts the rejection rate at twice the nominal five
percent, four Monte Carlo standard errors above the fixed-signal arm, so the reported
$p$-value for that specification does not have the validity the fixed-signal experiment claims for
it.

The third column shows that leaving a cell out of its own signal does not remove the channel.
It removes that cell's disturbances from the regressor multiplying its own dummy, but the
estimand is demeaned across cells, so the same disturbances enter through the regressors of
every other cell. The measured rate is no better and is worse.

A split by household removes part of it. One half builds the signal and the other half is
estimated on, and the regressor is then a function of data that contains none of the
respondents whose residuals it multiplies. That disposes of the mechanical channel. Under a disturbance with a household loading on a common round factor, which is the
dependence this appendix maintains throughout and simulates in its own size experiments, a
signal built in one half still inherits the round factor that the other half's residuals
carry, and the country-by-round effects absorb only its common level, not its
cell-specific part. The split-specific $p$-values therefore require the builder half and the
estimation half to be conditionally orthogonal within a round after the included effects, and
household disjointness alone does not deliver that. The aggregation below is reported under
that condition. The split is by household, not by observation, since a household recurs across
rounds. At half the sample a single split is imprecise, and the two orientations of one split can give
$p$-values an order of magnitude apart, so the split is repeated $\SplitN$ times and
aggregated by the rule of \citet{mmb2009}, under which, if each split gives a valid $p$-value, the
$\varsigma$-quantile of $\{p_{b}/\varsigma\}$ is one too, which at $\varsigma = 1/2$ is
twice the median. The level is written $\varsigma$ because $\gamma$ is the classified share
throughout this paper.
For inflation the median is $\SplitInflMed$ and twice it is $\SplitInflP$, with
$\SplitInflShare$ of splits rejecting. For own income growth the median is $\SplitIncMed$ and twice
it is $\SplitIncP$, with $\SplitIncShare$ rejecting. Searching over $\varsigma$ with the penalty that
result requires gives $\SplitInflGam$ and $\SplitIncGam$. Neither survives.

The two survey-common rejections in Table~\ref{tab:ces} are therefore reported as a diagnostic and
nothing is built on them. The external-signal results are untouched, since those signals are
published series, and so is $d_{\mathrm{obs}}$, which is built from the external-signal spending
map.

\subsection*{Inverting the test}

This subsection describes the whole-map construction, whose radius is the figure quoted above
for comparison. The construction behind the reported bound is the other one, which is
componentwise, its region is the rectangle whose sides are the coordinatewise intervals, and
its support bound is the corner of that rectangle. For the whole map the acceptance region is a
union of ellipsoids instead, since the statistic does not reject when at least one of its three
quadratic forms is small, so the confidence set is
\begin{equation}
  \mathcal{C}_{\tau} \;=\; E_{u}\cup E_{1}\cup E_{2},
  \qquad
  E_{j} = \left\{ v : (\widehat{R}-v)'V_{j}^{-1}(\widehat{R}-v) \le q_{1-\alpha} \right\},
  \label{eq:cset}
\end{equation}
where $v$ is a candidate value of the map and $q_{1-\alpha}$ the critical value of the reference
distribution. No simulation is needed. For a positive definite $V_{j}$ each region is an ellipsoid
and $\sup_{v\in E_{j}}\lVert v\rVert$ is a trust-region problem with an exact solution through a scalar
root-find, so the norm bound is the largest radius of the three. Inverting along one direction
instead would bound only that direction. The two one-way matrices are positive definite everywhere. The two-way matrix is positive definite at the two lags and indefinite at interior mixtures,
as the subsection on inference for the projected contrast reports, and where it is indefinite its region is not an ellipsoid, because moving out along a positive
eigendirection and a negative one together keeps the form inside the band while both coordinates
grow, so the region is unbounded and the support function over the union would be infinite. That
arm is therefore dropped from the union wherever the matrix fails to be positive definite, which covers the boundary at which its
smallest eigenvalue reaches zero and the inverse ceases to exist as well as the interior of
the indefinite region, which is the same
guard the test uses and is applied at the same mixtures.

Dropping it changes nothing here. The
bound is a maximum over the arms, and at the mixture where it is attained the two-way arm gives
the smallest of the three quadratic forms along the functional's direction, $\ArmVu$ against
$\ArmVone$ for the household arm and $\ArmVtwo$ for the round arm, in units of $10^{-3}$. The
largest sets the bound and that is the round arm. With the two-way arm in the union the bound is
$\ArmBoundAll$ and without it $\ArmBoundTwo$. Had the degenerate arm been the largest instead,
the bound would have been infinite.

Coverage does not need its own simulation. The statistic depends on $\widehat{R}-v$. With a fixed
design and a linear model the distribution of $\widehat{R}-R$ does not depend on $R$, and neither
do the residuals from which the three matrices are built. The size measured against a zero map is
therefore also the size of a test of the true map. The timing-robust bound takes the maximum over
the timing shares searched, so it covers at least as often as a test at the true mixture when the
true shares lie in a family that was searched and the search reached that family's supremum, and
when timing is unrelated to the cell within a round. With one share common to every country and
round the family is the convex segment of Section~\ref{sub:ces}, a single dimension, and the
reported bound is its maximum on a grid of step $0.025$. A grid of step $0.005$ followed by a
continuous refinement around the best point raises it by at most $\TimFineGap$ on either
open-ended measure, to $\TimFinePast$ at $\pi = \TimFinePiPast$ on the retrospective one. That
establishes numerical stability of the one-share maximum, not a certified global supremum over the
continuous segment, so the bound is a nominal ninety-five percent bound computed numerically and
its uniform coverage over the segment holds to the extent the search reaches the supremum. This is
the family for which the confidence statements of the main text are made. With shares by country or by year the search
is numerical and its maximum is not certified, so no coverage statement is made for those
families, as the subsection on timing shares below records. The size experiments above hold the candidate country-round signals fixed and so validate the
inference at a given point of that segment.

Collapsing the set to its radius discards geometry, and the equilibrium needs a linear functional.
Write $R_{gq}$ for the block of the response map belonging to the cell with classification $g$ and
income quintile $q$, $\pi_{gq}$ for that cell's sample share and $\gamma = \sum_{q}\pi_{1q}$ for
the share classified as constrained. For a unit combination $u$ of the signals, the observable
contrast between the classified group and the population is
\begin{equation}
  \Delta_{\mathrm{obs}}(u)
  \;=\; \sum_{q} \frac{\pi_{1q}}{\gamma}\,u'R_{1q}
  \;-\; \sum_{g,q} \pi_{gq}\,u'R_{gq} ,
  \label{eq:bvector}
\end{equation}
which is linear in the map, so it is $b'v$ for a $b$ fixed once $u$ and the cell shares are. Both
sums run over the five quintiles inside each classification, so the functional uses the whole
ten-cell map and is not a two-cell contrast. For a linear functional the support function of an
ellipsoid is closed form,
$\sup_{v\in E_{j}}\lvert b'v\rvert = \lvert b'\widehat{R}\rvert + \sqrt{q_{1-\alpha}\,b'V_{j}b}$,
and
$d_{\mathrm{obs}}$ is the largest value of $\lvert\Delta_{\mathrm{obs}}(u)\rvert$ in
\eqref{eq:bvector}
over the three matrices, the
admissible lags and the unit combinations $u$, the combination entering equilibrium being unknown
and the larger of the two coordinate bounds not bounding a combination. Routing through the functional instead of the radius turns a norm bound of $1.0013$ into
$\TimDobsEndpoints$ on the open-ended measure at the endpoint the manuscript first used, and
its supremum over the one-share timing segment is $\TimDobsSegment$. Applied to the modified whole-map region the same routing gives $\TimDobsSegment$ over the
segment, where the radius of that region is $\TimDobsOld$. The difference between the two measures the region against the functional. The next subsection reports how the bound moves when
the share may differ by country or by year.

\subsection*{Timing shares by country and by year}
\label{sub:timing-blocks}

The one-share segment restricts the share of respondents who had seen the later release to be the
same in every country and round. Table~\ref{tab:timing} relaxes that restriction in two
directions. In the first the share takes one value per country, $\pi_{c}$, and in the second one
value per survey year. The signal of \eqref{eq:zpi} becomes
$Z_{c,t-2} + \pi_{b}\,d_{ct}$ for the block $b$ containing the observation, and its interaction
with the cell splits into a fixed part and one column per block, each scaled by its share. The
two-way fixed effects are removed by a linear projection, so every column is residualised once and
the projected contrast and its three covariance matrices are rebuilt for any vector of shares
without re-estimating the fixed effects. On the retrospective measure, setting every share to $0$
and to $\TimPiStar$ reproduces the one-share bounds $\TimDobsEndpoints$ and $\TimDobsSegment$ to
the fourth decimal, which checks the decomposition.

The bound is maximised over the share box by coordinate ascent, on a step of $0.1$ refined to
$0.025$, from \TimNstart{} starting points. They are the one-share maximiser, the two corners at
which all shares are zero or one, and three random points. A second, independent search evaluates every
vertex of the box, $2^{11}$ for countries and $2^{7}$ for years, and \TimNrand{} uniform draws, and
restarts the ascent from the best point found. On the retrospective measure both searches reach
$\TimBlkPastCty$ with shares by country and $\TimBlkPastYr$ with shares by year. On the expected
measure the first finds $\TimBlkExpCty$ and the second $\TimChkExpCtyAsc$ by country, and both find
$\TimBlkExpYr$ by year, so the objective has more than one local maximum and the larger value is
the one reported. Neither search bounds how fast the objective varies between evaluated points, so
the figures are numerical maxima and bound each family's supremum from below. Neither family covers
shares that vary arbitrarily by country and round.

A numerical maximum of an upper confidence bound can fall short of the supremum over the family,
and a confidence statement for the family needs the supremum, so these figures are not used as
confidence bounds. They are a sensitivity. They show that the single-share restriction has
quantitative consequences, and that a valid bound would be at least $\TimBlkPastCty$ over shares
by country and at least $\TimBlkPastYr$ over shares by year, ratios of $\TimBlkPastCtyRatio$ and
$\TimBlkPastYrRatio$ to the one-share bound. A certified bound would need a
global optimisation with verifiable error bounds over the share box, which is not attempted here.
The main text keeps the one-share bound and states its coverage for that family. Panel~B of
Table~\ref{tab:timing} evaluates the thresholds of \eqref{eq:mdata} at the largest figure found.
They scale with the inverse of the bound, so their levels fall by the factor $\TimKappaFactor$ and
their ratio does not move, which is a property of the proportionality and not a separate check.

\begin{table}[H]
\centering
\caption{Sensitivity of the observable bound to country-specific and year-specific timing shares}
\label{tab:timing}
\footnotesize
\begin{tabular}{@{}l c c c c c@{}}
\toprule
\multicolumn{6}{@{}l}{\emph{Panel A. Ninety-five percent bound $d_{\mathrm{obs}}$, by timing family}} \\
\midrule
 & Common share & \multicolumn{2}{c}{Share by country} & \multicolumn{2}{c}{Share by year} \\
\cmidrule(lr){3-4}\cmidrule(lr){5-6}
Spending measure & bound ($\pi^{*}$) & bound & ratio & bound & ratio \\
\midrule
Retrospective, open-ended & $0.1778$ ($0.45$) & $0.1960$ & $1.102$ & $0.1914$ & $1.076$ \\
Expected, open-ended & $0.1260$ ($0.65$) & $0.1551$ & $1.231$ & $0.1469$ & $1.166$ \\
\addlinespace
Independent search, retrospective & & $0.1960$ & & $0.1914$ & \\
Independent search, expected & & $0.1526$ & & $0.1469$ & \\
\midrule
\multicolumn{6}{@{}l}{\emph{Panel B. Thresholds in the composite scale, perfect classification}} \\
\midrule
 & \multicolumn{2}{c}{$d_{\mathrm{obs}} = 0.1778$} & \multicolumn{2}{c}{$d_{\mathrm{obs}} = 0.1960$} & \\
\cmidrule(lr){2-3}\cmidrule(lr){4-5}
$\xi$ & $\kappa_{\min}$ & $\kappa_{\max}$ & $\kappa_{\min}$ & $\kappa_{\max}$ & $\kappa_{\max}/\kappa_{\min}$ \\
\midrule
$0.4$ & $3.16$ & $3.79$ & $2.87$ & $3.44$ & $1.20$ \\
$0.6$ & $2.33$ & $2.85$ & $2.12$ & $2.59$ & $1.22$ \\
$1.4$ & $3.95$ & $5.59$ & $3.58$ & $5.07$ & $1.42$ \\
$1.8$ & $11.31$ & $17.44$ & $10.26$ & $15.82$ & $1.54$ \\
\bottomrule
\end{tabular}

\vspace{0.4em}
\begin{minipage}{\textwidth}
\footnotesize
\emph{Notes.} Panel A reports the Bonferroni bound on the projected contrast of Section~\ref{sub:ces}. The first column restricts the share of respondents who had seen the later release to one value in every country and round and reports its supremum over a grid of step $0.025$, attained at the share in parentheses. The next columns let the share differ across the eleven countries or across the seven survey years, and report the largest bound found by coordinate ascent from six starting points, with ratios to the first column. The two rows below repeat the search from the best of all 2048 or 128 vertices of the share box and 500 uniform draws. The block-wise entries are numerical maxima. They bound the supremum over each family from below and are not certified, and neither family covers shares that differ arbitrarily by country and round. Panel B gives the thresholds of \eqref{eq:mdata} at four incidences under the common-share bound, which is the one the confidence statements use, and under the largest bound in Panel A, a numerical sensitivity without a coverage guarantee for its family. Both thresholds scale with $1/d_{\mathrm{obs}}$, by the factor $0.907$, so their ratio, the last column, is the same under either bound.
\end{minipage}
\end{table}

\subsection*{Weighting and the target population}
\label{sub:weighting}

The survey supplies a respondent weight and the estimates in the main text do not use it. The
weight is calibrated to each country's adult population, by age, sex and region, so a
respondent's weight is the number of adults it represents. Summed within a country and round it reproduces that country's adult population, and pooled it
targets the adult population of the eleven countries the survey covers. The theory has a unit mass of households and the outcome is household spending, so
neither weighting delivers the model's population. Unweighted estimates average over the survey's
respondent households, while weighted estimates average over the adults those households represent. The
representativeness bridge of Section~\ref{sub:ces} is the gap between either of these and the
population the covariance is defined on, and no weighting choice closes it.

Which weighting supports inference is a separate question, and it is settled by size. Both designs of the size experiments were rerun with the survey weight carried through the
estimator, so that
the coefficient solves $(X'WX)\beta = X'Wy$, the bread is $(X'WX)^{-1}$ and the score is
$w_{i}x_{i}u_{i}$. The weight is part of the design and is never resampled, so a replicate weight is
$w_{it}c_{i}d_{t}$. Table~\ref{tab:weighting} reports the rejection rate at a nominal five percent.

\begin{table}[H]
\centering
\caption{Rejection rates against a true null under the two weightings, nominal five percent}
\label{tab:weighting}
\footnotesize
\begin{tabular}{@{}llcc@{}}
\toprule
design & weighting & inclusion-exclusion & minimum of three \\
\midrule
design held fixed   & unweighted     & \SizeAUsual & \SizeADDG \\
design held fixed   & adult-weighted & \WgtFixedUsual & \WgtFixedDDG \\
design redrawn      & unweighted     & \WgtBlockUnwUsual & \WgtBlockUnwDDG \\
design redrawn      & adult-weighted & \WgtBlockWgtUsual & \WgtBlockWgtDDG \\
\bottomrule
\end{tabular}
\begin{minipage}{0.92\textwidth}
\vspace{0.5em}
\footnotesize
\emph{Notes.} The first two rows hold the real survey design fixed and draw only the errors, as in
Table~\ref{tab:size-app}. The last two redraw the design, resampling whole households from the
panel so that a household arrives with its country, its pattern of rounds, its predetermined cell
and its entire weight path, and generating only the errors. The two laws reported are analytic, so
the redrawn rows use a thousand simulations and no bootstrap, with a Monte Carlo standard error of
$0.007$ near five percent. Holding the design fixed, the weighted minimum of three was also run
with the loading of the null pinned at four values spanning the plausible range, giving
$\WgtSweepLo$ to $\WgtSweepHi$, the upper end less than one Monte Carlo standard error above
nominal.
\end{minipage}
\end{table}

The two designs answer different questions and give different answers. Holding the design fixed,
the weighted procedure is calibrated and rejects at the nominal rate and stays there across the
loadings of the null. Redrawing the design, it rejects twice as often as it should, while the
unweighted procedure stays at nominal in both. Its coverage relies on the particular design the survey happens to have, and does not survive
this block-resampled redraw of that design.

The main text therefore uses the unweighted procedure for inference, since it is the one that holds
size under both designs. The weighted estimates enter as a sensitivity to the target population,
and only through objects that do not pass through the confidence set, which are the coefficient map
and the classified share, which moves from $0.2526$ to $0.2463$ under weighting. That share is
computed on the sample this run uses, which conditions on one lag of the signals. The
timing-robust construction of Section~\ref{sec:empirical} requires both lags to be present
and gives $\TimGamma$ on the smaller sample that survives. The weighted $p$-values
are not used, and neither is a weighted $d_{\mathrm{obs}}$, because that bound is the support
function of the confidence set over the functional and inherits its coverage. The weighted bound is larger, at $0.3874$ against $\TimDobsEndpoints$ at the same endpoint.

\subsection*{Rank}

A rank test needs its own validation and does not survive it. The natural candidate is the minimum
distance to the set of matrices of rank at most $j$, computed under each of the three matrices and
minimised, but that construction is not derived by \citet{ddg2026}, and the null
$\mathrm{rank}(R)\le j$ is not regular where the true rank is strictly below $j$, so size must be measured across the whole null, not at its boundary alone. On the full nine by six object
of six expectation measures it fails, rejecting a true rank of one at $H_{0}:\mathrm{rank}\le 1$
every time while almost never rejecting in the interior. Against a known covariance the same
minimisation is correctly sized at the boundary, so the failure is in estimating the two-way covariance, not in solving the minimum-distance problem. 

On a nine by two object the test is usable but not pivotal, its boundary size depending on the
unknown true rank-one matrix, with a ninety-fifth percentile from $15.74$ to $21.11$ across a grid of
scales against a chi-square reference of $15.51$. The stacked map of two expectation measures is
nonzero, and rank one is not rejected, with a statistic of $9.29$, below both the size-calibrated
value and the naively liberal chi-square one, so the conclusion does not depend on the calibration.

\section{The dated-news exercise}
\label{app:news}

The testing restriction, the six published specifications, the selection analysis and the
estimates behind the dated-news exercise are collected here.

The survey is a monthly repeated cross-section of United States households running from
\CfmStart{} to \CfmEnd{}, with more than \CfmObs{} observations and a few hundred respondents per
month, recording expectations about inflation, unemployment and interest rates alongside the
respondent's income, assets, liabilities and credit limits. Households are sorted into poor hand to
mouth, wealthy hand to mouth and unconstrained by the \citet{kaplan2014} conditions, applied to
liquid wealth, illiquid wealth, income and unsecured credit limits, and about \CfmHtmShare{}
percent of the sample is hand to mouth. By Theorem~\ref{thm:groups-reveal} the statistic needs group averages, which are estimable from
repeated cross-sections.

Exposure comes from the timing of financial-crisis events relative to the interview. A published
timeline lists \CfmEventsAll{} events, of which the retained ones are those where the stock market
falls, or its implied volatility rises, by more than one standard deviation in a two-day window,
leaving \CfmEventsSP{} selected on the market index and \CfmEventsVIX{} on volatility. Since the
survey records the interview day, a respondent is exposed when a retained event fell on that day,
the day before, or two days before, so exposure varies within a calendar month according to when
the household happened to be interviewed.

The estimating equation is a pooled regression of inflation expectations on hand-to-mouth status,
the shock and their interaction,
\begin{equation}
  y_{i} \;=\; \alpha \;+\; \delta_{p}\,p_{i} + \delta_{w}\,w_{i}
  \;+\; \beta_{0}\,\mathrm{shock}_{i}
  \;+\; \beta_{p}\,p_{i}\,\mathrm{shock}_{i} + \beta_{w}\,w_{i}\,\mathrm{shock}_{i}
  \;+\; x_{i}'\eta \;+\; \varepsilon_{i} ,
  \label{eq:ekici}
\end{equation}
with $p_{i}$ and $w_{i}$ indicating the two hand-to-mouth categories and unconstrained households
omitted. The five lagged macroeconomic indicators and the state indicators enter every column. The column labels describe what is added to them, which is nothing in the first of each block, then age
category, college education, sex and race, then log household income as well. The full control
set of the third column is therefore age category, college education, sex, race and log
household income, five lagged macroeconomic indicators, and state indicators, with the heteroskedasticity-robust standard errors of the source paper, which the estimates
reported here replace as explained below. The unconstrained response is $\beta_{0}$ and the two hand-to-mouth responses are
$\beta_{0} + \beta_{p}$ and $\beta_{0} + \beta_{w}$, which Theorem~\ref{thm:groups-reveal} uses together with the three shares.

Three mappings connect these estimates to the statistic. The
first, exposure exogeneity, concerns the regression itself and is taken up at the end of this
appendix. The two that follow concern its interpretation. The first reads the
hand-to-mouth classification as the economic state, treating both hand-to-mouth categories as
constrained. Evidence that wealthy hand-to-mouth households carry high marginal propensities to
consume supports it \citep{kaplan2014}. The second reads relative cross-group responsiveness of inflation forecasts as relative
$\rho$, the loading through which expectations reach consumption in \eqref{eq:cS}. Under cognitive
discounting in the sense of \citet{gabaix2020} a household applies one parameter to every forecast,
so the two coincide and the mapping is an identity. Under mechanisms in which attention is
allocated across variables the two come apart and the mapping is a restriction. The constant of proportionality is absorbed into $\psi$ and does not affect
$\Lambda_{S}$ or $R_{S}$.

Responsiveness is non-negative, so the sign of a coefficient is not its sign. The shock measures
the magnitude of an adverse financial event, which lowers realized inflation and lowers inflation
expectations, so the signal points toward lower future inflation, responding in its direction means
revising down, and responsiveness is proportional to minus the coefficient. One sign flip is
applied to every group in every specification, with no absolute values and no truncation.

Writing $\beta_{p}$ and $\beta_{w}$ for the two interactions of the shock with hand-to-mouth
status, the hypothesis $R_{S} = 1$, that responsiveness is not sorted in the mean across
states, is equivalent to the linear restriction
\begin{equation}
  \Delta_{\mathrm{assignment}} \;=\; \pi_{p}\beta_{p} + \pi_{w}\beta_{w} \;=\; 0 ,
  \label{eq:Delta-assignment}
\end{equation}
because $\E[\rho\mid S] - \E[\rho \mid g = p]$ and $\E[\rho \mid S] - \E[\rho \mid g = w]$ are
exactly those two coefficients. The imprecisely estimated main effect drops out.
\eqref{eq:Delta-assignment} is therefore the object I test, and $\Lambda_{S}$ and $R_{S}$ are
reported afterwards as descriptive ratios.

The null is weaker than independence. Independence of responsiveness
and state implies $R_{S} = 1$, but not conversely, since a law placing half its unconstrained mass at
zero and half at twice the mean, with every constrained household at the mean, has
$R_{S} = 1$ while the two conditional distributions share no mass. What makes the weaker
restriction the right target here is Theorem~\ref{thm:sufficient}. The aggregate depends on the
assignment only through $\Mstat$, so a first moment is all the counterfactual can see, and
testing more would be testing something the model does not use.

From the published replication package I reproduce all six columns of their Table~1 to the
precision it reports, every coefficient and every sample size. In their baseline specification, which uses $\CfmNprimary$
observations with shares $\pi_{p} = \CfmPiP$, $\pi_{w} = \CfmPiW$ and $\pi_{n} = \CfmPiN$, the
result is reported three ways.

Exposure is assigned at the interview date, not at the respondent, so households seen on
the same day share the regressor and a disturbance common to that day enters all their
scores together. An observation-level heteroskedasticity-robust variance omits those
cross-products and is valid only if no such component exists, which nothing in the design
supplies. Standard errors are therefore clustered on the interview date, of which the baseline sample
has $\CluDates$. The group shares are estimated on the same sample as the coefficients, so
the restriction is a weighted sum whose weights carry sampling error of their own. Treating
them as fixed reports a standard error conditional on the realised composition. Adding their
influence terms and the covariance with the coefficients raises the standard error by at most
a factor of $\ShareRatio$ across the six specifications, so the distinction changes no
reported conclusion and the conditional version is what the table shows. The correction is not what carries the result. Across the
six specifications the clustered standard errors average $\CluRatio$ times the
observation-level ones, and $\CluRejCl$ of $\CluN$ reject at five percent under either
law. The table carries the clustered law alone and the comparison comes from the same fits.

Without the support restriction, the data do not reject the hypothesis that mean
responsiveness is the same across liquidity states. In the primary specification
$\Delta_{\mathrm{assignment}} = \CfmDelta$ with a clustered standard error of
$\CluBaseSE$, against $\CluBaseSEhc$ under the observation-level law. Neither rejects at
five percent.

\begin{figure}[H]
  \centering
  \includegraphics[width=0.92\textwidth]{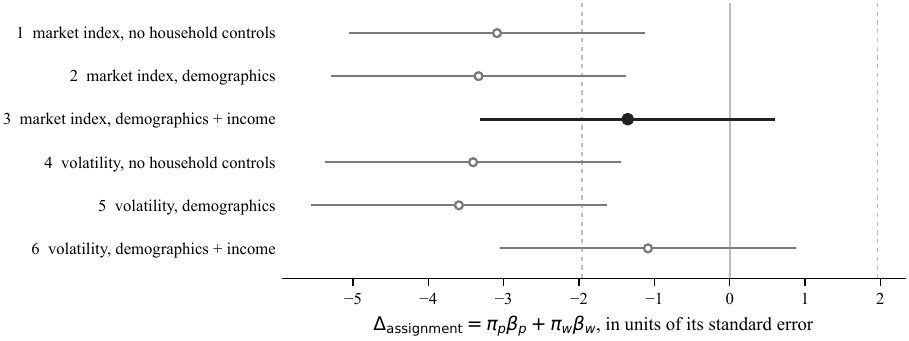}
  \caption{Departures from equal mean responsiveness across liquidity states}
  \label{fig:cfm}
  \begin{minipage}{0.92\textwidth}
  \vspace{0.5em}
  \footnotesize
  \emph{Notes.} Each row reports $\Delta_{\mathrm{assignment}} = \pi_{p}\beta_{p} +
  \pi_{w}\beta_{w}$ in units of its own standard error, so that specifications using different
  shock measures are comparable on one axis, with the horizontal bar covering plus and minus
  $1.96$ standard errors. The solid vertical rule marks zero, which is no sorting in the mean, and
  the dashed rules mark plus and minus $1.96$, so a bar crossing the solid rule is a
  specification that does not reject. The third row, which adds income to the demographic
  controls, is the primary specification. It is drawn in the darker shade. Estimates and shares are recomputed within
  each specification's own estimation sample.
  \end{minipage}
\end{figure}

The point estimate places less responsiveness among unconstrained households than independence
implies, $R_{S} = \CfmRS$ against one and $\Lambda_{S} = \CfmLambdaS$ against $\CfmPiN$.
These are descriptive ratios. The baseline coefficient is
the numerator of $R_{S}$, and it also enters the mean responsiveness both ratios divide by, since
that mean is the baseline together with the combination \eqref{eq:Delta-assignment} isolates. It is
what that equation removes for being imprecisely estimated: $\CfmBaseMn$ against a standard error
of $\CfmBaseSE$ on the same scale, so $\CfmBaseTn$ standard errors from zero, on both sides of a
ratio.
A point cannot summarise a ratio in that configuration, and the confidence sets reported below
replace the two points. The object with an inference attached
is $\Delta_{\mathrm{assignment}}$, whose sign is the same in all six published specifications
and which is distinguishable from independence in \CfmRejectCount{} alternatives.
Figure~\ref{fig:cfm} shows all six with their intervals and
Table~\ref{tab:cfmspecs} gives the levels behind them.

Those levels also answer a question the framework asks and the exercise had left open.
Responsiveness lives in $[0, \bar{\rho}]$, so the implied group values must be non-negative
under the single sign flip. In \CfmNeg{} of the six they are not. Both are specifications that
add household income, and one of them is the baseline, where the implied value for the poor
hand-to-mouth group is $\CfmBaseMp$ against $\CfmBaseMn$ for the unconstrained and
$\CfmBaseMw$ for the wealthy hand-to-mouth. Nothing is truncated, since truncating would
conceal exactly what the restriction asks about. The negative value is small next to its own standard error.

The lower end of the support can be imposed in the inference instead of checked at the point
estimate. Write $m = (m_{n}, m_{p}, m_{w})$ for the three group responses under the sign flip,
a linear map of the three coefficients with date-clustered covariance $\Omega$. For a scalar
functional $f$ of $m$, the values $v$ for which the smallest Wald distance
$(m - \hat{m})'\Omega^{-1}(m - \hat{m})$ over $m \ge 0$ with $f(m) = v$ stays below a critical
value form a confidence set that uses the restriction. Only non-negativity is imposed. The upper
end $\bar{\rho}$ is not, because the coefficients identify responsiveness only up to the scale
absorbed into $\psi$, so no finite bound on $m$ follows from it. Each minimisation is a convex
quadratic programme in three variables and is solved exactly. The reference critical value is
the $\chi^{2}_{3}$ quantile, which projects the joint confidence set for $m$ and is valid
whichever non-negativity constraints bind at the true $m$. The $\chi^{2}_{1}$ quantile profiles a
single restriction and is valid only where none of them binds there, which cannot be assumed
here, so its results are reported for comparison and nothing below rests on them.

The ratios are undefined at $m = 0$, so the first question is whether the data admit that point.
They do not. The distance from $\hat{m}$ to the origin is $\ConQzero$ in the primary
specification, $p = \ConPzero$ against $\chi^{2}_{3}$, and the origin is outside the set in all
six. Mean responsiveness is then bounded away from zero over the set, and the ratios have
informative sets. In the primary specification, under the projection, $\Lambda_{S}$ lies in
$[\ConLloT, \ConLhiT]$, below the independence value $\ConPiN$, and $R_{S}$ lies in
$[\ConRlo, \ConRhiT]$, below one. Both upper ends are close to the independence values, so the
sets exclude independence by a small margin. For the tested object the restriction matters.
Without it the set for $\Delta_{\mathrm{assignment}}$ is $[\ConDloU, \ConDhiU]$ and contains
zero. With it, under the projection, the set is $[\ConDloT, \ConDhiT]$. The constrained distance
at $\Delta_{\mathrm{assignment}} = 0$ is $\ConTzero$, so $p = \ConTzeroPthree$ against
$\chi^{2}_{3}$, close to the five percent level. Across the six specifications the set excludes
zero in $\ConRejOneU$ without the restriction and in $\ConRejThree$ with it under the projection.
The profiled critical value gives narrower sets, which exclude zero in $\ConRejOne$
specifications, and is not used for the conclusion.

The reason is visible in the primary specification. The configuration with
$\Delta_{\mathrm{assignment}} = 0$ closest to the estimates gives the poor hand-to-mouth group a
response of $\ConMpZero$, which its standard error of $\ConMpSE$ makes easy to reach and
non-negativity rules out. Once the group responses are required to be non-negative, equal mean
responsiveness across liquidity states is rejected in the primary specification, at the margin.
That conclusion is conditional on the second mapping. Non-negativity is a property of $\rho$, and
it reaches the inflation-forecast coefficients only if those coefficients, after the sign flip,
measure the same responsiveness that enters consumption. The rejection is therefore a statement
about the coefficients read through that mapping. It is not independent evidence on how
households with different responsiveness are distributed across liquidity states.

The difference between the baseline and the alternatives is driven by sample composition, not by controlling for income. Restricting the demographic specification to respondents with
non-missing income removes the result before income is added as a control. A pre-specified selection analysis is inconclusive. The
weighting fits a logit for whether income is reported on the demographic sample, on the
same covariates as the specification, clips the fitted probabilities to $[0.02, 0.98]$ and
uses stabilised weights, the reporting rate over the fitted probability, in weighted least
squares. The imputation draws income from a Bayesian normal linear model on those
covariates together with the outcome, the shock and the interactions, with proper
parameter draws, and combines $\CfmMImp$ completed samples by Rubin's rules. Every
variance is clustered on the interview date, and the bootstrap resamples dates instead of respondents. Weighting gives $p = \CfmIpwP$, and $p = \CfmIpwBootP$ when the propensity
score is re-estimated in each replication instead of held fixed, while imputation over the
full sample of $\CfmNfull$ observations gives $p = \CfmMiP$ and so rejects where the
baseline does not. The point estimates from the full sample, from weighting
and from imputation agree closely, so the methods differ about precision. There is little observable imbalance for a selection-on-observables method to
correct.\footnote{Weighting is mild, with an effective sample size of $\CfmEss$, and the
standardized differences between income reporters and non-reporters are below $\CfmMaxSmd$ on
every regressor that enters the restriction being tested.}

The exercise establishes that the chain runs end to end on real data, from an observed
classification tied to the economic state through group shares and group averages to an
assignment statistic.

\subsection*{Is exposure as good as random}

Exposure exogeneity, the first of the three mappings of Section~\ref{sub:cfm}, concerns
unobservables, and its observable implication is that, if the timing of an interview relative to the
retained events were unrelated to who the respondent is, the observed characteristics would not
predict exposure. That regression is run here, of the exposure indicator on the liquidity classification, the
demographics and the state indicators, testing the liquidity and demographic block jointly.
Its standard errors are clustered on the interview date, as the estimates are, since a
diagnostic for a date-assigned regressor cannot treat respondents seen on the same day as
independent draws. The test is a Wald statistic on the seven-coefficient block against an $F$
reference distribution with the number of dates as the second degrees of freedom. The macroeconomic controls are excluded from the tested block
because they are functions of the date and are mechanically related to which dates carry events,
so including them would test the calendar instead of the respondents.

The two shock families do not answer alike. In the equity-price family, on which the baseline is
built, the block does not predict exposure: $F(\ExpoSpDf, \cdot) = \ExpoSpF$ with
$p = \ExpoSpP$ on an exposure rate of $\ExpoSpRate$, and the largest single $t$ statistic in the
block is $\ExpoSpMaxT$. In the volatility family it does: $F(\ExpoVixDf, \cdot) = \ExpoVixF$ with
$p = \ExpoVixP$ on an exposure rate of $\ExpoVixRate$, and the largest single $t$ statistic,
$\ExpoVixMaxT$, falls on the poor hand-to-mouth indicator, which is one of the two indicators whose
interaction with exposure the exercise reads.

In the volatility family exposure is not unconditionally as good as random, so the identifying
content rests on the controls, and the dependence runs through the classification the mapping to
the assignment statistic uses. The volatility columns are therefore read as corroboration of a
chain.

\begin{table}[H]
\centering
\caption{The six published specifications}
\label{tab:cfmspecs}
\footnotesize
\begin{tabular}{@{}lccccccc@{}}
\toprule
 & \multicolumn{3}{c}{Equity-price shock} & \multicolumn{3}{c}{Volatility shock} \\
\cmidrule(lr){2-4}\cmidrule(lr){5-7}
 & (1) & (2) & (3) & (4) & (5) & (6) \\
 & none & demog. & $+$ income & none & demog. & $+$ income \\
\midrule
Shock, $\beta_{0}$ & -0.0036 & -0.0060 & -0.0041 & -0.0091 & -0.0241 & -0.0126 \\
 & (0.0104) & (0.0098) & (0.0112) & (0.0751) & (0.0723) & (0.0762) \\
Poor hand to mouth, $\beta_{p}$ & -0.0495 & -0.0472 & 0.0064 & -0.3556 & -0.3797 & 0.1887 \\
 & (0.0366) & (0.0377) & (0.0740) & (0.2345) & (0.2433) & (0.4053) \\
Wealthy hand to mouth, $\beta_{w}$ & -0.0541 & -0.0576 & -0.0587 & -0.3791 & -0.3866 & -0.3516 \\
 & (0.0157) & (0.0145) & (0.0184) & (0.0928) & (0.0922) & (0.1164) \\
\addlinespace
Implied $m_{n} \propto -\beta_{0}$ & 0.0036 & 0.0060 & 0.0041 & 0.0091 & 0.0241 & 0.0126 \\
Implied $m_{p} \propto -(\beta_{0}+\beta_{p})$ & 0.0532 & 0.0532 & -0.0023 & 0.3646 & 0.4038 & -0.1761 \\
Implied $m_{w} \propto -(\beta_{0}+\beta_{w})$ & 0.0577 & 0.0635 & 0.0628 & 0.3882 & 0.4107 & 0.3642 \\
\addlinespace
$\Delta_{\mathrm{assignment}}$ & -0.0173 & -0.0178 & -0.0123 & -0.1214 & -0.1253 & -0.0588 \\
 & (0.0056) & (0.0053) & (0.0091) & (0.0356) & (0.0349) & (0.0542) \\
\addlinespace
Share poor hand to mouth & 0.102 & 0.102 & 0.102 & 0.100 & 0.100 & 0.101 \\
Share wealthy hand to mouth & 0.226 & 0.226 & 0.221 & 0.226 & 0.226 & 0.221 \\
Observations & 12314 & 12295 & 8579 & 12177 & 12159 & 8470 \\
Interview dates & 1891 & 1891 & 1790 & 1873 & 1873 & 1772 \\
\bottomrule
\end{tabular}

\vspace{0.4em}
\begin{minipage}{\textwidth}
\footnotesize
\emph{Notes.} Columns reproduce \citet{ekici2026} Table 1. Columns one to three use the equity-price shock and four to six the volatility shock, with no household controls in the first column of each block, demographics in the second and demographics with log household income in the third. Standard errors are clustered on the interview date, which is the level at which exposure is assigned, and appear in parentheses. The implied group rows apply the single sign flip of Section~\ref{sub:cfm} and are not truncated, so that the reader can see whether the values lie in the support $[0, \bar{\rho}]$ that Section~\ref{sec:assignment} imposes on responsiveness. $\Delta_{\mathrm{assignment}} = \pi_{p}\beta_{p} + \pi_{w}\beta_{w}$ is the object the test in \eqref{eq:Delta-assignment} restricts.
\end{minipage}
\end{table}

\section{Data, code and declarations}
\label{app:availability}

\subsection*{Data and code}

The inventory below names every display in the paper. Three groups use no data. The theory illustrations, Figures~\ref{fig:polytope} and
\ref{fig:rank} in Section~\ref{sec:assignment} and Figure~\ref{fig:stationary} in
Section~\ref{sec:tractable}, are drawn with responsiveness distributions stated in their own
notes, which are not the reference economy. The reference economy of
Table~\ref{tab:reference} is an assumed parameter vector, never an estimate, and
Figure~\ref{fig:assignments}, Table~\ref{tab:marginals},
Figure~\ref{fig:dispersion}, Table~\ref{tab:xi} and Figure~\ref{fig:width} are computed from it,
and Figure~\ref{fig:construction} and Table~\ref{tab:hazard} from it and from a second benchmark
that changes two of its entries. Figure~\ref{fig:assignments} changes
nothing but the assignment, Table~\ref{tab:marginals} with Figure~\ref{fig:dispersion} holds its
other ingredients fixed while changing the responsiveness marginal, and Table~\ref{tab:xi},
Figure~\ref{fig:width} move one primitive at a time. Table~\ref{tab:cross} reports economies
drawn from the class of \eqref{eq:B-class}, and Table~\ref{tab:verification} records the numerical
verification of Appendix~\ref{app:verification}. The code for all three groups will be deposited
with the article and needs no data to run.

The remaining displays use survey data. Table~\ref{tab:ces}, Table~\ref{tab:generated},
Table~\ref{tab:size-app}, Table~\ref{tab:weighting}, Table~\ref{tab:pairings} and Panel A of Table~\ref{tab:timing} are
computed on the estimation samples or
on resamplings of the survey's own design, Figure~\ref{fig:window}, Table~\ref{tab:window}, Panel B of Table~\ref{tab:timing} and the second panel of
Figure~\ref{fig:informative} condition on the observable bound those samples deliver, while the
first panel of that figure varies income incidence in the reference economy and uses no data, and
Table~\ref{tab:cfmspecs} and Figure~\ref{fig:cfm} come from the third-party package described
below.

The euro area exercise of Section~\ref{sub:ces} uses the European Central Bank Consumer
Expectations Survey. The microdata are available to researchers on application to the European
Central Bank and cannot be redistributed, so the deposit carries the estimation code, the variable definitions and the sample-selection steps in place of the data. The macroeconomic series used to
build the signals are public releases from the same institution and are retrieved by the code.

The exercise of Section~\ref{sub:cfm} re-estimates the published replication package of
\citet{ekici2026}, which is available from the publisher. The deposit carries the code that reads
that package and produces Table~\ref{tab:cfmspecs} and Figure~\ref{fig:cfm}. The package itself is third-party material and is not
redistributed.

\subsection*{Declarations}

This research received no specific grant from any funding agency in the public, commercial or
not-for-profit sectors. The author declares no competing interests. The views expressed are the
author's own and do not represent those of the European Central Bank or of any institution with
which the author is affiliated.

\end{document}